\documentclass{aa}

\usepackage{makecell}
\usepackage{booktabs}
\usepackage{graphicx}
\usepackage{threeparttable}
\usepackage{txfonts}
\usepackage{hyperref}
\usepackage{array}
\usepackage{subcaption}
\usepackage{placeins}

\newcommand{\mipm}[3]{\ensuremath{#1^{\substack{+\,#2\\-\,#3}}}}

\begin{document}

   \title{The spatio-temporal architecture of young stars \\ across the Local Bubble: A statistical 3D analysis}

   \subtitle{}

\author{
M. Tarantino\inst{1}\thanks{Corresponding author: marco.tarantino01@unipa.it}
\and L. Prisinzano\inst{2}
\and R. S. Stoica\inst{3}
\and N. D'Angelo\inst{1}
\and F. Damiani\inst{2}
\and S. Sciortino\inst{2}
\and G. Adelfio\inst{1}
}

\institute{
Dipartimento di Scienze Economiche, Aziendali e Statistiche,
Universit\`a degli Studi di Palermo, Palermo, Italy
\and
INAF-Osservatorio Astronomico di Palermo, 90134 Palermo, Italy
\and
Universit\'e de Lorraine, CNRS, IECL, Inria, 54000 Nancy, France
}

   \date{Received 22 April 2026 / Accepted 27 November 2026}

\abstract
{Whether recent star formation near the Sun was triggered by the expansion of the Local Bubble (LB), or originated in pre-existing clouds later modulated by the bubble, remains debated.}
{We investigate the spatio-temporal architecture of young stars across the LB and test whether it is consistent with star formation triggered in situ as the expanding LB sweeps up and compresses shell gas.}
{We analyse over 190\,000 candidate young stars from \textit{Gaia} EDR3, classifying 676 clusters by their internal age distributions into a young (YP) and an intermediate-age (IAP) population. For the YP (134 clusters, 98\,254 stars), we infer interior, shell and outside LB membership from a dust-based model via Monte Carlo propagation of distance and shell-boundary uncertainties, perform directional hotspot analyses relative to complete spatial randomness, and compare age distributions across regions.}
{The clusters separate into two statistically distinct age components with different spatial configurations. The YP is non-uniform with respect to the LB geometry: 96.29 $\pm$ 0.14\% of interior and 95.12 $\pm$ 0.35\% of shell stars lie within a few stable hotspot sectors. Stars inside the LB are older than those outside by 3.5--4.5 Myr in median age; the shell population is intermediate and spans a broad age range. Stars just outside the shell are significantly younger than those just inside it.}
{The broad shell age distribution,
combined with the present-day kinematics of the LB and its commonly adopted age,  disfavours star formation triggered along the expanding shell as the primary origin of today's young population. Our results favour a scenario in which the LB is superimposed on a broader, pre-existing hierarchy of star-forming structures, while possibly triggering localised star formation at its boundary, as in Taurus or Ophiuchus. A definitive test requires the kinematics of the shell population across its full age range.}


   \maketitle
   \nolinenumbers

\section{Introduction}

The study of star formation processes in the solar neighbourhood is a central theme in modern astrophysics, particularly in the context of large-scale, all-sky surveys. In this work, we focus on the spatial distribution of low-mass young stars (with masses $\lesssim 2M_\odot$) within a radius of approximately 2 kpc from the Sun. The main astrophysical question motivating this study concerns the formation history of these stars. In particular, we aim to investigate whether the low-mass stellar population in the local Galaxy formed through a single large-scale event, or rather through multiple distinct episodes over time.

Specifically, the goal of this work is to determine whether spatially proximate stellar clusters share similar star formation histories, whether they exhibit formation peaks at similar epochs, or if their formation events are temporally distinct. To address this question, it is crucial to account for both the spatial component, in order to identify regions of enhanced stellar density potentially associated with active or recent star formation, and the temporal dimension, represented by the predicted stellar ages, to infer when these formation episodes occurred.

The local  interstellar medium around the Sun is a low-density region, characterised by a cavity
filled by a hot coronal gas ($10^6$\,K) with density of $\sim 0.005\,\rm{cm}^{-3}$ detected in the soft X-rays \citep{snow98}.
The origin of this cavity, identified with the LB, has been attributed to a series of several supernova explosions from the Scorpius-Centaurus (Sco-Cen) association \citep{maiz01}. \citet{zuck22} provided a   3D view of the local interstellar medium by analysing positions and motions of star forming clouds within 200~pc of the Sun. Using the high-resolution dust map
by \cite{pelg20}, \textit{Gaia} DR3 astrometry and literature or \textit{Gaia} DR3 radial velocities \citep{2023A&A674A1G}, they demonstrated that virtually all prominent star-forming clouds in the solar vicinity (e.g. Taurus, Ophiuchus, Perseus) are physically located on the surface of the LB.
Their kinematic analysis revealed that young stars exhibit an outward expansion, moving primarily perpendicular to the bubble's shell. By performing orbital tracebacks, the authors concluded that the LB originated approximately 14~Myr ago from a series of 15--20 supernovae explosions. They concluded that the expansion of the LB served as the primary catalyst for local star formation, sweeping up ambient gas into a dense, self-gravitating shell and thereby triggering the birth of the current generation of nearby molecular clouds. This triggering paradigm suggests that the structural evolution of the local Galaxy is intrinsically linked to the mechanical feedback of massive stars, supporting a supernova-driven shell expansion scenario.

\citet{swig24} recently  conducted a  kinematic traceback analysis of 272 young stellar clusters within 1~kpc of the Sun. Leveraging the precision of \textit{Gaia}~DR3 astrometry and radial velocities, they demonstrated that approximately 57\% of the nearby young clusters do not originate from isolated, stochastic events but are instead members of three massive, co-eval families, namely
$\alpha$~Per, Cr135, and M6, the latter including the Sco-Cen complex. Their results
indicate that clusters located within and around the Upper Centaurus--Lupus (UCL) and Lower Centaurus--Crux (LCC) subgroups have produced approximately $11 \pm 4$ supernovae. These results support the scenario in which feedback from $\alpha$Per triggered a sequence of star formation events that ultimately gave rise to the present star-forming regions surrounding the LB.

 The geometric and physical characterisation of the LB has been refined by the work of \citet{o2024local}, who utilised high-resolution 3D dust mapping to derive a new, high-fidelity model of its surface. By analysing the peak extinction surface, the authors found that the LB is a highly irregular cavity with an average radius of 170~pc, characterised by a dust-traced shell thickness of approximately 35~pc and a total mass of $(6.0 \pm 0.7) \times 10^5 M_{\odot}$.
A major conclusion of their study is the re-classification of the LB as a local chimney: a structure that is not a closed sphere but is instead open towards the galactic poles. This local chimney was likely formed by the bursting of the supernova driven superbubble.
According to the model by \citet{o2024local}, the vertical extension of the LB redefines the cavity's geometry, effectively placing the Cepheus molecular cloud in direct contact with the bubble’s boundary.

Recent advances in three-dimensional mapping of the local interstellar medium have enabled a more precise characterisation of the LB. Using available high-resolution 3D dust maps and numerical simulations of supernova remnants in the context of the project Supernovae In a Stratified, Shearing interstellar medium,  \citet{roma26} provide revised estimates of the LB's age and energetics.
Their analysis indicates that the LB is significantly younger than previously thought, and that its expansion is driven by 7 to 59 supernovae, corresponding to ages of $\sim5.8$ and $\sim2.8$\,Myr, respectively, consistent with the observed properties of nearby stellar associations such as the $\alpha$~Per family.
Importantly, they show an alternative scenario in which the bulk of star formation in the solar neighbourhood likely preceded the formation of the LB, and that the high supernova rate associated with its expansion has predominantly quenched, rather than triggered, ongoing star formation. This framework provides a refined context for interpreting the interplay between supernova feedback, bubble evolution, and local star formation, complementing previous studies that focused primarily on the contribution of the Sco-Cen association.

While previous studies attributed the expansion of the LB primarily to supernovae from the Scorpius-Centaurus OB association, \cite{roma26} show that Sco-Cen alone cannot account for the observed properties of the LB. Their analysis indicates that additional contributions from other nearby stellar groups, such as the $\alpha$ Persei association, were likely required, implying a more complex, multi-source origin for the LB.

To reconstruct the most recent star formation history of the stellar populations related to the LB, we begin with the blind and homogeneous catalogue of clusters with characteristic ages younger than 40\,Myr from \cite{pris22}.

The paper is organised as follows. In Sect.~\ref{sec:data_sample}, we describe the stellar catalogue. We also summarise the procedure used to obtain stellar temperature and age estimates, building on our previous work \citep{tarantino2025using}. We then provide an exploratory characterisation of the spatial distribution of stellar ages in the solar neighbourhood and compare our maps with results from other studies covering the same volume. In Sect.~\ref{sec:cluster_solar_neigh}, we analyse the ages of young stellar clusters and identify the subset of very young systems. Appendices~\ref{sec:assesment_local_inner} and~\ref{sec:assesment_local_outer} assess the completeness of the selected stellar sample. In Sect.~\ref{sec:yp_local_bubble}, we introduce the LB model and examine the positions of young clusters relative to its boundary. Section~\ref{sec:inference_LB} presents our inference on the spatial relationship between young stars and the LB, while Sect.~\ref{sec:age_distribution} reports the main results on the age distribution of young stars and its connection to the presence of the LB. Finally, Sect.~\ref{sec:discussion} discusses the implications of our findings,
while our conclusions are summarised in Sect.~\ref{sec:conclusion}.

\section{Methods}
\subsection{Data sample and astrophysical stellar parameters} \label{sec:data_sample}
In this work, the stellar sample is drawn from a comprehensive catalogue of  190\,303 young stars identified  by \citet{pris22} using the high-precision astrometric and photometric data provided by \textit{Gaia} EDR3 \citep{brown2021gaia}.
These stars were identified through a blind analysis based on two steps:
\begin{enumerate}
    \item a photometric selection  in the observed \textit{Gaia} DR3 $M_G$ vs. $G-G_{RP}$ colour-absolute magnitude diagram of  candidate young stars with $|b|<30^\circ$ and $G<20.5 \,\rm mag$, falling in the pre-main sequence regions compatible with ages $<10$ Myr, adopting a solar-metallicity isochrone by \citet{togn18}. Both magnitudes and colours are expressed in mag;
    \item application of an unsupervised machine learning clustering algorithm (i.e. \texttt{DBSCAN} \citep{ester1996dbscan}), which grouped sources based on their spatial and kinematic coherence.
\end{enumerate}

The catalogue provides astrometric and photometric information for each star,  such as Galactic coordinates, parallaxes, proper motions, and magnitudes in the $G$, $G_{BP}$, and $G_{RP}$ bands, along with a cluster membership identifier (Cl. ID) that links each star to its host cluster.

Since our main goal is to investigate the recent star-formation history of these clusters, we require homogeneous stellar age estimates over a very large sample. Direct age diagnostics based on spectroscopy, although often more robust for individual objects, are not available in a uniform way for the full catalogue. For this reason, we adopt the approach developed by \citet{tarantino2025using}, which allows us to infer stellar ages consistently across the sample by first predicting effective temperatures from \textit{Gaia} DR3 and 2MASS photometry \citep{2023A&A674A1G,skrutskie2006two}, and then using these temperatures to derive extinction-corrected positions in the Hertzsprung--Russell diagram. To this end, we selected all stars for which a crossmatch with counterparts in both the \textit{Gaia} and 2MASS archives was available, since magnitudes and colours from these two surveys are required to predict the effective temperature and, subsequently, the stellar age. The procedure can be summarised as follows:
\begin{itemize}
    \item for each star in the dataset, we determine the effective temperature using the fully connected feed-forward neural network developed by \citet{tarantino2025using}. The network comprises five hidden layers with 128, 64, 32, 16, and 8 neurons, respectively, with ReLU activation functions, and a single linear output neuron providing the predicted effective temperature $T_{\mathrm{eff}}^{\mathrm{NN}}$; the model is trained on high-quality spectroscopic temperatures from the \textit{Gaia}-ESO Public Spectroscopic Survey \citep{gilmore2012gaiaeso}, using \textit{Gaia} DR3 and 2MASS photometry as input;

    \item using the predicted effective temperatures, and the polynomial relation derived by \citet{mont21}, we estimate the expected intrinsic colour $(G_{BP}-G_{RP})_0$. By subtracting these values from the observed colours $G_{BP}-G_{RP}$, we obtain the reddening values $E(G_{BP}-G_{RP})$;

    \item adopting the effective-temperature-dependent \textit{Gaia} DR3 reddening law, based on the method by \citet{dani18}, we compute the individual extinction in the $G$ band ($A_G$), which allows us to derive the $M_{G_0}$ values and construct an extinction-corrected Hertzsprung--Russell diagram for our sample;

    \item stellar ages are then estimated by comparing the stars' positions in the Hertzsprung--Russell diagram with theoretical isochrones from \citet{togn18} and \citet{fran22}, who included the effects of magnetic activity and starspots.
\end{itemize}

\citet{tarantino2025using} validated this approach on YPs by comparing temperatures predicted by the neural network with spectroscopic determinations, and the resulting age estimates showed good agreement both with ages obtained using spectroscopic temperatures and with independent literature determinations based on more direct diagnostics. For the purposes of the present paper, this makes the method especially suitable as a scalable and internally consistent way to derive relative age information across a large young-star catalogue. At the same time, these age estimates remain subject to the usual uncertainties affecting pre-main-sequence dating, including photometric errors, extinction corrections, distance uncertainties, and the dependence on the adopted evolutionary models. In the present work, further support for the adopted age scale is provided in Appendix~\ref{sec:age_validation}, where stellar ages derived using our methodology show excellent agreement with independent literature estimates for the Sco-Cen association reported by \cite{ratz23b}.

Using this approach, effective temperatures and ages were obtained for 170\,494 stars from the initial catalogue, as the remaining sources lack the \textit{Gaia} and/or 2MASS photometric information required to predict $T_{\rm eff}^{\rm NN}$ and, consequently, stellar ages. Nevertheless, we do not discard stars without temperature and age estimates, because a substantial part of our analysis focuses on the spatial distribution of young stars; excluding nearly $ 20\,000$ sources could introduce non-negligible biases in the inferred spatial patterns. We therefore retain all stars for which the spatial information needed by our analysis is available, namely Galactic coordinates ($l$, $b$) and  distance estimates. Distances adopted in this work are those computed  by \citet{bail21}, available from the table \texttt{external.gaiaedr3\_distance} of the \textit{Gaia} ESA archive. In particular, we adopted the  photogeometric distance,  $r_{\rm med\_photogeo}$ ($r$) and its associated uncertainty interval defined by the 16th and 84th percentiles, $r_{\rm lo\_photogeo}$ ($r_{lo}$) and $r_{\rm hi\_photogeo}$ ($r_{hi}$), respectively. Only 78 stars lack the necessary spatial and distance information and are excluded from the analysis. Analyses that explicitly involve stellar ages are therefore carried out on the corresponding subsample with age estimates, while spatial analyses exploit the full catalogue after removing these 78 sources (i.e. 190\,225 stars). A star-level summary of the $n=190\,225$ objects retained for the subsequent analyses is provided in Table~\ref{tab:star_catalog_summary}. In addition to the positional and distance quantities used in the spatial analysis, the table reports the extinction quantities used for the neural-network predictions $A_G$, $A_{\rm BP}$, and $A_{\rm RP}$, together with the predicted effective temperatures and stellar ages when available.

\begin{table*}[t]
\centering
\caption{Star-level properties of the analysed sample.}
\label{tab:star_catalog_summary}
\setlength{\tabcolsep}{3.2pt}
\renewcommand{\arraystretch}{1.08}
\resizebox{\textwidth}{!}{\begin{tabular}{l*{14}{c}}
\hline\hline
\makecell{\textit{Gaia} ID} &
\makecell{Cl. ID} &
\makecell{$l$ \\ $[^\circ]$} &
\makecell{$b$ \\ $[^\circ]$} &
\makecell{$r$ \\ $[\mathrm{pc}]$} &
\makecell{$r_{\rm lo}$ \\ $[\mathrm{pc}]$} &
\makecell{$r_{\rm hi}$ \\ $[\mathrm{pc}]$} &
\makecell{$T_{\rm eff}^{\rm NN}$ \\ $[\mathrm{K}]$} &
\makecell{$\sigma(T_{\rm eff}^{\rm NN})$ \\ $[\mathrm{K}]$} &
\makecell{$A_G$ \\ $[\mathrm{mag}]$} &
\makecell{$A_{\rm BP}$ \\ $[\mathrm{mag}]$}&
\makecell{$A_{\rm RP}$ \\ $[\mathrm{mag}]$}&
\makecell{$M_{G,0}$\\ $[\mathrm{mag}]$} &
\makecell{$\tau$} &
\makecell{$\sigma(\tau)$} \\
\midrule
5937835721765018496 & 161 & 336.526 & -2.151 & 1031.4 & 1001.9 & 1061.4 & 5854.5 & 62.8 & 1.786 & 2.258 & 1.38 & 3.335 & 7.110 & 0.163\\
5937880904831567744 & 161 & 336.714 & -2.253 & 1457.6 & 1182.2 & 1810.1 & 4408.7 & 61.3 & 2.242 & 3.013 & 1.86 & 5.039 & 6.625 & 0.235\\
5937940278453778816 & 161 & 336.820 & -1.925 & 1011.0 & 975.1 & 1058.4 & 5714.7 & 61.0 & 1.146 & 1.437 & 0.876 & 4.316 & 7.404 & 0.279\\
$\dots$ & $\dots$ & $\dots$ & $\dots$ & $\dots$ & $\dots$ & $\dots$ & $\dots$ & $\dots$ & $\dots$ & $\dots$ & $\dots$ & $\dots$ & $\dots$ & $\dots$\\
\bottomrule
\end{tabular}}
\tablefoot{
Only the first three rows are shown; the complete table is
available in electronic form at the CDS. Cl.~ID is the cluster
identifier; $r$, $r_{\rm lo}$, and $r_{\rm hi}$ are the median
photogeometric distance and its 16th and 84th percentiles;
$T_{\rm eff}^{\rm NN}$ is the neural-network prediction of the
effective temperature; and
$\tau=\log (t/\mathrm{yr})$ is the logarithmic stellar age.}
\end{table*}

\subsection{Age-based classification of stellar clusters} \label{sec:cluster_solar_neigh}
The initial cluster identification of \citet{pris22} was strictly spatio-kinematic and age-independent. The only age-related constraint was an initial, highly inclusive photometric selection in the reddening-uncorrected absolute colour-magnitude diagram, based on a 10 Myr isochrone. This broad cut was purposely designed to ensure the inclusion of all stars younger than 10 Myr.
This approach caused the inclusion of parts of older clusters to contaminate the sample, primarily due to reddening effects, photometric errors and theoretical isochrone uncertainties. As a consequence, the resulting final catalogue also includes a biased and incomplete old population.
The data-driven approach adopted here is aimed to efficiently filter out distinctly older contaminant clusters without artificially mixing them into the young sample,
thus isolating a pristine very young population. Large star-forming complexes, such as Sco-Cen, are typically decomposed
by \citet{pris22} into several spatio-kinematic clusters. In this
work, we do not impose any higher-level ``complex'' designation grouping
these components into a single structure: each cluster is classified
independently on the basis of its own empirical age distribution, so that
components of the same large-scale structure may be assigned to different
populations. This choice is deliberate, since grouping the clusters a priori
would merge the older contaminant clusters described above with the
genuinely young ones, smearing the star-formation histories we aim to
recover. The impact of this choice on our results is assessed in
Sect.~\ref{sec:age_distribution_3}.

The working sample comprises $N_{CL} = 676$ clusters, each one represented by a single 3D position in heliocentric coordinates $(X,Y,Z)$ and a set of distributional summaries of the features of interest. Stars in a given cluster often appear artificially elongated along the line of sight due to the degradation of \textit{Gaia} parallax precision at increasing heliocentric distances. To obtain a robust cluster centre that is not influenced by a few members with very uncertain distances, we adopt the multivariate spatial median of the $(X,Y,Z)$ stellar coordinates as the cluster centroid, which we denote by $(X_\mathrm{cl},Y_\mathrm{cl},Z_\mathrm{cl})$.

Our main objective is to characterise stellar clusters in our sample. At the same time, we do not want to discard the information contained at the stellar level, which is crucial to capture within-cluster heterogeneity. For this reason, we
performed a statistical analysis of the distributions
of the main observables and  stellar parameters,
such as the absolute magnitude in the G band, the effective temperature, the cluster distance and the cluster spatial extent. Then, we classified the clusters based on their internal age distributions (i.e. the empirical distribution of stellar ages within each cluster constructed from the age predictions obtained for all member stars) using an ensemble of  distance-based algorithms. The detailed statistical analysis, including the distance metrics, the silhouette metric for the optimisation, and the evaluation strategy via the adjusted Rand index (ARI), is described in Appendix\,\ref{app:clusters_analysis}.

Figure~\ref{fig:age_population_groups} summarises the outcome of the age-distribution clustering.
\begin{figure}[t]
\includegraphics[width=0.95\linewidth]{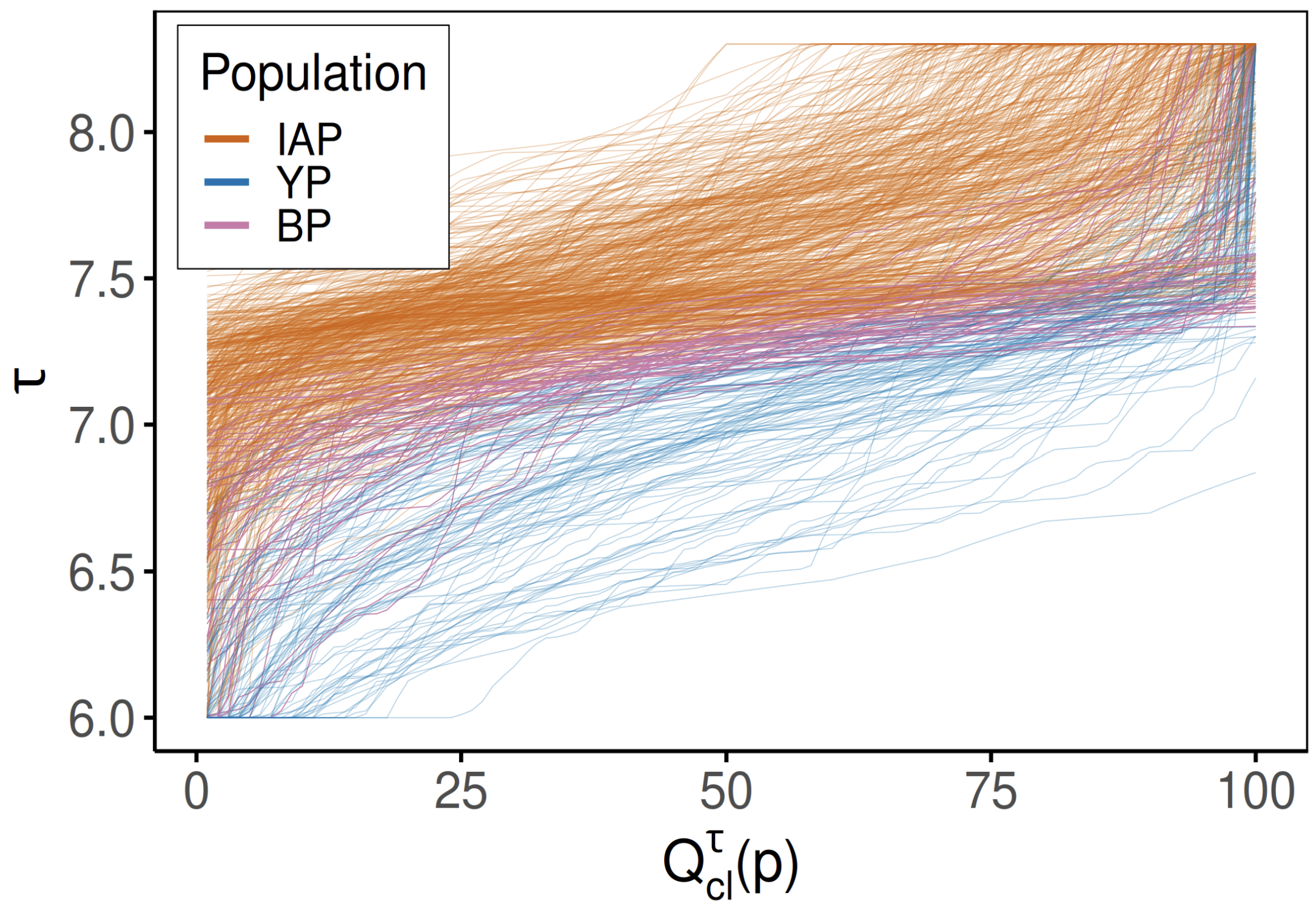}
\includegraphics[width=0.95\linewidth]{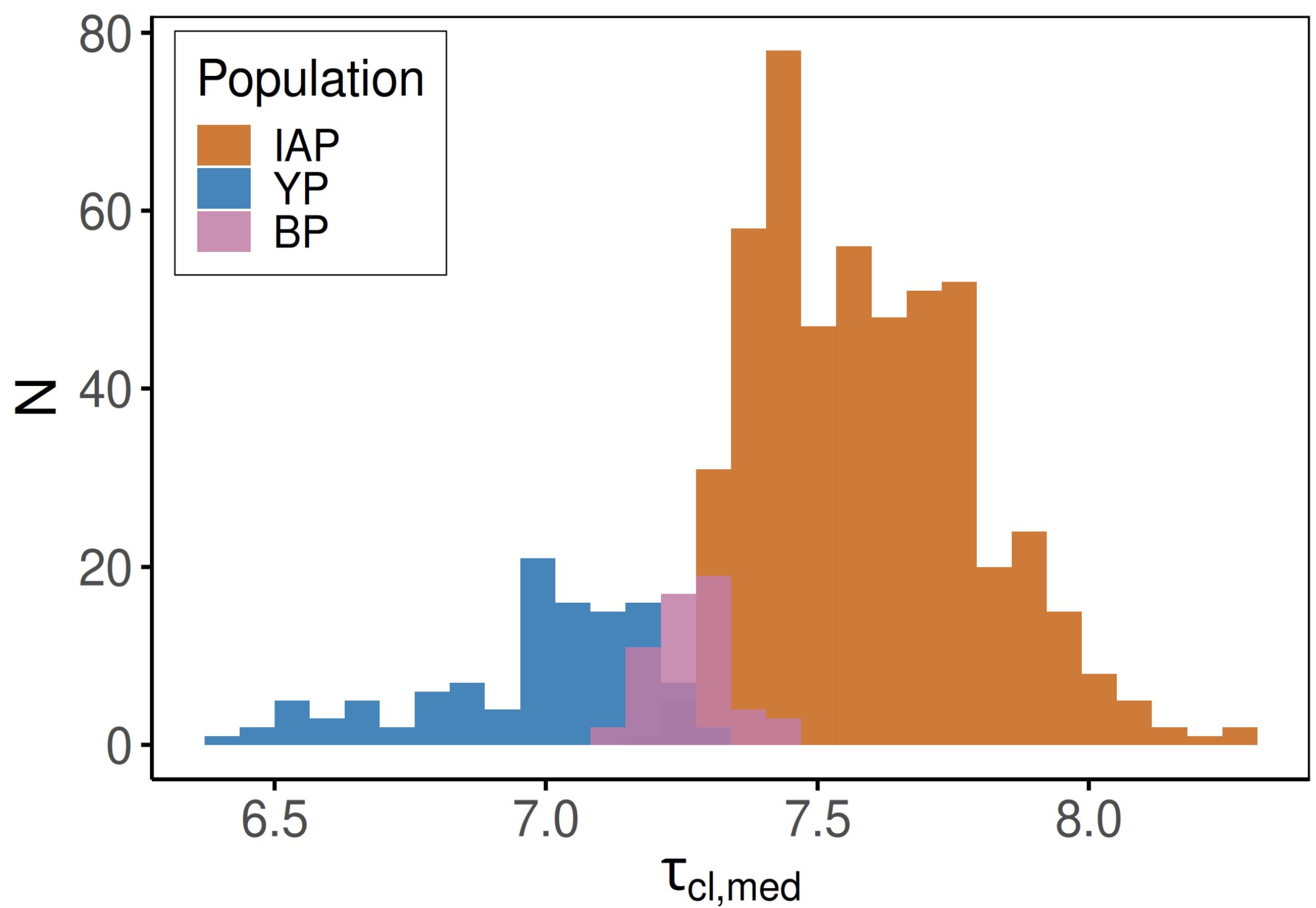}
\caption{Partition of clusters based on their internal stellar age distributions. The analysis identifies two main groups, 112 YP clusters (blue) and 504 IAP clusters (vermilion). We also identified 56 BP clusters (purple). \textit{Top panel:} age quantile curves $Q_{\mathrm{cl}}^{\tau}(p)$ for each cluster ${\mathrm{cl}}$, with $\tau=\log(\mathrm{t/yr})$ and $p$ denoting the percentiles $[0,100]$; each line corresponds to one cluster and colours indicate the final population assignment. \textit{Bottom panel:} histogram of cluster median ages (\(\tau_{\mathrm{cl,med}}\)) with bars colour-coded by assigned population.}
\label{fig:age_population_groups}
\end{figure}
The upper panel displays the estimated age quantile curves, $Q_{\mathrm{cl}}^{\tau}(p)$, for each cluster $\mathrm{cl}$, evaluated on a common percentile grid $p \in [0, 100]$. Here, $\tau = \log (t/\mathrm{yr})$ denotes the logarithmic age, where $t$ is the age in years of individual stars.
The curves are coloured according to the final population assignment, IAP in vermilion and YP in blue. Furthermore, we defined clusters with low assigned confidence ($\hat{p}_{\mathrm{cl}}<0.6$) as Borderline Population (BP). The bottom panel reports the distribution of cluster median ages, \(\tau_{\mathrm{cl,med}}\), again colour-coded by population. The procedure identifies $112$ clusters in the YP, characterised by systematically lower quantiles across the entire percentile range, and $504$ clusters in the IAP, whose curves lie at higher $\tau$ values, implying older typical ages and a shifted overall distribution. The separation is particularly evident around the central quantiles (e.g. $p \in [25,75]$), and it is reflected in the histogram of median ages, where YP and IAP occupy largely distinct regions of \(\tau_{\mathrm{cl,med}}\). In addition, the ensemble-probability framework highlights $56$ BP clusters, which populate the transition region between the two main groups: their quantile curves lie between the YP and IAP bundles in the upper panel, and their median ages fall in the interval $\tau_{\mathrm{cl,med}}\in[7.118,\,7.435]$, corresponding to $13$--$27$~Myr.

\begin{figure*}[h!]
\centering
\begin{minipage}[c]{0.5\textwidth}
  \centering
  \includegraphics[width=\textwidth]{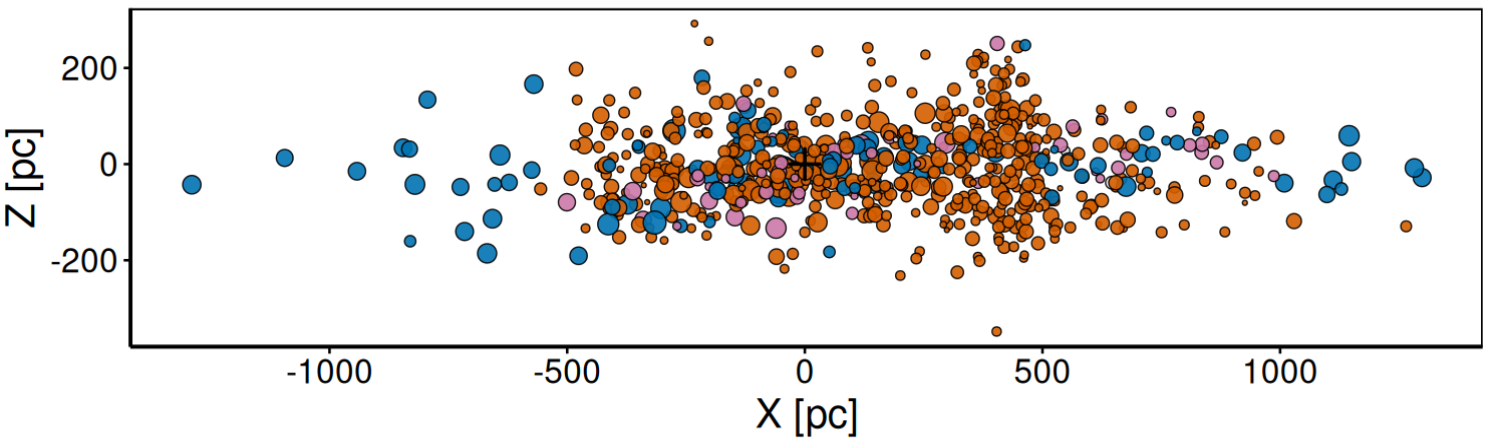}\par\vspace{2em}
  \includegraphics[width=\textwidth]{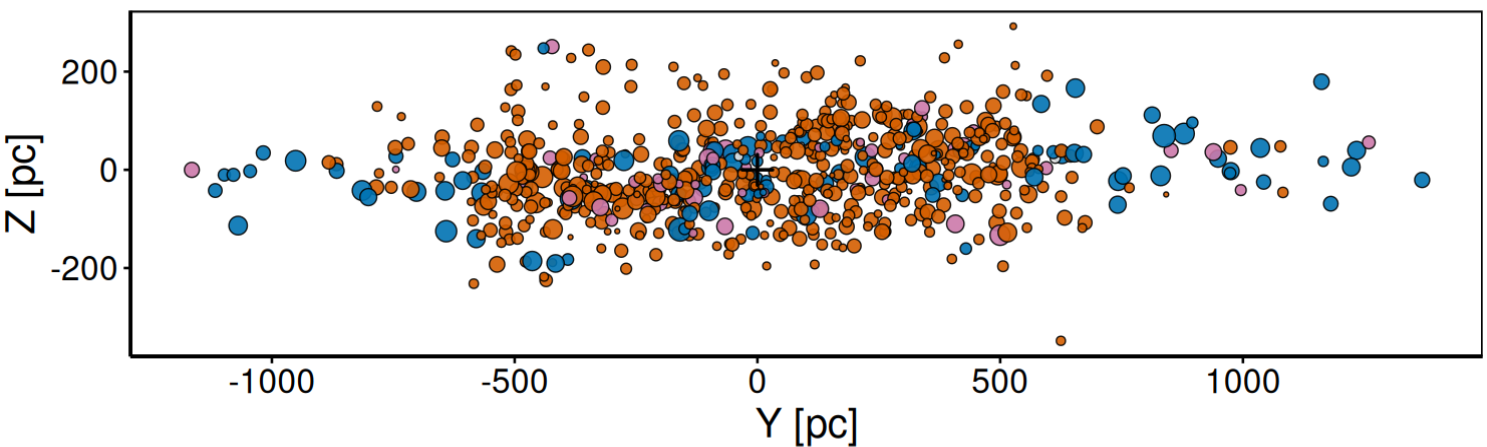}
\end{minipage}\hfill
\begin{minipage}[c]{0.48\textwidth}
  \centering
  \includegraphics[width=\textwidth]{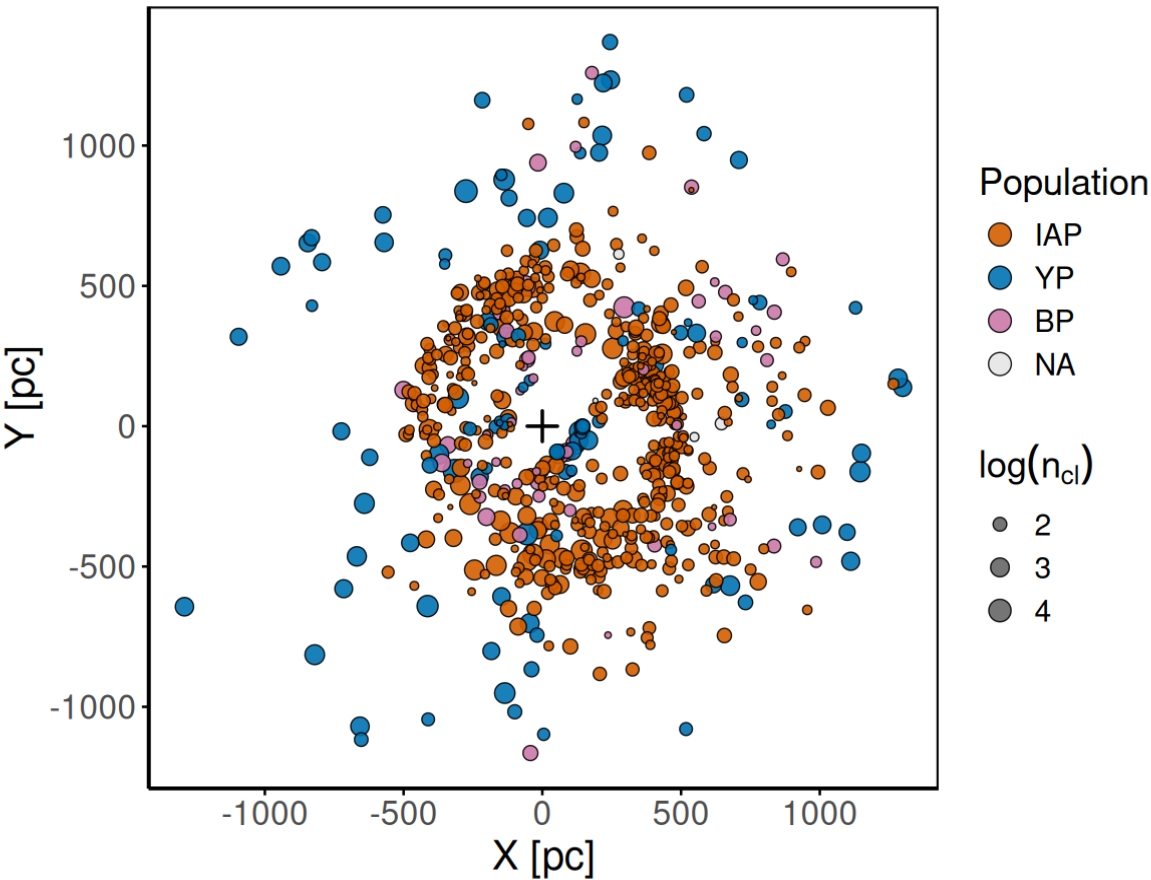}
\end{minipage}
\caption{Spatial distribution of cluster centroids ($X_\mathrm{cl}$, $Y_\mathrm{cl}$, $Z_\mathrm{cl}$) in heliocentric Cartesian coordinates. Colours indicate the age-population assignment (IAP: vermilion; YP: blue; BP: purple; NA: grey), and size proportional to $\log(\rm n_{\mathrm{cl}})$. Left column: $XZ$ (top) and $YZ$ (bottom) projections; right column: $XY$ projection.}
\label{fig:spatial_age_groups}
\end{figure*}

Figure~\ref{fig:spatial_age_groups} shows the spatial distribution of the clusters in heliocentric Cartesian coordinates, using for each cluster the median centroid. Points are coloured according to the age-population assignment, while marker size reflects the number of stars in the cluster ($n_\mathrm{cl}$) on a logarithmic scale (i.e. $\log(n_\mathrm{cl})$). Four clusters have NA population labels because, after the age-based filtering of member stars, they retain fewer than three stars with valid age estimates (see Appendix~\ref{app:clusters_analysis}), which we consider too few to robustly reconstruct an empirical age-quantile curve for the cluster.

The three projections highlight two main features.
First, both populations are confined to a relatively thin layer around the Galactic mid-plane: the median vertical coordinates are close to $Z=0$ for both groups (YP: median $Z_\mathrm{cl}=-3.68$ pc; IAP: median $Z_\mathrm{cl}=-10.27$ pc), and the bulk of the distribution lies within a few hundred parsecs in $Z$ (the interquartile ranges $[-43.3,\,34.1]$ pc for YP and $[-65.2,\,59.5]$ pc for IAP), indicating that the separation between populations is primarily in the $XY$-plane rather than in vertical height.
This result is consistent with the thin-disc nature of young stellar populations (t$\lesssim$100 Myr), which are characterised by a very small scale height and remain closely confined to the Galactic mid-plane \citep[e.g.][]{maiz02}.

\begin{figure}[h!]
\centering
\includegraphics[width=0.48\textwidth]{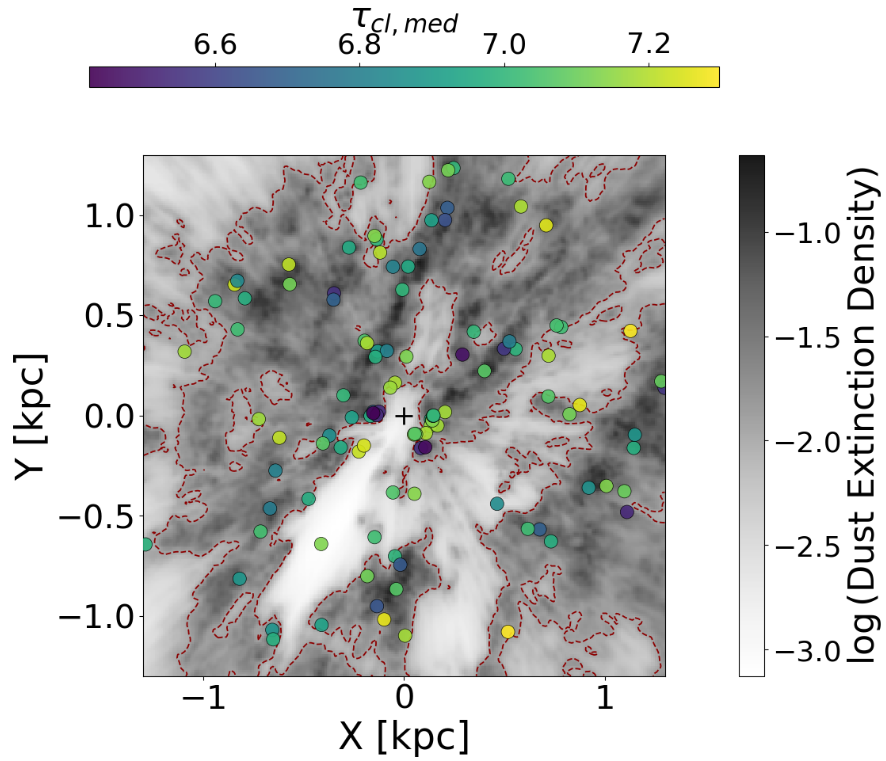}
\caption{Spatial distribution of YP cluster centroids in the Galactic $XY$
plane (heliocentric Cartesian coordinates), overlaid on the interstellar
dust extinction density map of \citet{lallement2022updated}, integrated over
$-300 < Z < 200$~pc around the Galactic mid-plane. The background colour
scale (right) shows the logarithm of the integrated dust density; the
dashed red contour marks the extinction threshold used to trace the
boundary of the low-extinction cavity. Colour indicates the cluster
median age $\tau_{\rm cl,med}$ (colourbar above). The black cross marks the position of the Sun.}
\label{fig:cluster_centroids_dust_map}
\end{figure}

Second, the IAP centroids appear markedly more concentrated in the solar neighbourhood, with most clusters located at moderate heliocentric distances (e.g. $X_\mathrm{cl}$ typically between $-115$ and $420$ pc and $Y_\mathrm{cl}$ between $-307$ and $281$ pc at the interquartile level), and they outline a prominent ring-like pattern in the $XY$ projection. Conversely, YP clusters exhibit a substantially broader spatial extent in the plane, reaching $\sim\pm 1.3$ kpc in both $X_\mathrm{cl}$ and $Y_\mathrm{cl}$, consistent with a population tracing more spatially dispersed, large-scale recent star-forming structures. This broader distribution is explained by the fact that very young pre-main sequence stars are intrinsically brighter than their older counterparts at a given mass, allowing the YP low-mass tail to remain above the survey's magnitude limit ($G < 20.5$\,mag) at significantly larger distances. Moreover, this extended spatial configuration is physically genuine and consistent with a population tracing macroscopic, large-scale recent star-forming structures. This is  confirmed by the strong correlation between the distribution of these young clusters and the high-density interstellar dust regions, where recent star formation is physically expected to occur, as illustrated in Fig. \ref{fig:cluster_centroids_dust_map}.

This difference is also reflected in cluster richness: YP systems are, on average, significantly more populated (median $n_\mathrm{cl}^{\mathrm{YP}}=236$, mean $n_\mathrm{cl}^{\mathrm{YP}} = 791$) than IAP clusters (median $n_\mathrm{cl}^{\mathrm{IAP}}=52$, mean $n_\mathrm{cl}^{\mathrm{IAP}}= 175$).
This is expected, since older clusters have had more time to lose
members through dynamical evolution, including the dispersal of unbound
members, two-body relaxation and tidal stripping by the Galactic field. In addition, the photometric selection of the input catalogue, designed
for stars younger than 10\,Myr, retains only part of the members of older
clusters, further reducing the observed richness of the IAP.
Finally, BP clusters populate the interface between the two groups in all projections: they preferentially lie in regions where the two populations overlap in the $XY$ plane and share comparable $Z_\mathrm{cl}$ values, supporting their interpretation as systems with intermediate age-distribution properties and correspondingly less certain assignment.

As the input catalogue is subject to geometric  (the $|b|<30^\circ$ cut) and photometric (the $G<20.5\,\mathrm{mag}$ limit) selection effects, we thoroughly assessed the spatial completeness of our sample. First, we investigate whether the peculiar ring-like pattern in the XY plane observed for the IAP population is the result of
an observational bias. Our considerations, detailed in Appendix\,\ref{sec:assesment_local_inner}, indicate that the inner hole observed at $d\lesssim250$ pc is a genuine physical underdensity of bound structures, rather than a bias due to our geometric cut in $b$.
However, we are aware that the methodological clustering inherent to 5D \texttt{DBSCAN} algorithms \citep{pris22} is biased against the recognition of nearby diffuse stellar groups.
Since proper motion dispersion scales inversely with distance ($\sigma_\mu \propto 1/d$)
and angular sizes expand locally, nearby moving groups and dynamically dissolved associations
occupy a substantially larger hyper-volume in 5D astrometric space. This dilution reduces
the local point density, making density-based clustering algorithms intrinsically less
sensitive to nearby diffuse structures ($d \lesssim 100$--$200$\,pc) compared to moderately distant,
angularly compact systems ($d \approx 300$--$600$\,pc).

Finally, as detailed in Appendix\,\ref{sec:assesment_local_outer}, the drop in cluster density at $d>800$ pc is confirmed to be an observational bias driven by the combination of photometric limit and extinction.
Together, the combination of the local kinematic selection effect, the initial photometric bias affecting the older population, and the outer photometric completeness drop artificially produces the ring-like radial distribution observed for the IAP in Fig.~\ref{fig:spatial_age_groups}.

The difference between the spatial distributions of the two
populations should therefore not be interpreted as intrinsic: while the
YP sample remains largely complete out to large distances, the more
concentrated distribution of the IAP is driven by the selection biases
affecting older populations, discussed below and in
Appendices~\ref{sec:assesment_local_inner} and \ref{sec:assesment_local_outer}.

The following analysis focuses exclusively on the YP population, which remains largely unaffected by this specific incompleteness, since it consists of compact, active star-forming complexes that remain well  above the density thresholds.
We note that sparse, low-mass nearby young local associations \citep[such as TW Hydrae, containing $\sim 66$ members;][]{luhm23,mire25} are also underrepresented by blind 5D clustering due to severe local projection effects and low point density.
However, as confirmed by comprehensive surveys of the immediate solar neighbourhood \citep[e.g.][]{gagn18}, such extremely nearby, very young ($t < 20$\,Myr) sparse moving groups are exceptionally rare and typically contain only a few dozen members each. Given this very low total membership, their complete omission accounts for at most a few hundred stars. Compared to our full YP sample of $\sim 10^5$ stars, this represents a statistically negligible fraction and has no impact on the following large-scale analysis.

\subsection{The youngest cluster population and the LB} \label{sec:yp_local_bubble}
The YP offers the most direct observational insight into the recent star-formation history of the Solar neighbourhood. In particular, it allows us to investigate the potential physical connection between stellar birth and the surrounding interstellar medium.

It is well known that in the central few hundred parsecs of the solar neighbourhood, the interstellar medium is dominated by the LB.
Since the LB is thought to be the outcome of recent feedback, it is therefore expected to be most closely associated with stellar structures that are both very young and spatially coherent on comparable timescales. For this reason, concentrating on the youngest clusters allows us to minimise contamination from older, dynamically evolved systems and to enhance the interpretability of any spatial correlation with the LB morphology.

Our cluster classification, described in Appendix~\ref{subsec:age_distribution_clusters}, provides for each cluster a discrete population label and an assignment probability derived from an ensemble of distance-based clustering solutions on the within-cluster age distributions. We note that the sample identified by the ensemble procedure as BP is expected to include clusters with age distributions overlapping the boundary between YP and IAP. Therefore, a fraction of BP systems can plausibly belong to the youngest component but remain ambiguous due to statistical noise or limited age information. To avoid an overly conservative selection, we augment the YP sample by promoting those BP clusters whose median ages fall within the upper tail of the high-confidence YP age distribution. Concretely, we compute a robust age threshold as a high quantile (here $p=0.95$, corresponding to $\tau = 7.2$, i.e. t=17.5 Myr) of the median ages of the high-confidence YP clusters, and we reclassify as YP all BP clusters with median age \(\tau_{\mathrm{cl,med}} \le 7.2\) (i.e. with $t$ less than or equal to 17.5 Myr). The resulting YP sample therefore combines high-confidence YP clusters and 22 BP clusters that are age-consistent with the young population under a conservative, quantile-based criterion. This definition provides the working set of $N^{\mathrm{YP}} = 134$ young clusters, containing $n^{\mathrm{YP}} = 98\,254$ stars, adopted in the following sections to investigate the spatial associations with the LB.

It is important to emphasise that the $17.5\text{ Myr}$ cutoff is only a cluster-level statistical criterion on median ages used to assign ambiguous BP clusters. Because our classification framework evaluates full empirical age quantile profiles ($Q_{cl}^\tau(p)$) and is applied uniformly across the entire survey volume, internal age spreads and older sub-populations within individual clusters are preserved. Components of larger structures that are classified as IAP are instead excluded; the impact of this choice, and the sensitivity of our
results to the adopted YP/BP threshold, are assessed in Sect.~\ref{sec:age_distribution_3}.

To analyse the three-dimensional structure of the LB, we adopt the dust-based model of \citet{o2024local}\footnote{Available at \url{https://doi.org/10.7910/DVN/INB1RB} (Harvard Dataverse).}, where the author used the high-resolution three-dimensional dust map of \cite{edenhofer2024parsec} to trace the dust shell that bounds the low-density cavity surrounding the Sun. The catalogue summarises the inferred LB shell on a full-sky Hierarchical Equal Area isoLatitude Pixelization \citep[\texttt{HEALPix},][]{gorski2005healpix}  tessellation, corresponding to a hierarchical equal-area pixelisation of the sphere, based on 12 base-resolution pixels with angular resolution controlled by the parameter ${\tt nside}$. For ${\tt nside}=256$, this provides a total of $n_{\rm LOS}=12\,{\tt nside}^2=786\,432$ equal-area lines of sight (LOS), where the factor 12 arises from the 12 base pixels of the \texttt{HEALPix} construction. We index these directions by $\ell\in\mathcal{L}\equiv\{1,\dots,n_{\rm LOS}\}$, where each index $\ell$ corresponds to one \texttt{HEALPix} pixel (i.e.\ one LOS). For each LOS $\ell$, the dataset reports the Galactic coordinates $(l_\ell,b_\ell)$ of the pixel centre and the associated heliocentric Cartesian direction/position vector $\mathbf{x}_\ell=(x_\ell,y_\ell,z_\ell)$. Along each $\ell$, the catalogue provides distance estimates that characterise the LB shell profile: the heliocentric distance to the density peak, denoted $d_{{\rm peak},\ell}$, as well as the inner and outer shell boundary radii, $d_{{\rm in},\ell}$ and $d_{{\rm out},\ell}$. For each of these distances, the corresponding reported uncertainties are $\sigma_{{\rm peak},\ell}$, $\sigma_{{\rm in},\ell}$, and $\sigma_{{\rm out},\ell}$. These quantities provide a compact, direction-dependent description of the LB geometry that we use in the analyses below.

The morphology of the shell along each $\ell$ is further summarised through quantities that describe the prominence and width of the detected feature in the dust profile: the expected number (or weight) of detected peaks (\texttt{npeak}) and its uncertainty, and an effective shell thickness (\texttt{thick}) with its uncertainty. In addition, the dataset includes LOS-integrated dust, extinction and mass-related summaries (e.g.\ \texttt{Ag} and \texttt{mass}) with corresponding uncertainties, and a local slope/contrast parameter (\texttt{gamma}) that quantifies how sharply the signal rises across the shell. Finally, the catalogue provides a local estimate of the shell orientation via the components of an approximate outward normal vector $(n_{x,\ell},n_{y,\ell},n_{z,\ell})$ and their uncertainties.

The distance of the shell from the origin ($d_{\mathrm{peak},\ell}$) spans a broad range, from $ 74$~pc up to $ 604$~pc, but the bulk of the distribution lies within $[141,216]$~pc (25th--75th quantiles), with median $173.25$~pc and mean $187.40$~pc. The inner and outer boundaries bracket the shell around similar characteristic scales: $d_{\rm inner}$ has median $154.67$~pc (mean $168.19$~pc), while $d_{\rm out,\ell}$ has median $191.2$~pc (mean $206.2$~pc). These values imply a typical radial thickness of order of a few tens of pc (median $d_{\rm out,\ell}-d_{\rm in,\ell}= 36.5$~pc; mean $= 38.0$~pc), with substantial LOS-to-LOS variation that mirrors the filamentary structure. Reported formal uncertainties are generally small for well-defined portions of the shell (median $\sigma_{{\rm peak,\ell}}=6.10$~pc, with 75\% of sightlines below $20.14$~pc; similarly, median $\sigma_{{\rm in,\ell}}=5.07$~pc and $\sigma_{{\rm out,\ell}}=7.24$~pc), but exhibit a pronounced high-uncertainty tail (means $\sim$15--19~pc and maximum $253$~pc). Table \ref{tab:lb_shell_distances_summary} reports the main statistics about these distances and their associated errors.
\begin{table}[t]
\centering
\caption{LB shell-distance summary statistics.}
\label{tab:lb_shell_distances_summary}
\setlength{\tabcolsep}{3.5pt}
\begin{tabular}{lcccccc}
\hline\hline
Variable & Min. & Q1 & Median & Mean & Q3 & Max. \\
\midrule
$d_{{\rm peak},\ell}$      & 74.33 & 141.08 & 173.25 & 187.40 & 215.58 & 604.33 \\
$d_{{\rm in},\ell}$        & 70.17 & 124.33 & 154.67 & 168.19 & 195.17 & 594.22 \\
$d_{{\rm out},\ell}$       & 77.00 & 157.60 & 191.20 & 206.20 & 238.30 & 617.90 \\
$\sigma_{{\rm peak},\ell}$ & 0.00  & 2.39   & 6.10   & 17.16  & 20.14  & 247.50 \\
$\sigma_{{\rm in},\ell}$   & 0.00  & 2.36   & 5.07   & 15.65  & 16.49  & 243.50 \\
$\sigma_{{\rm out},\ell}$  & 0.00  & 2.84   & 7.24   & 18.83  & 23.62  & 253.50 \\
\bottomrule
\end{tabular}
\tablefoot{
All quantities are expressed in pc.
Q1 and Q3 denote the first and third quartiles (25th and 75th percentiles), respectively.
The symbols $d_{\rm peak,\ell}$, $d_{\rm in,\ell}$, and
$d_{\rm out,\ell}$ denote the shell-peak, inner-boundary, and
outer-boundary distances along line of sight $\ell$; the
corresponding $\sigma$ quantities are their associated
uncertainties.
}
\end{table}

\begin{figure*}[h!]
\centering
\begin{minipage}[c]{0.45\textwidth}
  \centering
  \includegraphics[width=\textwidth]{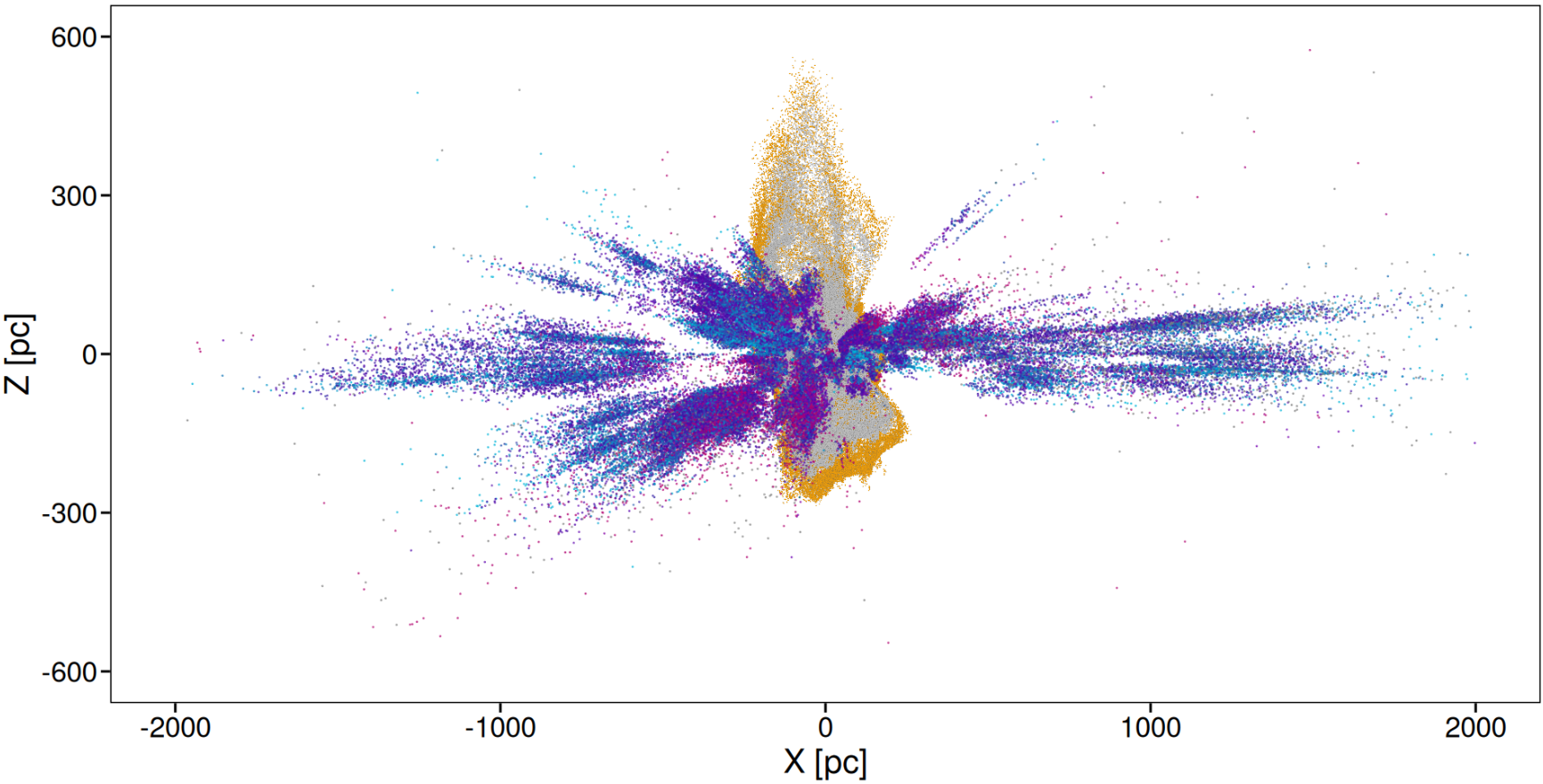}\par\vspace{0.2em}
  \includegraphics[width=\textwidth]{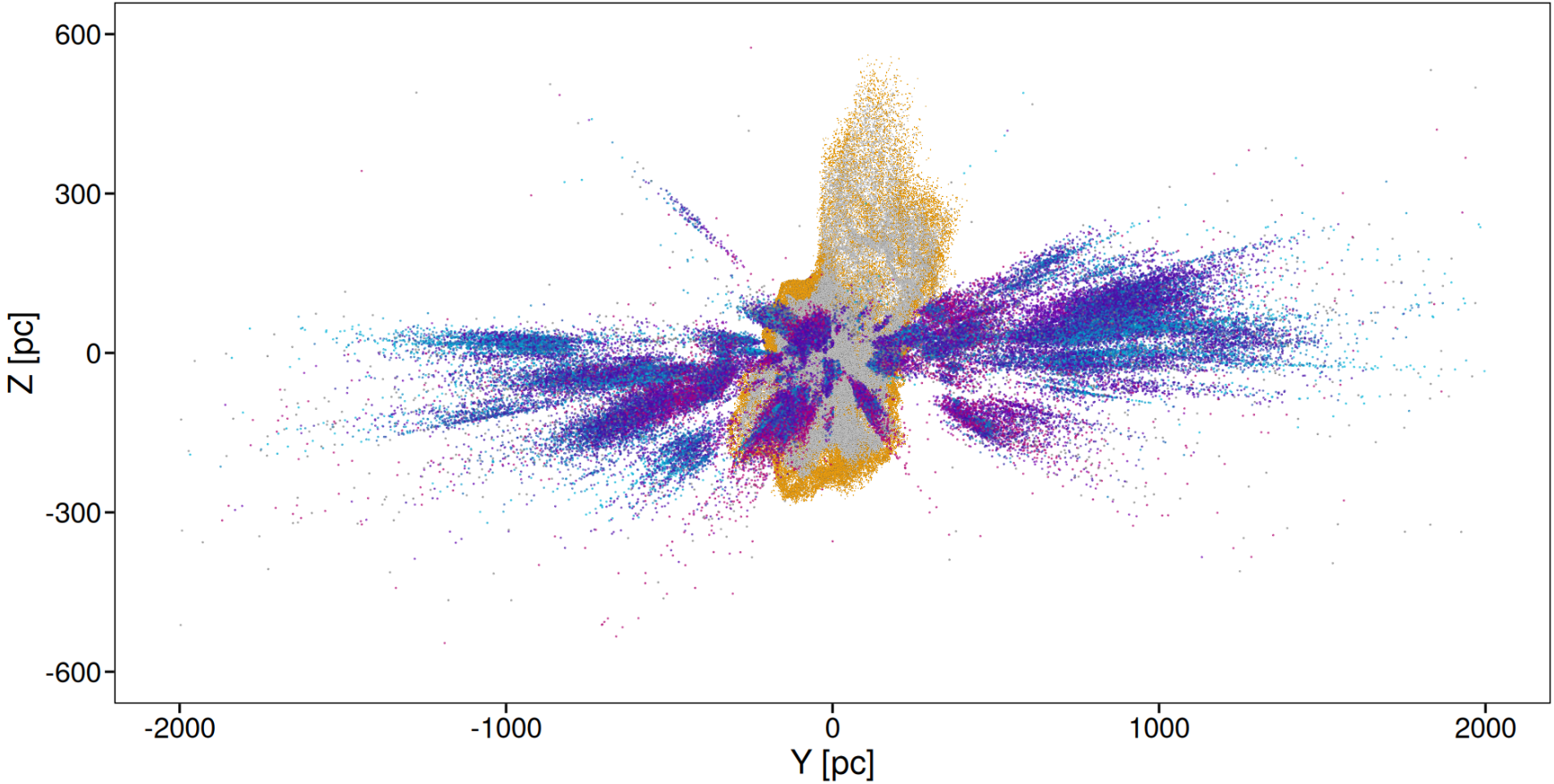}
\end{minipage}\hfill
\begin{minipage}[c]{0.53\textwidth}
  \centering
  \includegraphics[width=\textwidth]{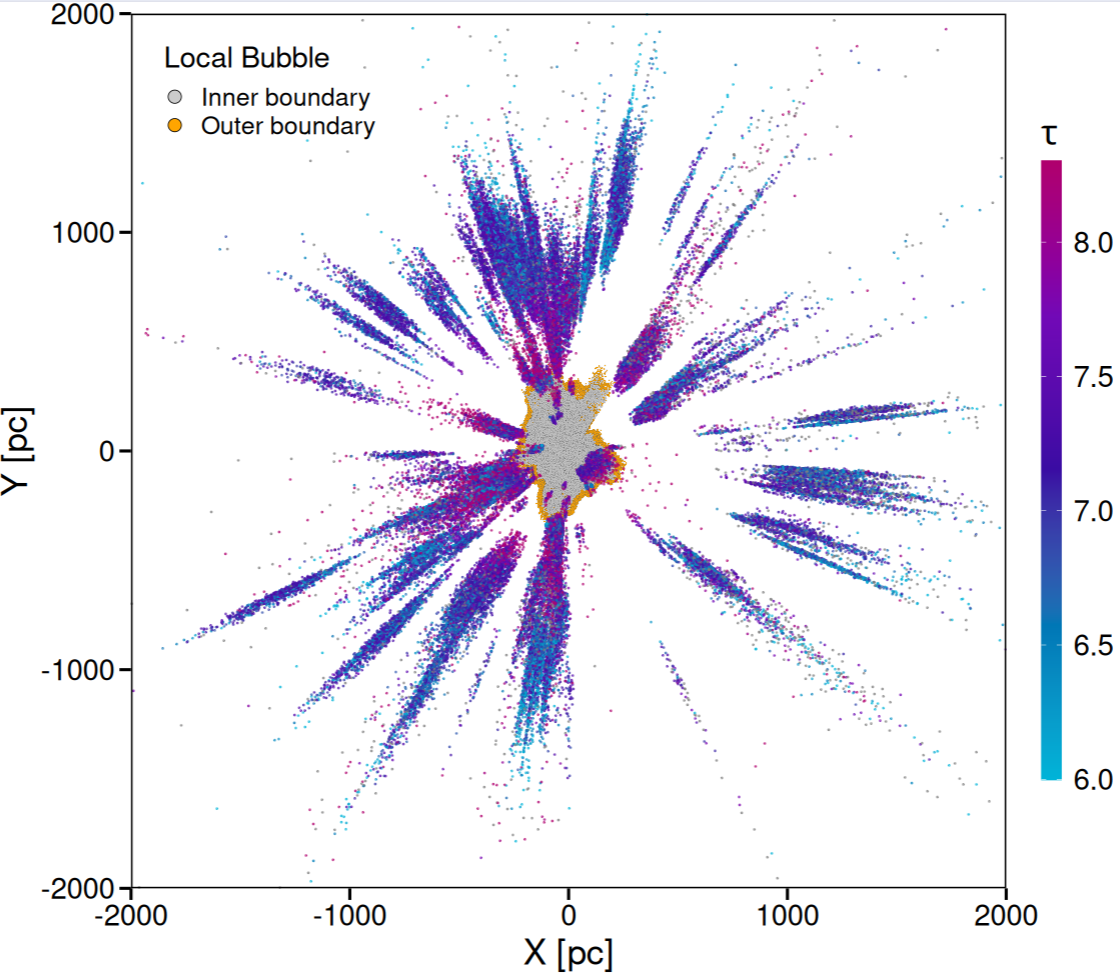}
\end{minipage}
\caption{Heliocentric Cartesian projections of the LB shell (inner boundary in grey, outer boundary in orange) overlaid with the stellar sample used in this work, restricted to the YP. Stellar points are colour-coded by $\tau$, highlighting age variations within the selected sample.}
\label{fig:LB_shell_YP}
\end{figure*}

Figure~\ref{fig:LB_shell_YP} shows the inner and outer shell boundaries $d_{{\rm in},\ell}$ and $d_{{\rm out},\ell}$, to highlight the finite thickness of the shell along each sightline, overlaid with the 98\,254 stars of the final YP working sample. Stars are displayed in heliocentric Cartesian coordinates and colour-coded by $\tau$, providing a compact visual summary of the age structure of the sample. For visual clarity, the plotted range in both $X$ and $Y$ is restricted to $[-2000,\,2000]$~pc; this excludes 415 stars with very large heliocentric distances, whose inclusion would otherwise compress the local region around the origin and hinder interpretation. These plots show that the LB shell is a genuinely local feature: it occupies the central few hundred parsecs around the Sun, whereas the YP sample extends to much larger heliocentric distances. Furthermore, the pronounced radially elongated structures visible in the stellar distribution are primarily driven by distance uncertainties in the \textit{Gaia}-based estimates, which propagate along the line of sight and generate anisotropic positional scatter in the heliocentric Cartesian projection. Figure~\ref{fig:LB_shell_YP} also shows that YP clusters at heliocentric distances of about 200--300\,pc tend to have older median ages than those at larger distances, a pattern that spatially resembles the ring-like distribution of the IAP in Fig.~\ref{fig:spatial_age_groups}. Because this could indicate a leakage of IAP-like clusters into the YP near the classification boundary, we test its dependence on the adopted YP/BP threshold in Sect.~\ref{sec:age_distribution_3}, and whether it corresponds to a genuine stellar overdensity in Appendix~\ref{sec:assesment_local_inner}.

\subsection{Inference on young cluster locations with respect to the LB}\label{sec:inference_LB}
In this section, we quantify how the YP is spatially distributed with respect to the LB by assigning, via Monte Carlo, to each star and then to each cluster, a probability of belonging to one of three spatial regions defined with respect to the LB position: inside the LB, interior (in), inside the shell of the LB, shell (sh), or outside the LB, outside (out). The LB geometry is treated as an external input, provided by the dust-based model from \citet{o2024local}, while the inferential target of this subsection is the estimation of star- and cluster-level region-membership probabilities after propagating the uncertainty in stellar distances and in the LOS-dependent LB shell boundaries. Our inference therefore combines stellar distance uncertainties ($r_{lo}$ and $r_{hi}$) with LOS-specific uncertainties on the LB inner and outer shell radii ($\sigma_{{\rm in},\ell}$ and $\sigma_{{\rm out},\ell}$).

For each $\ell=1,\dots,n_{\mathrm{LOS}}$, we define the unit direction vector
\begin{equation}
\mathbf{u}_{\ell} = \frac{\mathbf{x}_{\ell}}{\|\mathbf{x}_{\ell}\|},
\qquad \mathbf{x}_{\ell}=(x_{\ell},y_{\ell},z_{\ell}).
\end{equation}
Each star $i$ in the YP sample has heliocentric Cartesian coordinates $\mathbf{x}_i=(X_i,Y_i,Z_i)$ and corresponding direction $\mathbf{u}_i = \frac{\mathbf{x}_i}{\|\mathbf{x}_i\|}$. Since the adopted LB model is defined on a discrete \texttt{HEALPix} tessellation of the sphere, we associate each star to the nearest LOS through a nearest-neighbour search in direction space,
\[
\ell(i) = \arg\min_{\ell} \|\mathbf{u}_i-\mathbf{u}_{\ell}\|,
\]
and we inherit the corresponding LB boundary parameters $\left(d_{{\rm in},\ell(i)},d_{{\rm out},\ell(i)}\right)$ and uncertainties $\sigma_{{\rm in},\ell(i)}$ and $\sigma_{{\rm out},\ell(i)}$. This provides a star-specific approximation of the LB geometry along the line of sight most closely aligned with the observed stellar direction.

To assess the accuracy of this approximation, we compute the angular separation $\Delta\theta=\arccos\!\left(\mathbf{u}_i\cdot\mathbf{u}_{\ell(i)}\right)$ between each object and its assigned LOS, and convert it into a transverse offset at the LB distance. In our sample, the mean angular separation is $0.088^{\circ}$ (median $0.092^{\circ}$), with a 95th percentile of $0.136^{\circ}$ and a maximum of $0.160^{\circ}$, that is, typically only a few arcminutes from the LOS centre. Translating this into a physical offset at the shell peak distance gives a mean transverse mismatch of $0.266$~pc and a 95th percentile of $0.453$~pc. Even when evaluated at the heliocentric distances of the clusters, the transverse offset remains small (median $0.92$~pc; 95th percentile $2.33$~pc). These values are negligible relative to both the characteristic shell thickness (of the order of tens of parsecs) and the typical uncertainty scale of the inferred LB shell radii, indicating that the nearest-LOS assignment introduces only a minimal additional approximation error in the derived distances to the inner and outer shell boundaries.

To ease the notation, we suppress the explicit dependence of star-assigned LB quantities on the matched line-of-sight index $\ell(i)$. Specifically, LB shell distances are provided by the model on the LOS grid and are indexed by $\ell\in\mathcal{L}$ (e.g.\ $d_{{\rm in},\ell}$ and $d_{{\rm out},\ell}$). After matching each star $i$ to its nearest LOS, we inherit the corresponding LOS-level parameters and write the resulting star-level quantities using the subscript $(i)$:
\[
d_{{\rm in},(i)} \equiv d_{{\rm in},\ell(i)}, \qquad
d_{{\rm out},(i)} \equiv d_{{\rm out},\ell(i)},
\]
and analogously for the associated uncertainties,
\[
\sigma_{{\rm in},(i)} \equiv \sigma_{{\rm in},\ell(i)}, \qquad
\sigma_{{\rm out},(i)} \equiv \sigma_{{\rm out},\ell(i)}.
\]
Thus, the subscript $(i)$ denotes LB shell parameters assigned to star $i$ through the LOS matching described above. When referring to the corresponding distributions at the LOS and star levels, we use the shorthand notation $d_{{\rm in},{\rm LOS}}$ and $d_{{\rm in},{\rm star}}$ (and likewise for the other distances), to denote the empirical distributions induced by $\{d_{{\rm in},\ell}\}_{\ell\in\mathcal{L}}$ and $\{d_{{\rm in},(i)}\}_{i}$, respectively.

Focusing on stellar \cite{bail21} photogeometric distance, we retain the median and the lower/upper credible bounds for each star $i$, $(r_{{\rm med},i},r_{{\rm lo},i},r_{{\rm hi},i})$. For notational simplicity, in the remainder of the paper we denote the median distance by $r_i \equiv r_{{\rm med},i}$. To obtain a tractable sampling model that preserves the asymmetry of the distance distribution obtained by \cite{bail21}, we approximate the star distance distribution with a split-normal (two-piece normal) distribution centred at $r_{{\rm med},i}$, whose left/right standard deviations are calibrated using the relation between a standard normal deviate and the 84th percentile:
\begin{equation}
\sigma_{\mathrm{left},i}=\frac{r_{i}-r_{{\rm lo},i}}{z_{0.84}},
\quad
\sigma_{\mathrm{right},i}=\frac{r_{{\rm hi},i}-r_{i}}{z_{0.84}},
\quad
z_{0.84}\equiv |\Phi^{-1}(0.84)|,
\end{equation}
where $\Phi^{-1}$ is the standard normal quantile function. This construction reproduces the quoted 16--84\% spread while allowing for asymmetric uncertainties about the median. We emphasise that we do not reconstruct the full posterior distance distribution of each star; rather, we use the published summary statistics from \citet{bail21} and adopt a split-normal distribution as a practical approximation for uncertainty propagation. We then generate Monte Carlo realisations \citep{metropolis1949} of the stellar distance by sampling a two-piece normal distribution centred at $r_i$ with left/right scales
$\sigma_{\mathrm{left},i}$ and $\sigma_{\mathrm{right},i}$ as defined above.
\begin{equation}
\hat{r}_i^{(s)} \sim \mathrm{SplitNormal}\!\left(\mu=r_i,\sigma_{\mathrm{left},i},\sigma_{\mathrm{right},i}\right).
\end{equation}
For the LB boundaries along the matched LOS, we model the inner and outer radii as independent Gaussian perturbations around their reported means:
\begin{equation}
\hat{d}_{{\rm in},(i)} \sim \mathcal{N}\!\left(d_{{\rm in},(i)},\,\sigma_{{\rm in},(i)}^2\right),\qquad
\hat{d}_{{\rm out},(i)} \sim \mathcal{N}\!\left(d_{{\rm out},(i)},\,\sigma_{{\rm out},(i)}^2\right),
\end{equation}
truncated to enforce physical constraints $\hat{d}_{{\rm in},(i)}\ge 0$ and $\hat{d}_{{\rm out},(i)}\ge 0$.
Additionally, for each Monte Carlo draw we ensure $\hat{d}_{{\rm out},(i)}\ge \hat{d}_{{\rm in},(i)}$, so that the shell is always well-defined. Also in this case, the Gaussian assumption should be interpreted as a pragmatic local approximation based on the reported shell distances and their uncertainties, rather than as a full probabilistic model for the LB geometry. The truncation and ordering constraints ensure physically admissible realisations of the shell boundaries.

We then propagate these uncertainties through Monte Carlo sampling. For each star $i$, we draw $B_1 = 200$ joint realisations
\begin{equation}
\left\{\hat{r}_{i}^{(b_1)},\hat{d}_{{\rm in},{(i)}}^{(b_1)},\hat{d}_{{\rm out},{(i)}}^{(b_1)}\right\}_{b_1=1}^{B_1},
\end{equation}
and classify each realisation into one of three mutually exclusive regions:
\begin{align}
\mathcal{I}_{(i)}^{(b_1)} &: \hat{r}_{i}^{(b_1)} < \hat{d}_{{\rm in},{(i)}}^{(b_1)} \quad \text{(interior)},\\
\mathcal{S}_{(i)}^{(b_1)} &: \hat{d}_{{\rm in},{(i)}}^{(b_1)} \le \hat{r}_{i}^{(b_1)} \le \hat{d}_{{\rm out},{(i)}}^{(b_1)} \quad \text{(shell)},\\
\mathcal{O}_{(i)}^{(b_1)} &: \hat{r}_{i}^{(b_1)} > \hat{d}_{{\rm out},{(i)}}^{(b_1)} \quad \text{(outside)}.
\end{align}
The star-level membership probabilities are estimated as Monte Carlo frequencies,
\begin{align}
p_{{\rm in},i} &= \frac{1}{B_1}\sum_{b_1=1}^{B_1} \mathbb{I}\!\left(\mathcal{I}_{(i)}^{(b_1)}\right),\\
p_{{\rm sh},i} &= \frac{1}{B_1}\sum_{b_1=1}^{B_1} \mathbb{I}\!\left(\mathcal{S}_{(i)}^{(b_1)}\right),\\
p_{{\rm out},i} &= \frac{1}{B_1}\sum_{b_1=1}^{B_1} \mathbb{I}\!\left(\mathcal{O}_{(i)}^{(b_1)}\right),
\label{eq:star_region_probs}
\end{align}

which satisfy $p_{{\rm in},i}+p_{{\rm sh},i}+p_{{\rm out},i}=1$. In other words, each probability is the relative frequency with which the star is classified as interior, shell, or outside across the $B_1$ Monte Carlo realisations, and therefore represents an empirical estimate of its membership uncertainty. The choice $B_1=200$ was guided by a sensitivity analysis based on increasing Monte Carlo sizes, starting from $B_1=100$ and then progressively increasing the number of draws until the resulting star-level membership probabilities stabilised. Specifically, for successive values of $B_1$, we monitored the median absolute change in the estimated probabilities across stars and regions, and selected the smallest value such that this quantity fell below a tolerance threshold of $\epsilon=0.01$. Although, in principle, region-membership probabilities could be derived analytically under strong parametric assumptions on the joint distribution of stellar distances and shell-boundary estimates, it would require restrictive assumptions (e.g.\ simple distributional forms, tractable dependence structure, and closed-form evaluation of ordered probability events). We therefore adopted a Monte Carlo approach, since it is more flexible and transparent in this setting: it directly propagates the joint uncertainty in the stellar and shell quantities, accommodates potentially non-Gaussian or asymmetric uncertainty patterns, and avoids relying on analytically inconvenient or potentially misspecified distributional assumptions. When a single-label assignment is needed, we use the maximum a posteriori (MAP) region obtained as $\arg\max\{p_{{\rm in},i},p_{{\rm sh},i},p_{{\rm out},i}\}$, while all inferential results can retain the full probability vector. Aggregating these probabilities over the full stellar sample provides the expected number of stars in each region $R\in\{{\rm in},{\rm sh},{\rm out}\}$ (i.e. $\mathbb{E}[n_R] \;=\; \sum_{i=1}^{n^{\mathrm{YP}}} p_{R,i}$).

Let cluster $\mathrm{cl}$ contain $n_\mathrm{cl}$ stars from the YP sample. To propagate star-level uncertainty to the cluster scale, we treat each star as contributing probabilistically to the three regions and compute expected region counts, $\mathbb{E}[n_{\mathrm{cl},R}] = \sum_{i\in \mathrm{cl}} p_{R,i}$, where  $R\in\{{\rm in},{\rm sh},{\rm out}\}$.
Normalising by the number of contributing stars provides cluster-level membership probabilities $p_{R, \mathrm{cl}} = \frac{1}{n_\mathrm{cl}}\sum_{i\in \mathrm{cl}} p_{R,i}$, interpretable as the expected fraction of cluster members lying in each LB-defined region after propagating distance and shell-boundary uncertainties. This aggregation is transparent, avoids hard assignments at the stellar level, and naturally down-weights ambiguous stars (for which $p_{R,i}$ is diffuse). Figure~\ref{fig:flowchart_lb_membership} in Appendix~\ref{app:supplementary} provides a flowchart of the Monte Carlo procedure used to assign YP stars and clusters to the three LB regions.

\begin{table*}[t]
\centering
\caption{Cluster-level properties of the YP.}
\label{tab:yp_cluster_summary}
\setlength{\tabcolsep}{3.8pt}
\renewcommand{\arraystretch}{1.08}
\begin{tabular}{*{13}{c}}
\hline\hline
Cl. ID & $n_{\rm cl}$ & $n_{{\rm c},age}$ & $\mathrm{med}(\tau)$ & $r_{\rm cl}$ [pc] & $X_{\rm cl}$ [pc] & $Y_{\rm cl}$ [pc] & $Z_{\rm cl}$ [pc] & $p_{{\rm in},cl}$ & $p_{{\rm sh},cl}$ & $p_{{\rm out},cl}$ & $n^{\rm HS}_{\rm int}$ & $n^{\rm HS}_{\rm sh}$ \\
\midrule
161 &  665 &  468 & 6.527 & 1211.7 & 1111.5 & -481.3 & -33.1 & 0            & $7.52\times10^{-6}$ & 0.999992 &   0 &   0 \\
172 &  515 &  410 & 7.132 & 1069.0 & 1008.8 & -351.6 & -39.6 & $5.83\times10^{-5}$ & $1.94\times10^{-5}$ & 0.999922 &   0 &   0 \\
207 & 2398 & 1439 & 6.964 &  143.0 &  133.8 &  -19.4 &  46.8 & 0.157        & 0.253        & 0.590    & 351 & 617 \\
$\dots$ & $\dots$ & $\dots$ & $\dots$ & $\dots$ & $\dots$ & $\dots$ & $\dots$ & $\dots$ & $\dots$ & $\dots$ & $\dots$ & $\dots$ \\
\bottomrule
\end{tabular}
\tablefoot{
Only the first three rows are shown; the complete table is
available at the CDS. The quantity $n_{\mathrm{cl}}$ is the total number of cluster members, while $n_{\mathrm{cl,age}}$ is the number retained for the age-distribution analysis after applying the photometric quality criteria described in Appendix~\ref{sec:age_validation}. The probabilities $p_{\rm int,cl}$, $p_{\rm sh,cl}$,
and $p_{\rm out,cl}$ are the expected fractions of members in
the interior, shell, and outside regions and sum to one up to
rounding. The quantities $n_{\rm int}^{\rm HS}$ and
$n_{\rm sh}^{\rm HS}$ are the numbers of members in stable
interior and shell hotspot sectors. Stellar age is expressed as
$\tau=\log(t/\mathrm{yr})$.
}
\end{table*}

Applying the probabilistic classification to the YP stellar sample ($n^{\mathrm{YP}}=98\,254$) provides a strongly outside-dominated distribution with respect to the LB. Summing the star-level membership probabilities, we obtain expected region counts of $\mathbb{E}[n_{\rm in}]=4\,022$, $\mathbb{E}[n_{\rm sh}]=2\,523$, and $\mathbb{E}[n_{\rm out}]=91\,709$, corresponding to 4.1\%, 2.57\% and 93.33\% respectively. Only 6.67\% of the YP stars have non-negligible expected membership in the interior and shell regions combined, consistent with the LB being a genuinely local structure compared to the full spatial extent of the YP sample. Conversely, using the MAP rule to assign each star to its most probable region, we obtain $n_{\rm in}=4\,047$, $n_{\rm sh}=2\,475$ and $n_{\rm out}=91\,732$. The discrepancy with the expected counts arises from the small subset of stars whose posterior membership is not strongly concentrated on a single region (i.e. stars for which two region probabilities are similar). In such cases, the expected-count approach spreads fractional membership across competing regions, whereas the MAP rule allocates the full unit weight to the single region with the highest probability, thereby inducing small differences in the region totals. We define star $i$ as uncertain when the difference between the highest and the second-highest region probabilities is small

\begin{equation}
\begin{split}
R_i^\star &\equiv \arg\max_{R\in\{{\rm in},{\rm sh},{\rm out}\}} p_{R,i}, \\[1ex]
\Delta p_i &\equiv p_{R_i^\star,i} - \max_{\substack{R\in\{{\rm in},{\rm sh},{\rm out}\} \setminus\{R_i^\star\}}} p_{R,i} \;<\; 0.05.
\end{split}
\label{eq:uncertain_stars}
\end{equation}

Under this definition, we find only 241 uncertain objects (0.245\% of the sample). These ambiguous cases split approximately evenly between the interior--shell boundary (120 stars) and the shell--outside boundary (121 stars), indicating that uncertainty is concentrated near the LB interfaces, as expected.

\begin{figure}[t]
    \includegraphics[width=\linewidth]{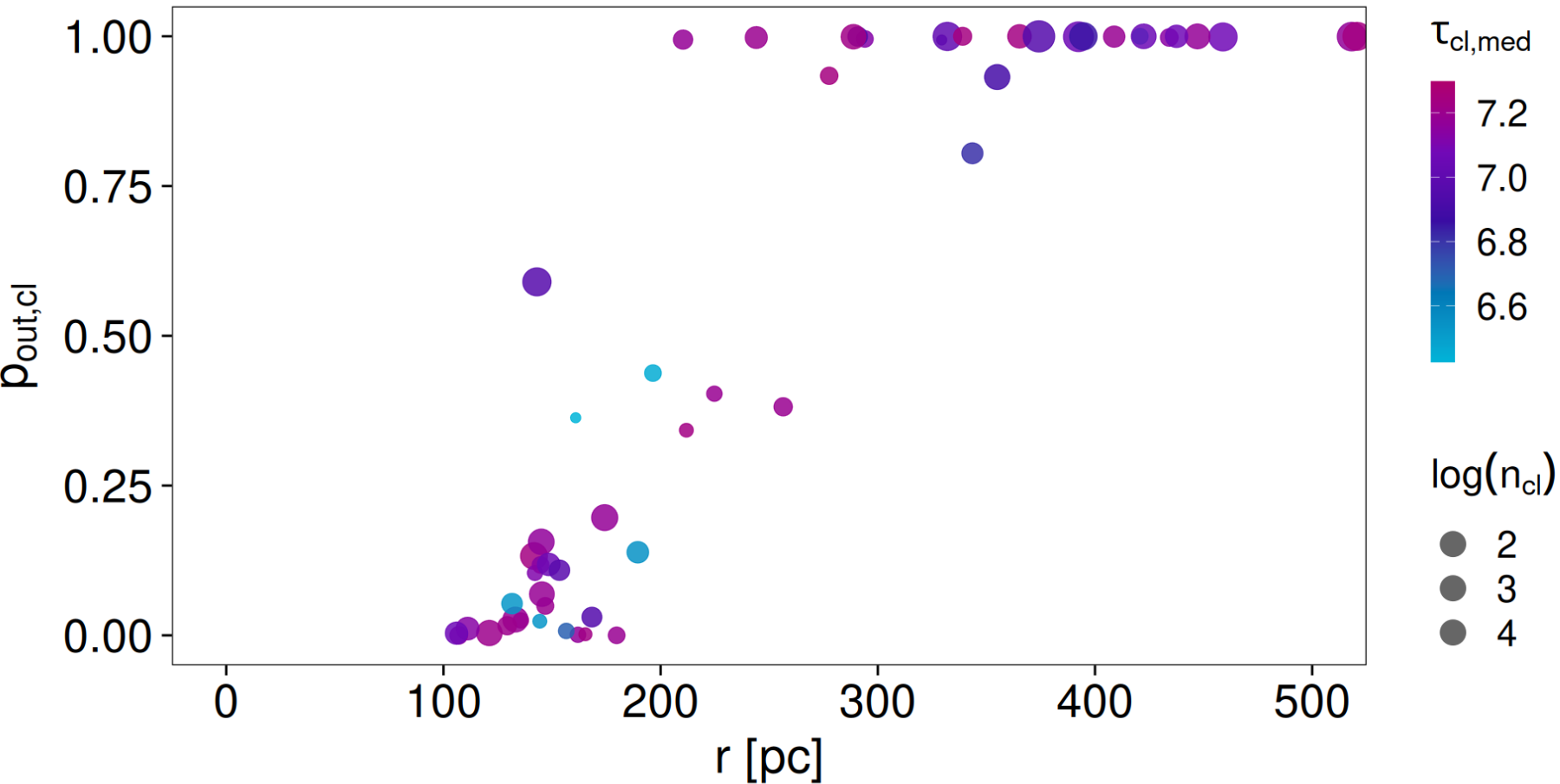}
    \makebox[\linewidth][l]{\includegraphics[width=0.87\linewidth]{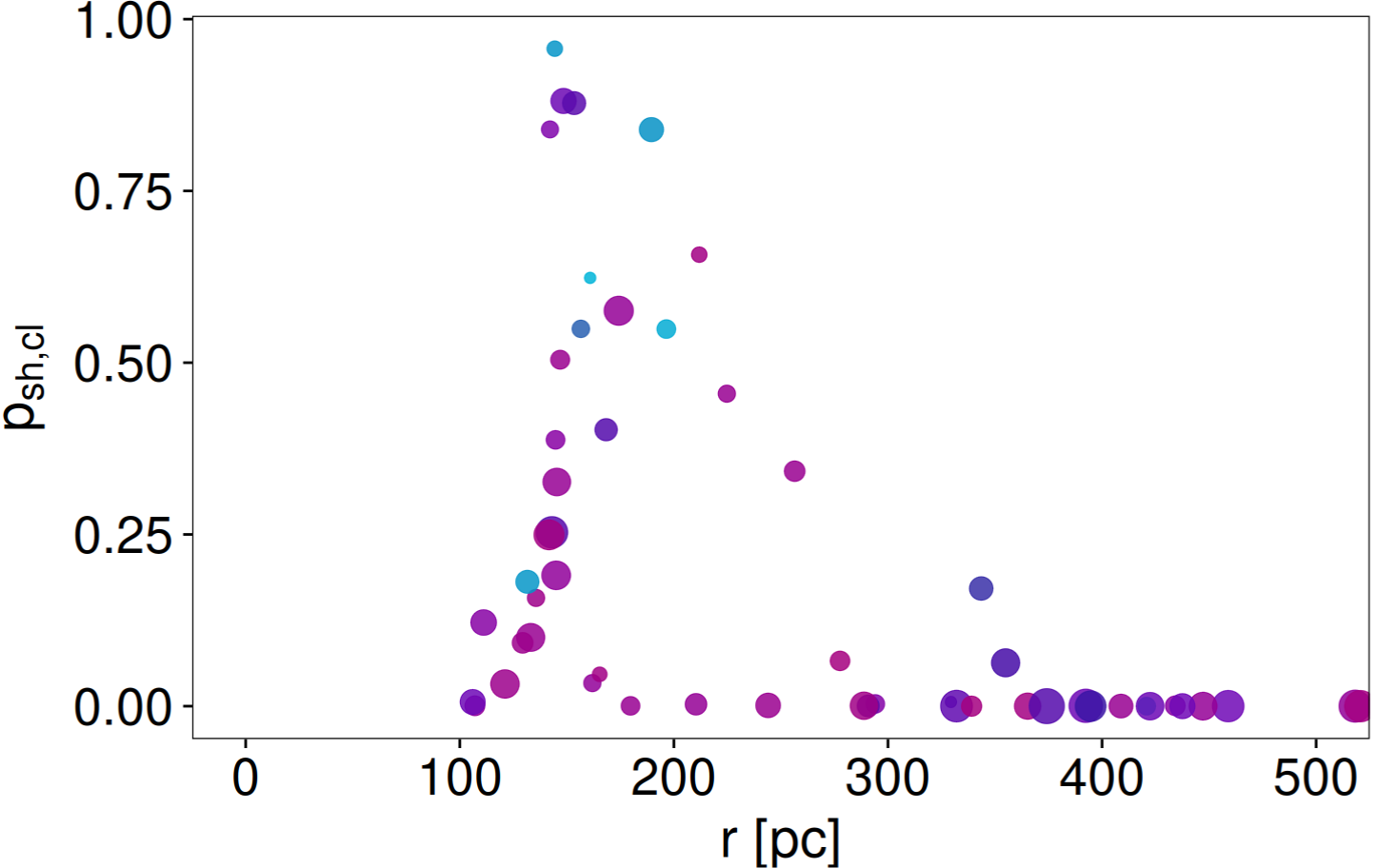}}
    \centering
    \makebox[\linewidth][l]{\includegraphics[width=0.87\linewidth]{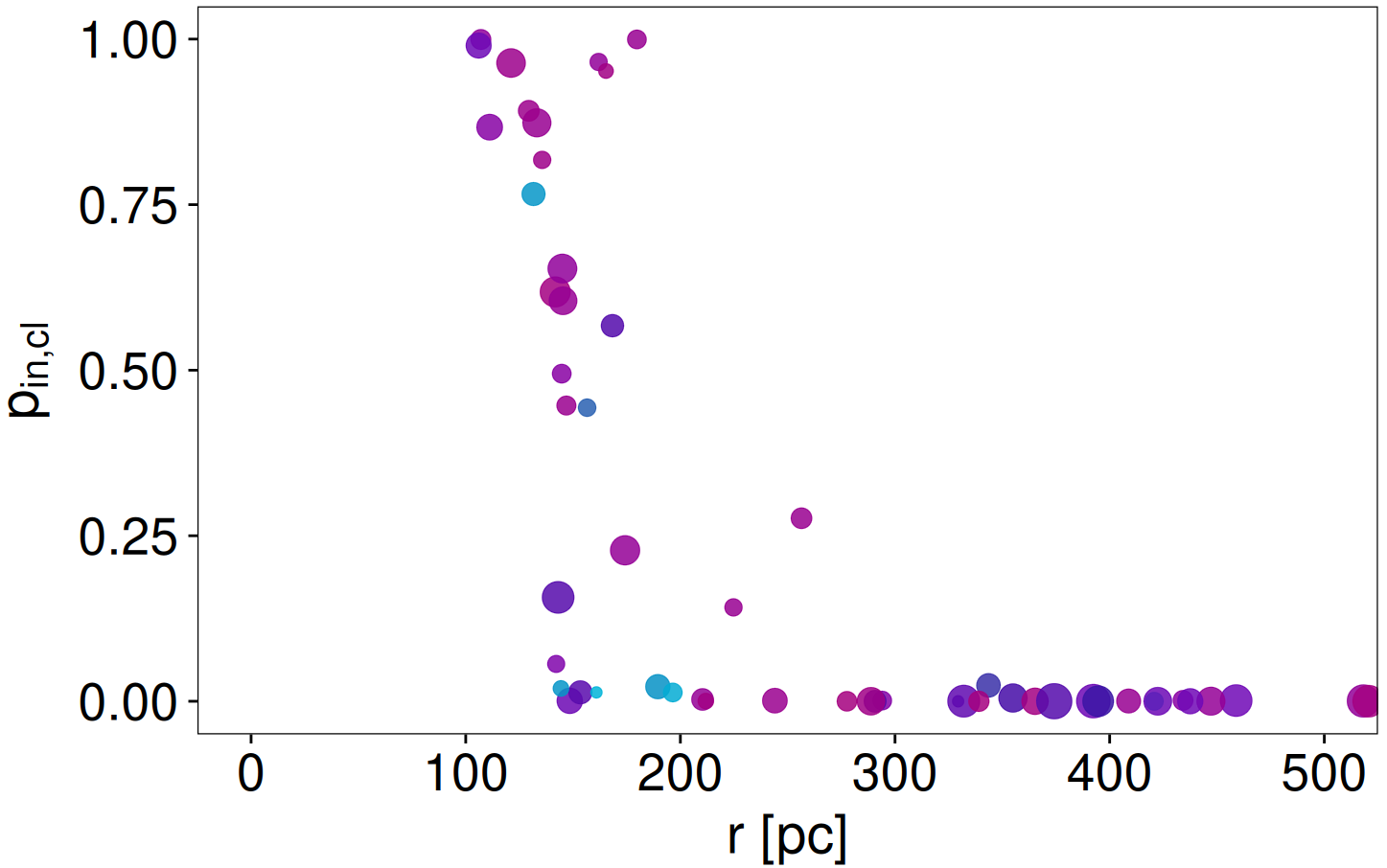}}
    \caption{Cluster-level membership probabilities relative to the LB regions as a function of heliocentric cluster distance $r_{\rm cl}$. Points correspond to YP clusters; marker size scales with $\log(\rm n_{\rm cl})$, where $n_{\rm cl}$ is the number of stars belonging to the cl-th cluster, and colours indicate the median cluster age $\tau_{\rm cl,med}$. The displayed range is restricted to $r_{\rm cl} \le 500$ pc; clusters at larger distances are omitted as they are almost exclusively outside-dominated, with $p_{\rm out,cl} \simeq 1$.}
    \label{fig:LB_cluster_probs_vs_r}
\end{figure}

Focusing on the cluster level, Fig.~\ref{fig:LB_cluster_probs_vs_r} shows the inferred membership probabilities $p_{in, \mathrm{cl}}$, $p_{sh, \mathrm{cl}}$, and $p_{out, \mathrm{cl}}$ as a function of the heliocentric distance of each cluster centroid, for the 134 YP clusters. To better display the transition between the interior, shell, and outside regimes, the figure is restricted to $r_{\mathrm{cl}}\leq 500$ pc. Clusters at larger distances are not displayed because they are almost exclusively outside-dominated, with $p_{\mathrm{out},cl}\simeq 1$.
The trends are qualitatively as expected for a local cavity: clusters at large heliocentric distances are overwhelmingly outside-dominated (with $p_{{\rm out},\mathrm{cl}}\approx 1$), whereas clusters with substantial probability of belonging to the interior or to the shell are confined to the local volume. The shell-associated clusters occupy a comparatively narrow range in $r$ and show intermediate-to-high values of $p_{{\rm sh},\mathrm{cl}}$, while the interior-associated clusters typically exhibit elevated $p_{{\rm in},\mathrm{cl}}$ at similarly local distances. Table~\ref{tab:yp_cluster_summary} reports, for each YP cluster, the number of members, the number of stars with age estimates, the median logarithmic age and distance, the Cartesian centroid, the three regional membership fractions, and the numbers of members falling in the interior and shell hotspot sectors. Although the YP sample is defined through a cluster-level classification, the subsequent spatial analyses are deliberately conducted at the stellar level because their inferential target is the observed stellar point pattern relative to the LB geometry. Consequently, cluster richness is retained rather than normalised: richer clusters contribute more points because they represent a larger fraction of the observed young-star population. The resulting hotspot and CSR analyses should therefore be interpreted as describing the spatial concentration of catalogue stars, rather than the spatial distribution of clusters or of independent star-formation events. Dependence among stars belonging to the same cluster is part of the observed small-scale structure, while CSR is used only as a geometric reference model.

\section{Results} \label{sec:results}
\subsection{YP spatial distribution inside the LB}
\label{subsec:interior_hotspots}
In this section, we focus on the subset of YP stars that are most likely to lie inside the LB cavity (i.e.\ the $n_{\rm in}=4\,047$ stars assigned to the interior by the MAP rule). We use complete spatial randomness restricted to the LB interior as a geometric null reference, namely the null model of a homogeneous Poisson point process within the cavity, where homogeneous means that the point density is spatially constant so that, conditional on the number of points, all locations inside the cavity are equally likely (no preferred regions or gradients in point density). Here CSR should be understood only as a geometric null reference, not as a realistic physical model for the small-scale distribution of young stars. Its role is to test whether, after accounting for the irregular shape of the LB interior, the observed stars are distributed simply in proportion to the available volume or instead show additional directional concentration. We then search for angular sectors exhibiting statistically significant over-densities (hotspots) relative to the interior volume implied by the LB model. Both analyses require an angular partition of the domain: because the LB interior has an irregular, direction-dependent boundary, it is inconvenient to work directly with its 3D geometry, and we instead discretise the sky into angular cells (sectors) within which the interior volume and expected counts can be computed in a straightforward way.

To define a coarse angular partition of the sky, we re-bin the original \texttt{HEALPix} tessellation of the LB model, which is given at resolution $N_{\rm side}=256$ and therefore consists of $n_{\mathrm{LOS}} = 12\,N_{\rm side}^2 = 786\,432$ fine lines of sight, into a much coarser tessellation with $N_{\rm side} = 2$, yielding $S = 12\,N_{\rm side}^2 = 48$ equal-area sectors. Thus, $n_{\mathrm{LOS}}$ denotes the number of fine \texttt{HEALPix} sightlines used to describe the LB geometry, whereas $S$ denotes the number of coarse angular sectors used in the hotspot analysis. Each coarse sector subtends $4\pi/48 \approx 0.262$ sr, corresponding to approximately $859.4$ deg$^2$. The choice of $N_{\rm side}=2$ was guided by a sensitivity analysis based on alternative angular resolutions, specifically $N_{\rm side}=1,2,4$. The case $N_{\rm side}=1$ provided only 12 sectors and therefore an excessively coarse partition, which tended to merge distinct directional features and smooth out localised anisotropies. Conversely, $N_{\rm side}=4$ provided 192 sectors, resulting in a much finer partition with smaller expected sector volumes and counts, and consequently less stable inference at sector level. We therefore adopted $N_{\rm side}=2$ as a compromise between angular resolution and statistical stability. Each star $i$ is assigned to a sector by first matching it to its nearest LB sightline as described previously and then inheriting the sector label of that sightline. Formally, if $\ell(i)$ denotes the matched LOS index for star $i$, we set
$s_i \;=\; s\!\big(\ell(i)\big)\in\{1,\dots,S\}$,
where $s(\cdot)$ maps a LOS index to its corresponding coarse \texttt{HEALPix} sector. For each sector $s$, we approximate the LB-interior volume subtended by that sector by summing the volumes of the LOS cones whose directions fall in $s$. Let $\mathcal{L}_s\subset\mathcal{L}$ denote the subset of LOS indices $\ell$ assigned to sector $s$. Since each LOS corresponds to an equal solid angle $\Delta\Omega=4\pi/n_{\rm LOS}$, and considering $d_{{\rm in},\ell}$, which represents the inner-shell (cavity) radius along LOS $\ell$, the interior volume associated with sector $s$ is approximated by
\begin{equation}
V_s \;\approx\; \sum_{\ell\in\mathcal{L}_s}\frac{\Delta\Omega}{3}\,d_{{\rm in},\ell}^3.
\label{eq:Vs}
\end{equation}
We define the CSR baseline sector probabilities as the corresponding volume fractions, $q_{\rm in,s} \;=\; \frac{V_s}{\sum_{s=1}^S V_s},\; s=1,\dots,S$, so that $\sum_{s=1}^S q_{\rm in,s}=1$.

Let $n_{\rm in}$ denote the total number of YP stars classified as interior (e.g.\ under the MAP rule), and let $n_{\rm in,s}$ be the number of such interior stars whose directions fall in sector $s$, collected in $\mathbf{n_{\rm in}}=(n_{\rm in,1},\dots,n_{\rm in,S})$. Under CSR restricted to the LB interior (i.e.\ points uniform in volume within the cavity), conditional on $n_{\rm in}$ the sector counts are approximately multinomial:
\begin{equation}
\mathbf{n_{\rm in,s}}\,\big|\,n_{\rm in}
\;\sim\; \mathrm{Multinomial}\!\left(n_{\rm in},\,\mathbf{q_{\rm in,s}}\right),
\qquad \mathbf{q_{\rm in,s}}=(q_{\rm in,1},\dots,q_{\rm in,S}).
\label{eq:multinomial_null}
\end{equation}

\begin{figure}[t]
    \centering
    \includegraphics[width=0.9\linewidth]{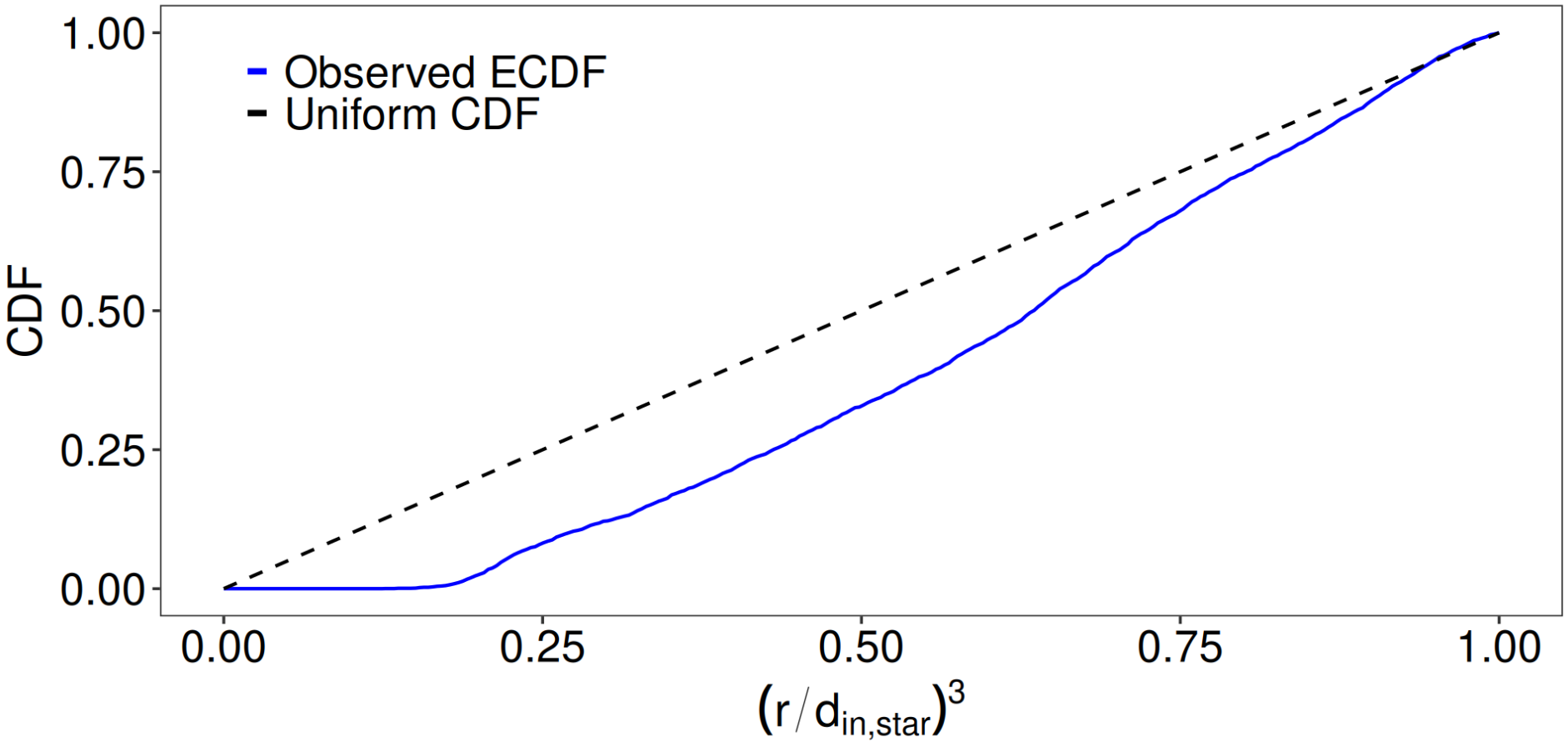}
    \includegraphics[width=0.9\linewidth]{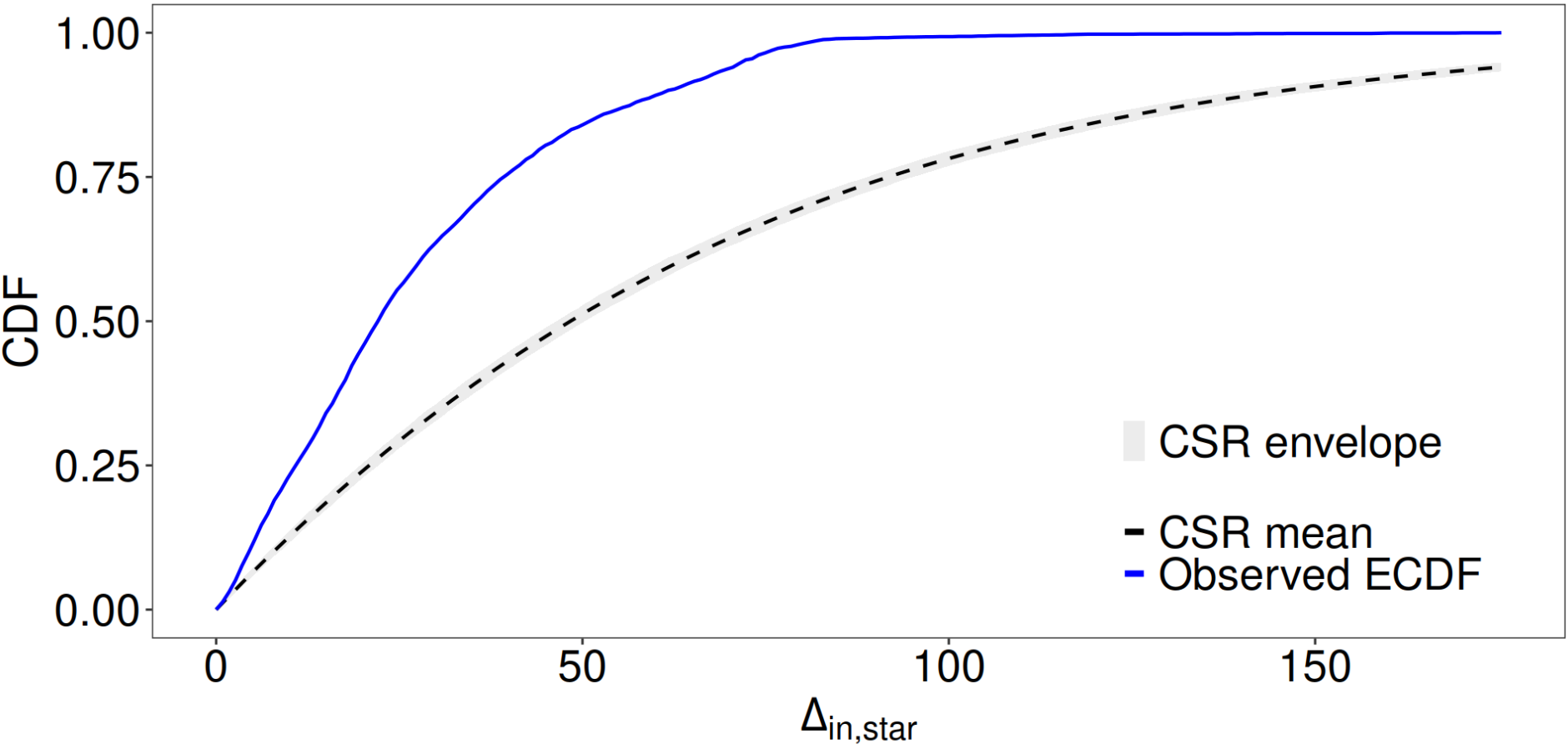}
    \caption{\textit{Top panel}: CDF of $\left(\frac{r}{d_{\mathrm{in,star}}}\right)^3$ (blue) compared to $\mathcal{U}(0,1)$ (black). The strong deviation (KS $D=0.186$, $p<2.2\times 10^{-16}$) indicates that interior stars are not distributed as CSR within the LB interior when pooling across $\ell$. \textit{Bottom panel}: CDF of star distance from inner LB boundary ($\Delta_{\mathrm{in,star}}$) in blue, compared to the CSR Monte Carlo mean in black and pointwise 95\% envelope (grey band). The observed CDF is systematically above the CSR mean, consistent with interior stars being preferentially close to the inferred boundary.}
    \label{fig:test1_interior_u}
\end{figure}

Conditionally on a fixed LOS $\ell$, CSR in the interior implies that the radial coordinate within the truncated cone is uniform in volume. Equivalently, the transformed variable
\begin{equation}
\left(\frac{r}{d_{\mathrm{in,star}}}\right)^3
\;\in[0,1]
\end{equation}
should be approximately $\mathcal{U}(0,1)$ when pooling stars across LOS. A complementary diagnostic considers the distance of an interior star to the inner boundary along its LOS, $\Delta_{\mathrm{in,star}} \;=\; d_{\mathrm{in,star}} - r \;>\; 0$. Under CSR in the interior, conditional on LOS, $r$ has density $f(r|d_{\mathrm{in,star}})=3r^2/d_{\mathrm{in,star}}^3$ on $[0,d_{\mathrm{in,star}}]$, which induces a characteristic distribution for $\Delta_{\mathrm{in,star}}$. Because the $\ell$-dependent $d_{\mathrm{in},LOS}$ distribution is highly non-uniform, we evaluate this null by Monte Carlo: we repeatedly simulate CSR interior points by sampling $\ell$ with weight proportional to $d_{\mathrm{in},\ell}^3$ (interior volume contribution) and then drawing $d_{\mathrm{in},\ell}U^{1/3}$ with $U\sim\mathcal{U}(0,1)$, providing synthetic samples of $\Delta_{\mathrm{in,star}}$. The upper panel of Fig.~\ref{fig:test1_interior_u} shows the empirical Cumulative Distribution Function (CDF) of $\left(\frac{r}{d_{\mathrm{in,star}}}\right)^3$ of the interior stars against the uniform CDF. The one-sample Kolmogorov--Smirnov (KS) test \citep{massey1951} strongly rejects $\mathcal{U}(0,1)$ ($KS=0.186$, $p<2.2\times 10^{-16}$), indicating a systematic departure from a naive CSR-in-interior baseline. Conversely, the lower panel of Fig.~\ref{fig:test1_interior_u} compares the observed CDF of $\Delta_{\mathrm{in,star}}$ to the Monte Carlo mean and a pointwise 95\% envelope. The observed curve lies well outside the CSR envelope, indicating that interior stars tend to lie closer to the boundary than expected under CSR-in-interior.

Since we established that stars inside the LB are not uniformly distributed, we next investigate whether this departure from uniformity is associated with specific directions, that is, whether some angular sectors contain an excess of interior stars relative to what would be expected under directional homogeneity. Conceptually, our goal is to compare the observed angular distribution of stars plausibly located inside the LB with a null model in which interior stars are distributed across sectors only according to the reference sector probabilities under CSR within the LB interior. Because region membership is uncertain at the stellar level, we avoid relying on a single hard classification and instead propagate this uncertainty throughout the directional analysis by means of multiple imputation (MI) \citep{rubin1987,rubin1996} based on the probabilities $(p_{\mathrm{in},i},p_{\mathrm{sh},i},p_{\mathrm{out},i})$.

For each imputation $\mathrm{m_i}=1,\dots,M_I$ (with $M_I=200$, selected after a sensitivity analysis to ensure the stability of the inferential quantities), we draw a region label
\begin{equation}
R_i^{(\mathrm{mi})} \sim \mathrm{Categorical}\!\left(p_{\mathrm{in},i},p_{\mathrm{sh},i},p_{\mathrm{out},i}\right),
\end{equation}
and retain the imputed interior set $\mathcal{I}^{(\mathrm{mi})}=\{i:R_i^{(\mathrm{mi})}=\mathrm{in}\}$ with size $n_{\mathrm{in}}^{(\mathrm{mi})}$.
We then compute sector counts $n_{\mathrm{in,s}}^{(\mathrm{mi})}=\sum_{i\in\mathcal{I}^{(\mathrm{mi})}}\mathbb{I}\{s(i)=s\}$ and compare them to the multinomial CSR-interior null with $n_{\mathrm{in}}$ fixed at $n_{\mathrm{in}}^{(\mathrm{mi})}$. For each imputation we evaluate a global discrepancy statistic of chi-square type \citep{pearson1900}
\begin{equation}
T^{(\mathrm{mi})}_{\mathrm{obs}}=\sum_{s=1}^S \frac{\left(n_{\mathrm{in,s}}^{(\mathrm{mi})}-n_{\mathrm{in}}^{(\mathrm{mi})}q_{\rm in,s}\right)^2}{n_{\mathrm{in}}^{(\mathrm{mi})}q_{\rm in,s}},
\end{equation}
and estimate an empirical $p$-value by Monte Carlo \citep{phipson2010} using $999$ multinomial replicates. We also compute local one-sided empirical $p$-values per sector for enrichment and depletion,
\begin{equation}
p^{(\mathrm{mi})}_{s,\mathrm{enrich}}=\mathbb{P}\!\left(n^{\mathrm{sim}}_{\mathrm{in,s}} \ge n^{(\mathrm{mi})}_{\mathrm{in,s}}\right),\qquad
p^{(\mathrm{mi})}_{s,\mathrm{depl}}=\mathbb{P}\!\left(n^{\mathrm{sim}}_{\mathrm{in,s}} \le n^{(\mathrm{mi})}_{\mathrm{in,s}}\right).
\end{equation}
Within each imputation, the sector-level $p$-values are adjusted for multiple testing using the Benjamini--Hochberg false-discovery-rate procedure \citep{benjamini1995controlling}. A sector is considered significantly enriched in a given imputation when its adjusted enrichment $p$-value is smaller than $0.05$. We define a sector as a stable hotspot if it is significant for enrichment in at least 80\% of imputations.

The hotspot search identifies six stable hotspot sectors: $s \in \{12,13,20,27,28,33\}$,
each significant for enrichment in all imputations. Under the MAP classification, these six hotspots contain 4005 of the 4047 interior stars, corresponding to 98.96\%. After propagating region-membership uncertainty through MI, the mean fraction of interior stars lying in these stable hotspot sectors is 96.29 $\pm$ 0.14\%, with a 95\% imputation interval of 96.03–96.52\%. It is important to emphasise that all sectors were included in the hotspot search; subsequent sector-wise comparisons are restricted to the data-driven stable hotspots, whereas the remaining sectors were not excluded a priori, but did not show significant and persistent enrichment relative to the CSR benchmark and contained only a small, spatially dispersed fraction of the interior star population. Table~\ref{tab:hotspot_summary_xyz} reports, for each stable hotspot sector, the observed interior count $n_{\mathrm{in},s}$, the CSR baseline probability $q_{\mathrm{in},s}$, the median enrichment ratio across imputations, the Cartesian coordinate ranges, and the mean Galactic direction and heliocentric distance of the contributing stars. For completeness, the table also reports the mean Galactic coordinates of the stars in each sector; these were obtained from the circular mean direction on the sphere, so as to properly account for the angular nature of Galactic longitude and latitude. The strongest hotspots are sectors 13, 20 and 28, with mean ratios greater than 20, indicating localised interior concentrations far above what would be expected from interior volume alone.

Based on the dominant named clusters contributing to each sector and on the mean Galactic coordinates reported in Table~\ref{tab:hotspot_summary_xyz}, sectors 12, 13, 20, 27, and 28 fall on the Sco-Cen/Lupus/Ophiuchus side of the cavity, while sector 33 points towards Taurus. In particular, the dominant contributors include Upper Centaurus--Lupus (Sco-Cen), Lupus, and Ophiuchus, all of which are benchmark nearby star-forming complexes in the solar neighbourhood.

\begin{table*}[t]
\centering
\caption{Stable hotspot sectors in the LB interior.}
\label{tab:hotspot_summary_xyz}
\setlength{\tabcolsep}{3.2pt}
\renewcommand{\arraystretch}{1.12}
\begin{tabular}{cl*{15}{c}}
\hline\hline
$s$ & Region & $n_{\mathrm{in},s}$ & $q_{\mathrm{in},s}$
& $\mathrm{ratio}_s$
& \multicolumn{3}{c}{$X\,[\mathrm{pc}]$}
& \multicolumn{3}{c}{$Y\,[\mathrm{pc}]$}
& \multicolumn{3}{c}{$Z\,[\mathrm{pc}]$}
& $\bar l\,[^\circ]$ & $\bar b\,[^\circ]$
& $\bar r\,[\mathrm{pc}]$ \\
\cline{6-8}\cline{9-11}\cline{12-14}
 & & & & & min & mean & max & min & mean & max
 & min & mean & max & & & \\
\hline
12 & UCL & 30 & 0.00260 &  2.96 &   80.9 &   96.0 &  116.1 &  -50.7 &  -43.1 &  -34.7 &   41.6 &   47.5 &   54.2 & 335.8 &  24.3 & 114.0 \\
13 & US & 388 & 0.00452 & 23.03 &   97.2 &  128.8 &  149.2 &  -42.8 &  -17.2 &    1.3 &   10.3 &   36.8 &   43.5 & 352.3 &  15.9 & 133.8 \\
20 & UCL & 1723 & 0.00807 & 50.19 &   49.9 &   95.8 &  138.4 & -128.9 &  -84.2 &  -44.0 &   16.9 &   35.5 &   56.7 & 318.4 &  15.3 & 132.8 \\
27 & LCC &  808 & 0.01024 & 18.63 &   37.9 &   56.6 &   92.5 & -150.2 &  -98.5 &  -82.6 &  -47.3 &   10.7 &   35.4 & 299.9 &   5.1 & 113.8 \\
28 & UCL & 908 & 0.00902 & 24.30 &   92.9 &  132.3 &  175.8 &  -84.2 &  -51.3 &  -16.2 &  -14.7 &   27.5 &   50.1 & 338.7 &  11.1 & 143.4 \\
33 & Tau-Aur & 148 & 0.00811 &  4.48 & -179.6 & -141.8 & -117.4 &   -8.6 &   10.7 &   26.4 &  -48.6 &  -27.4 &  -12.4 & 175.2 & -11.4 & 143.8 \\
\bottomrule
\end{tabular}
\tablefoot{The quantity $s$ is the \texttt{HEALPix} sector identifier;
$n_{\rm in,s}$ is the observed number of interior stars,
$q_{\rm in,s}$ is the sector probability under the
complete-spatial-randomness reference, and
$\mathrm{ratio}_{\rm in,s}$ is the observed-to-expected count
ratio. The columns for $X$, $Y$, and $Z$ report the minimum,
mean, and maximum stellar coordinates, while
$\bar l$, $\bar b$, and $\bar r$ are the mean Galactic
direction and heliocentric distance. US denotes Upper Scorpius,
UCL Upper Centaurus--Lupus, LCC Lower Centaurus--Crux, and
Tau-Aur Taurus--Auriga.}
\end{table*}

\begin{figure*}[t]
    \centering
    \includegraphics[width=0.345\textwidth]{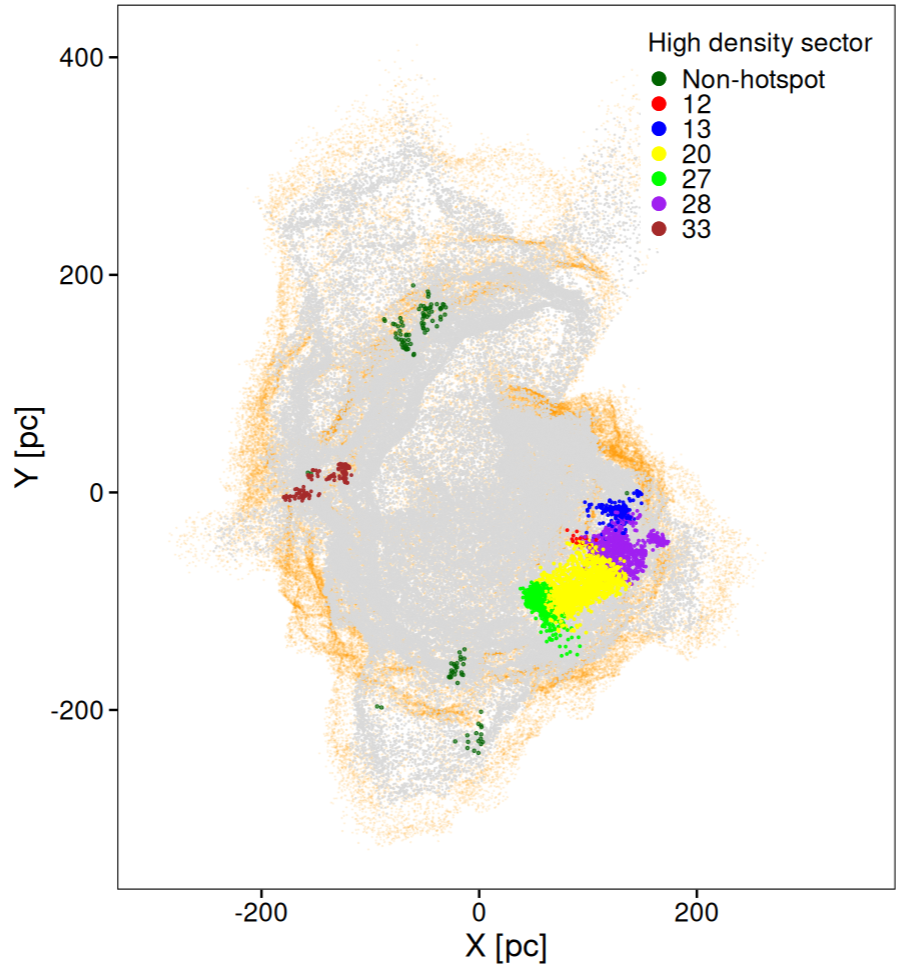}\hfill
    \includegraphics[width=0.275\textwidth]{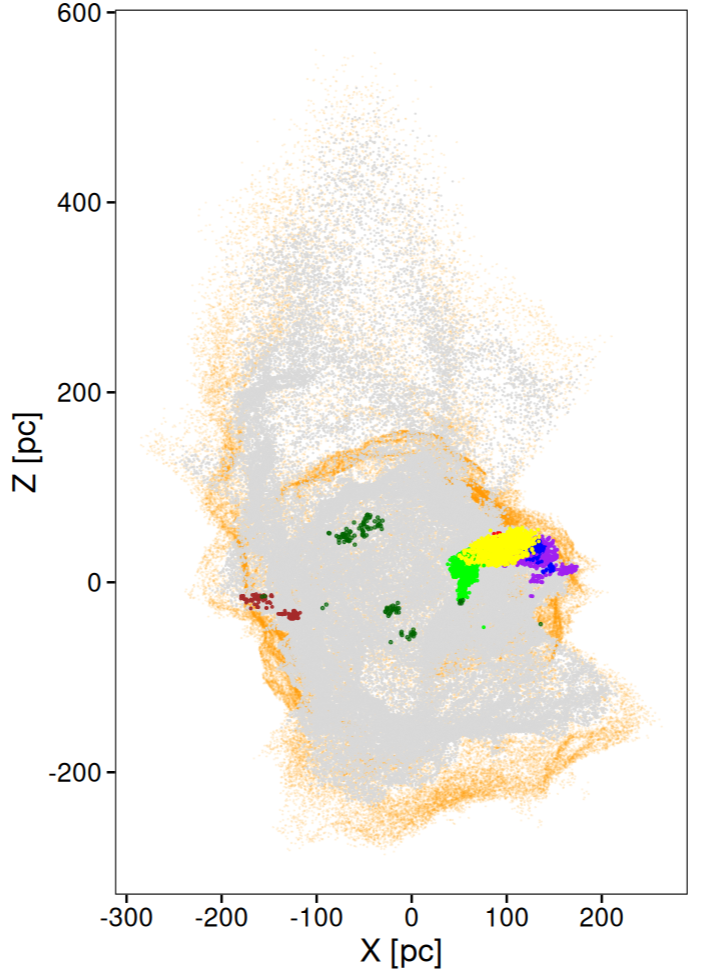}\hfill
    \includegraphics[width=0.345\textwidth]{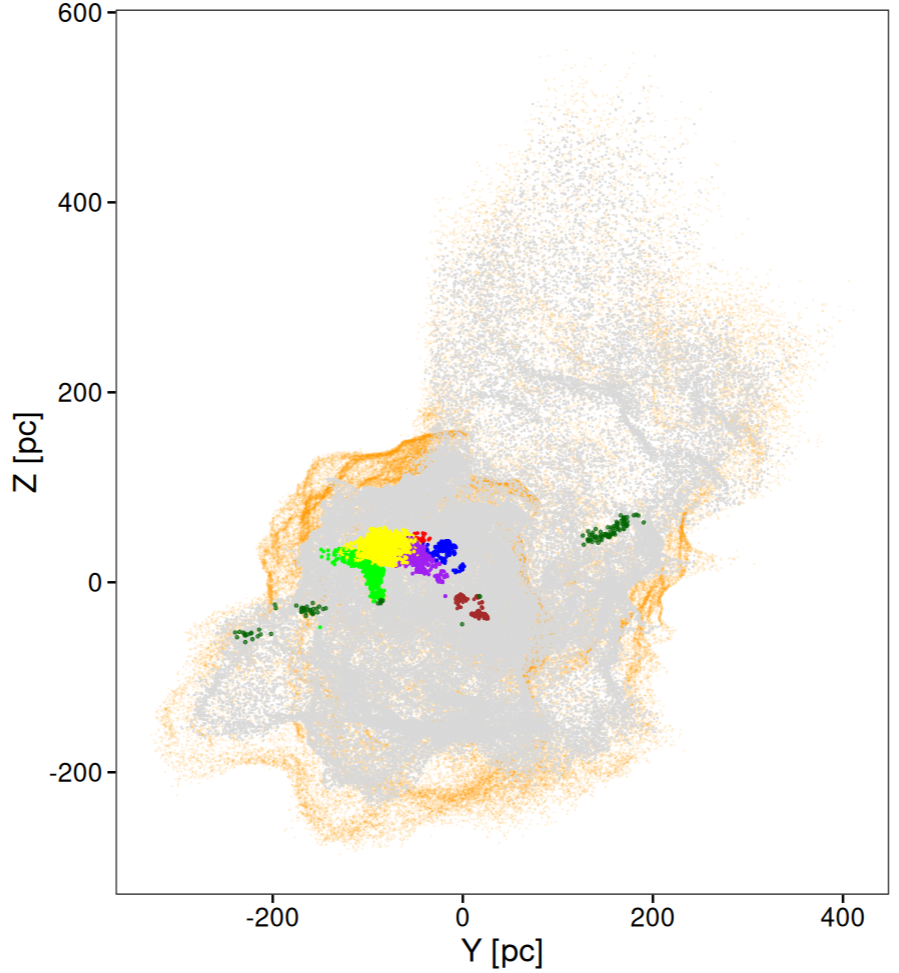}
    \caption{Hotspot sectors for interior stars projected onto heliocentric Cartesian planes (XY, XZ, YZ). Coloured points show stars in the six stable enriched \texttt{HEALPix} sectors ($12,13,20,27,28,33$); dark green points are interior stars outside hotspots. The LB shell is shown in the background (inner/outer boundaries).}
    \label{fig:hotspots_in_xyz}
\end{figure*}

Figure~\ref{fig:hotspots_in_xyz} visualises the spatial localisation of stars in the stable hotspot sectors in heliocentric Cartesian coordinates. Stars are coloured by hotspot membership. The hotspots correspond to compact, anisotropic concentrations within the LB interior: most of the enriched sectors cluster along a restricted region of the cavity. This localisation is consistent with the interior-only CSR diagnostics above, which indicate a systematic preference for small $\Delta_{\mathrm{in,star}}$ and hence a concentration near the inner boundary.

\begin{figure}[h!]
    \centering
    \includegraphics[width=0.95\linewidth]{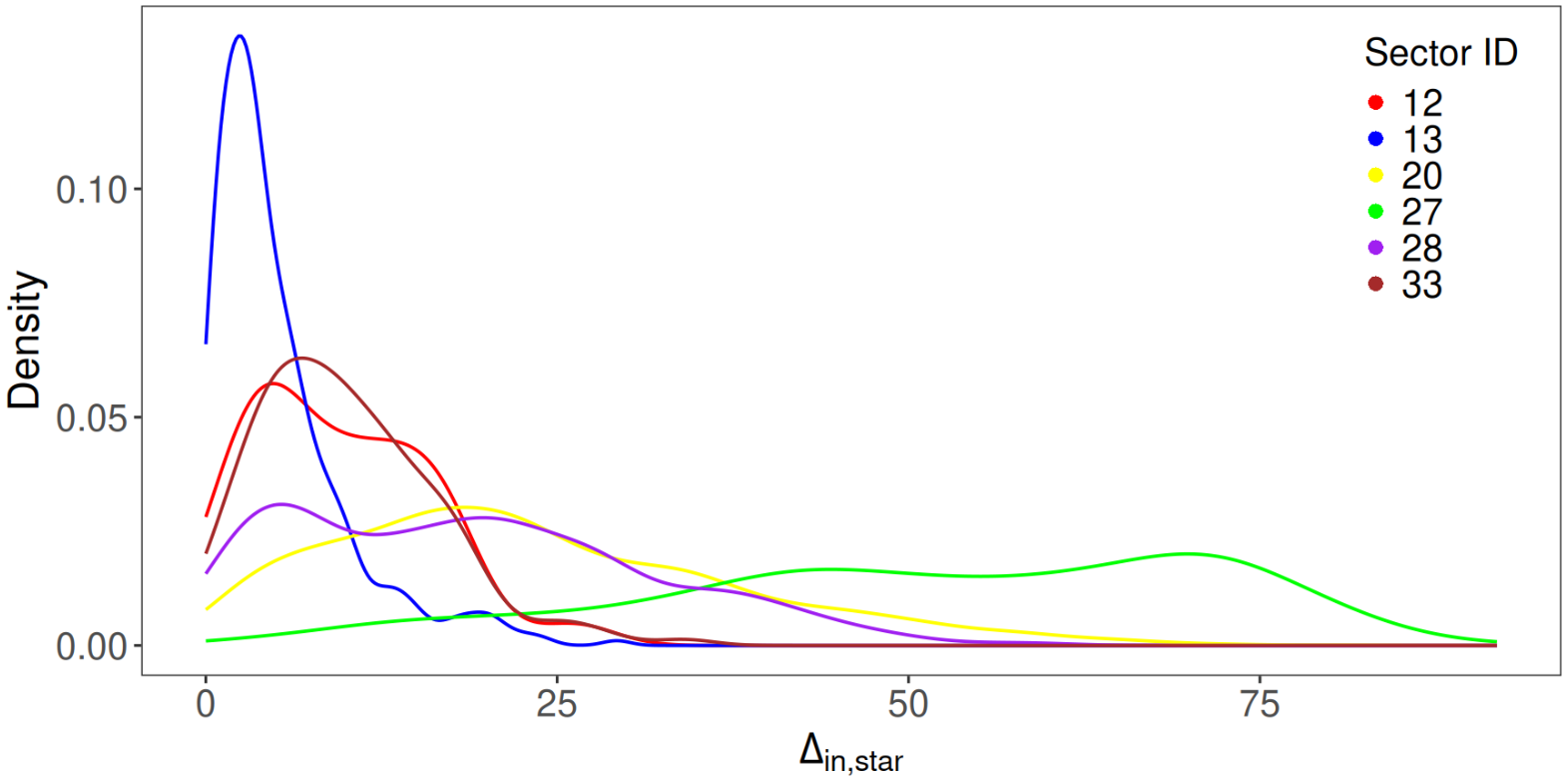}
    \caption{Kernel density estimates of the distance from the inner LB boundary, $\Delta_{\rm in,star}=d_{\rm in,star}-r$ [pc], for interior stars in the stable hotspot sectors.}
    \label{fig:hotspot_dshell_density}
\end{figure}

Finally, Fig.~\ref{fig:hotspot_dshell_density} compares the distribution of $\Delta_{\mathrm{in,star}}$ among interior stars across the hotspot sectors. The sector-specific densities differ markedly, indicating heterogeneity not only in angular occupancy but also in typical proximity to the boundary. In particular, some hotspot sectors peak at very small $\Delta_{\mathrm{in,star}}$ (stars lying close to the inferred wall), while others show broader distributions extending to larger distances from the boundary. Because $\Delta_{\mathrm{in,star}}$ is non-negative by definition for interior stars, the exact shape of the smoothed densities near $\Delta_{\mathrm{in,star}}=0$ should be interpreted only descriptively. In particular, Fig.~\ref{fig:hotspot_dshell_density} is intended to compare the relative concentration of interior stars close to the inferred inner boundary across hotspot sectors, rather than to imply a continuous physical density profile across the shell interface. This pattern suggests that the hotspot signal is not purely driven by variations in $d_{\mathrm{in}}$ across the sky (which are already accounted for in $q_{\mathrm{in},s}$), but reflects additional clustering of YP stars within the interior volume.

\subsection{YP spatial distribution inside the LB shell}
\label{subsec:yp_shell_hotspots}
We next apply the same MI hotspot procedure described in the previous subsection, but restricting the analysis to YP stars classified as belonging to the LB shell. In this case we focus exclusively on the spatial inhomogeneity across sky sectors, testing whether the shell population is consistent with a CSR-like null that predicts sector occupancies proportional to the expected shell volume in each \texttt{HEALPix} sector. The MI step propagates the per-star regional membership uncertainty by repeatedly drawing region labels from the posterior probabilities $(p_{\mathrm{in},i},p_{\mathrm{sh},i},p_{\mathrm{out},i})$ and re-computing sector-level enrichment. As in Sect.~\ref{subsec:interior_hotspots}, the
sector-level $p$-values are adjusted within each imputation using
the Benjamini--Hochberg false-discovery-rate procedure.

\begin{figure*}[t]
\centering
\includegraphics[width=0.345\textwidth]{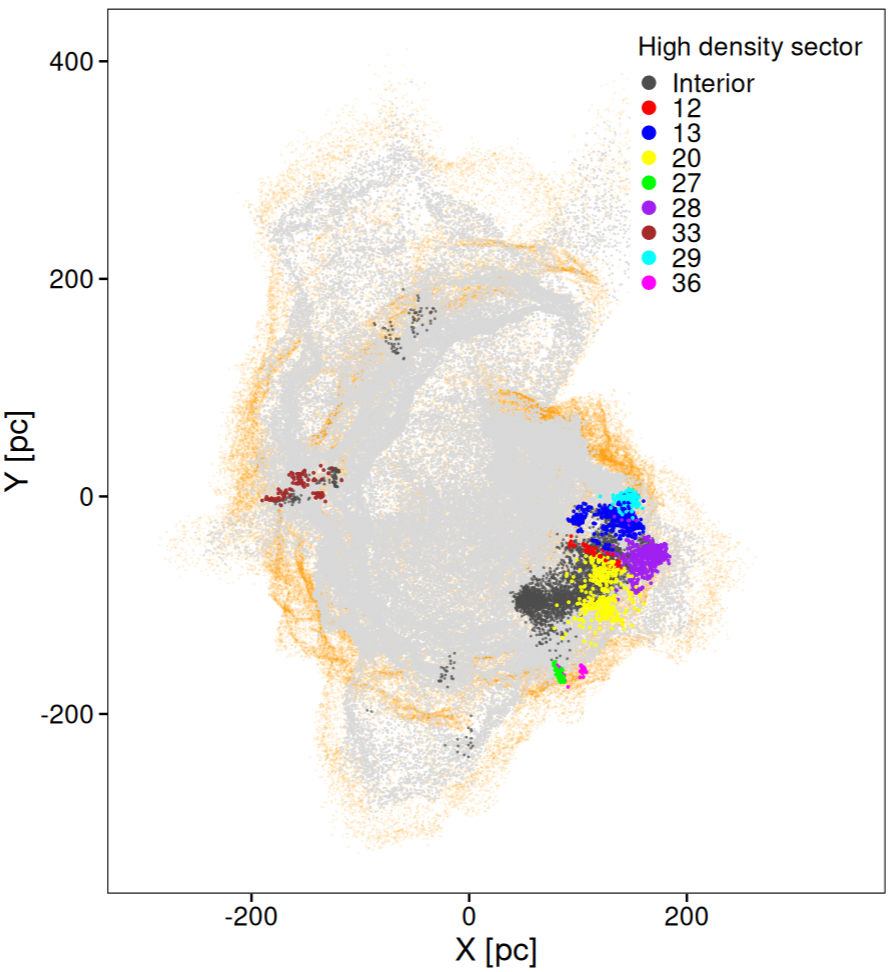}\hfill
\includegraphics[width=0.27\textwidth]{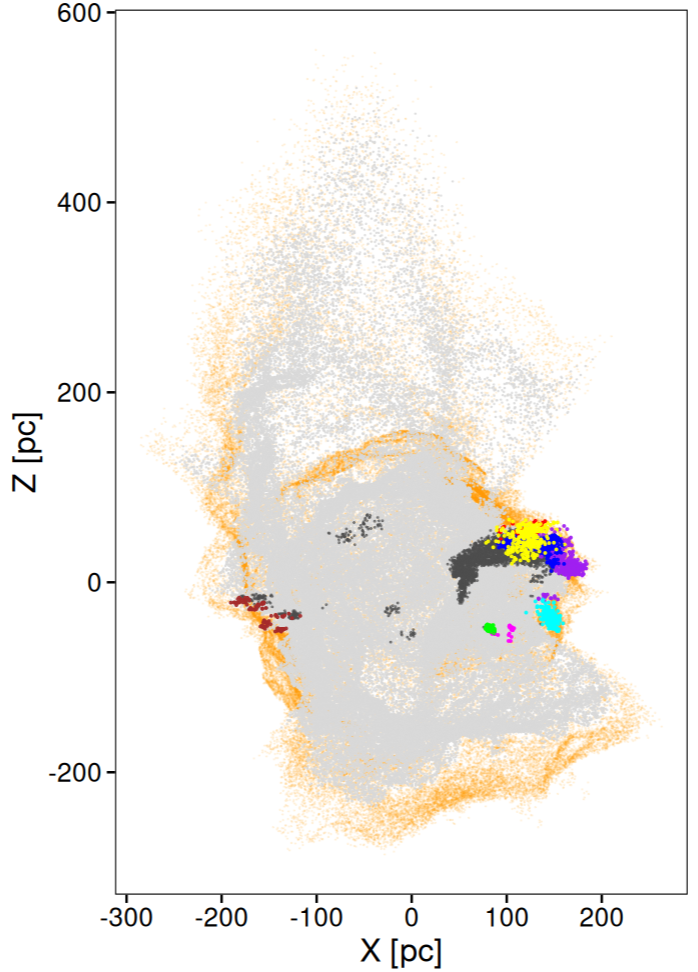}\hfill
\includegraphics[width=0.345\textwidth]{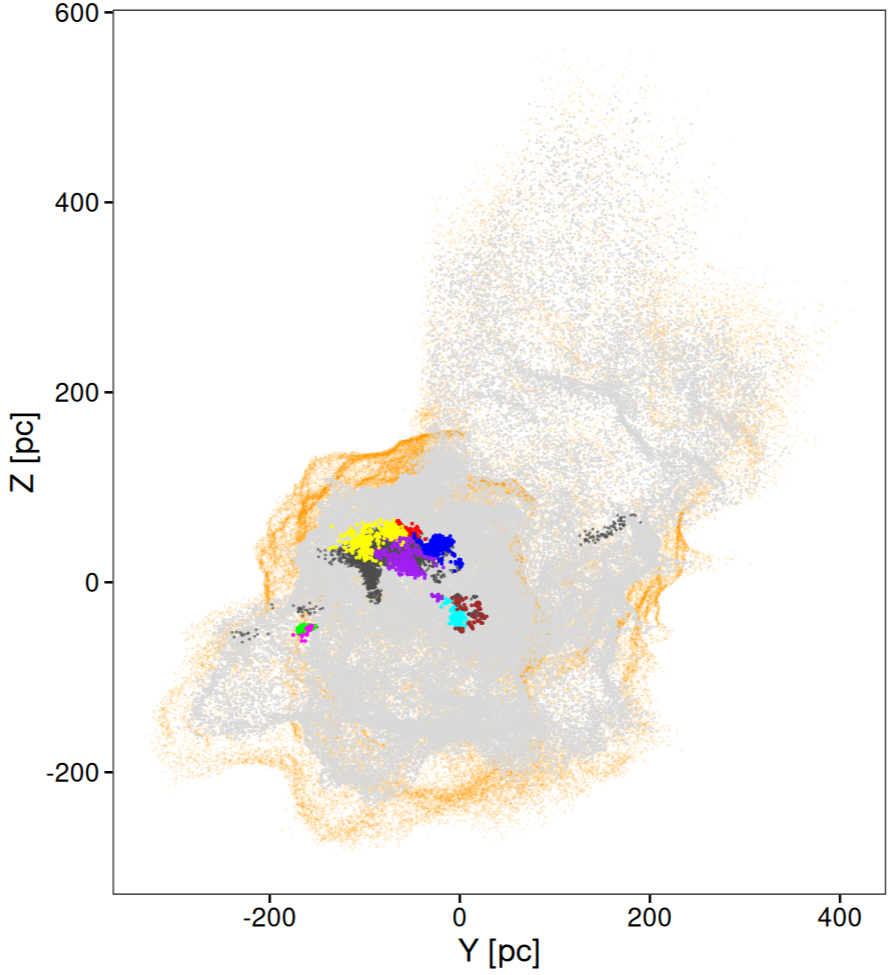}
\caption{Heliocentric Cartesian projections of the LB boundaries and YP stars classified as belonging to the LB shell. Coloured points mark shell stars in stable hotspot \texttt{HEALPix} sectors identified by the MI procedure; grey and orange points show the LB inner and outer boundaries.}
\label{fig:yp_shell_hotspots}
\end{figure*}

Figure~\ref{fig:yp_shell_hotspots} shows the heliocentric Cartesian projections of the LB boundaries together with the YP shell stars belonging to sectors identified as significant overdensities.
Under the MAP classification, 2412 of the 2475 shell stars, corresponding to 97.45\%, fall within the eight stable hotspot sectors. After propagating region-membership uncertainty through MI, the corresponding mean fraction is 95.12 $\pm$ 0.35\%, with a 95\% imputation interval of 94.46–95.75\%. The shell overdensities are highly localised and trace a small set of preferred directions, rather than being distributed across the full shell surface. Notably, six of the eight shell-hotspot sectors coincide with the interior-hotspot sectors (12, 13, 20, 27, 28, 33), suggesting a strong continuity between the interior and shell anisotropies and pointing to a common set of spatially coherent star-forming structures intersecting both regions. The two additional shell-only hotspots (29 and 36) highlight further localised concentrations on the shell that are not flagged as stable overdensities in the interior sample.

Table~\ref{tab:hotspot_summary_xyz_shell} reports the coordinate ranges of the shell stars in each hotspot sector, together with the sector CSR baseline probability $q^{(\mathrm{sh})}_s$ and the corresponding enrichment ratio (median over imputations) $\mathrm{ratio}_{\mathrm{sh,s}} = n_{\mathrm{sh,s}}/(n_{\mathrm{sh}} q^{(\mathrm{sh})}_s)$. For completeness, the table also reports the circular mean of the Galactic coordinates of the stars in each sector. The strongest shell overdensities are found in sectors 13 and 28, while sectors 20, 29, 12, 33, 27, and 36 show progressively smaller—but still highly significant—enhancements. Overall, the shell population is therefore dominated by a small number of contiguous, spatially clustered concentrations of stars.
\begin{table*}[t]
\centering
\caption{Stable hotspot sectors in the LB shell.}
\label{tab:hotspot_summary_xyz_shell}
\setlength{\tabcolsep}{3.2pt}
\renewcommand{\arraystretch}{1.12}
\begin{tabular}{cl*{15}{c}}
\hline\hline
$s$ & Region & $n_{\mathrm{sh},s}$ & $q_{\mathrm{sh},s}$
& $\mathrm{ratio}_s$
& \multicolumn{3}{c}{$X\,[\mathrm{pc}]$}
& \multicolumn{3}{c}{$Y\,[\mathrm{pc}]$}
& \multicolumn{3}{c}{$Z\,[\mathrm{pc}]$}
& $\bar l\,[^\circ]$ & $\bar b\,[^\circ]$
& $\bar r\,[\mathrm{pc}]$ \\
\cline{6-8}\cline{9-11}\cline{12-14}
 & & & & & min & mean & max & min & mean & max
 & min & mean & max & & & \\
\hline
12 &  UCL & 70 & 0.00400 &  6.14 &   86.9 &  114.6 &  140.7 &  -66.9 &  -50.4 &  -35.4 &   44.5 &   54.0 &   65.4 & 336.3 &  23.5 & 134.6 \\
13 & UCL & 678 & 0.00450 & 58.50 &   90.9 &  135.4 &  160.8 &  -50.3 &  -20.4 &   2.6 &   11.9 &   39.7 &   51.1 & 351.3 &  16.4 & 141.3 \\
20 & UCL & 408 & 0.01080 & 15.70 &   78.2 &  122.3 &  160.8 & -136.7 &  -88.1 &  -49.6 &   19.6 &   46.2 &   66.0 & 324.5 &  17.1 & 158.0 \\
27 & Cha & 73 & 0.00928 &  4.73 &   77.6 &   83.7 &   87.3 & -170.8 & -164.8 & -152.0 &  -53.7 &  -49.1 &  -44.3 & 296.9 & -14.9 & 188.4 \\
28 & UCL & 699 & 0.00851 & 30.80 &  125.6 &  164.0 &  188.5 &  -94.9 &  -53.5 &  -17.3 &  -19.6 &   18.7 &   59.3 & 341.9 &   6.2 & 171.9 \\
29 & CrA & 297 & 0.01020 & 11.10 &  120.4 &  145.9 &  159.2 &  -19.7 &   -2.1 &    6.8 &  -51.6 &  -38.5 &  -17.4 & 359.2 & -14.7 & 150.9 \\
33 & Tau-Aur & 114 & 0.00823 &  5.40 & -190.3 & -156.5 & -117.2 &   -8.6 &    7.6 &   28.2 &  -51.9 &  -34.1 &  -16.2 & 177.1 & -12.6 & 159.8 \\
36 & LCC $\epsilon$ / Cha & 73 & 0.01260 &  2.35 &   80.6 &   90.0 &  107.7 & -175.2 & -162.2 & -155.2 &  -61.8 &  -51.6 &  -45.5 & 299.0 & -15.5 & 189.5 \\
\bottomrule
\end{tabular}
\tablefoot{UCL denotes Upper Centaurus--Lupus, LCC Lower
Centaurus--Crux, Cha Chamaeleon, CrA Corona Australis, and
Tau-Aur Taurus--Auriga.}
\end{table*}

The shell hotspots admit an even clearer astrophysical reading. Sectors 27 and 36 align with the Chamaeleon clouds  (Chamaeleon~I and the Chamaeleon~I--II side, respectively), sector 29 is dominated by Corona Australis (CrA), while sectors 12, 13, 20, and 28 again trace the Sco-Cen/Lupus/Ophiuchus side of the LB. Sector 33 lies on the Taurus-Auriga (Tau-Aur) side of the sky, although in this case the contributing clusters are more mixed and the identification is correspondingly less sharp.

\subsection{Age distribution of young stars relative to the LB} \label{sec:age_distribution}
This section examines how the age distribution of the YP varies with position relative to the LB. We begin by characterising age differences across the three LB-defined regions (interior, shell, and outside), using MI to propagate uncertainty in region membership. We then focus on the local behaviour of ages across the shell boundary, quantifying the age contrast between stars on the two sides of the shell peak over a range of neighbourhood widths. Finally, we assess the robustness of this near-shell age contrast by evaluating its sensitivity to the exclusion of individual clusters.
\subsubsection{Age differences across LB regions} \label{sec:age_distribution_1}
\begin{figure}[t]
    \centering
    \includegraphics[width=0.48\textwidth]{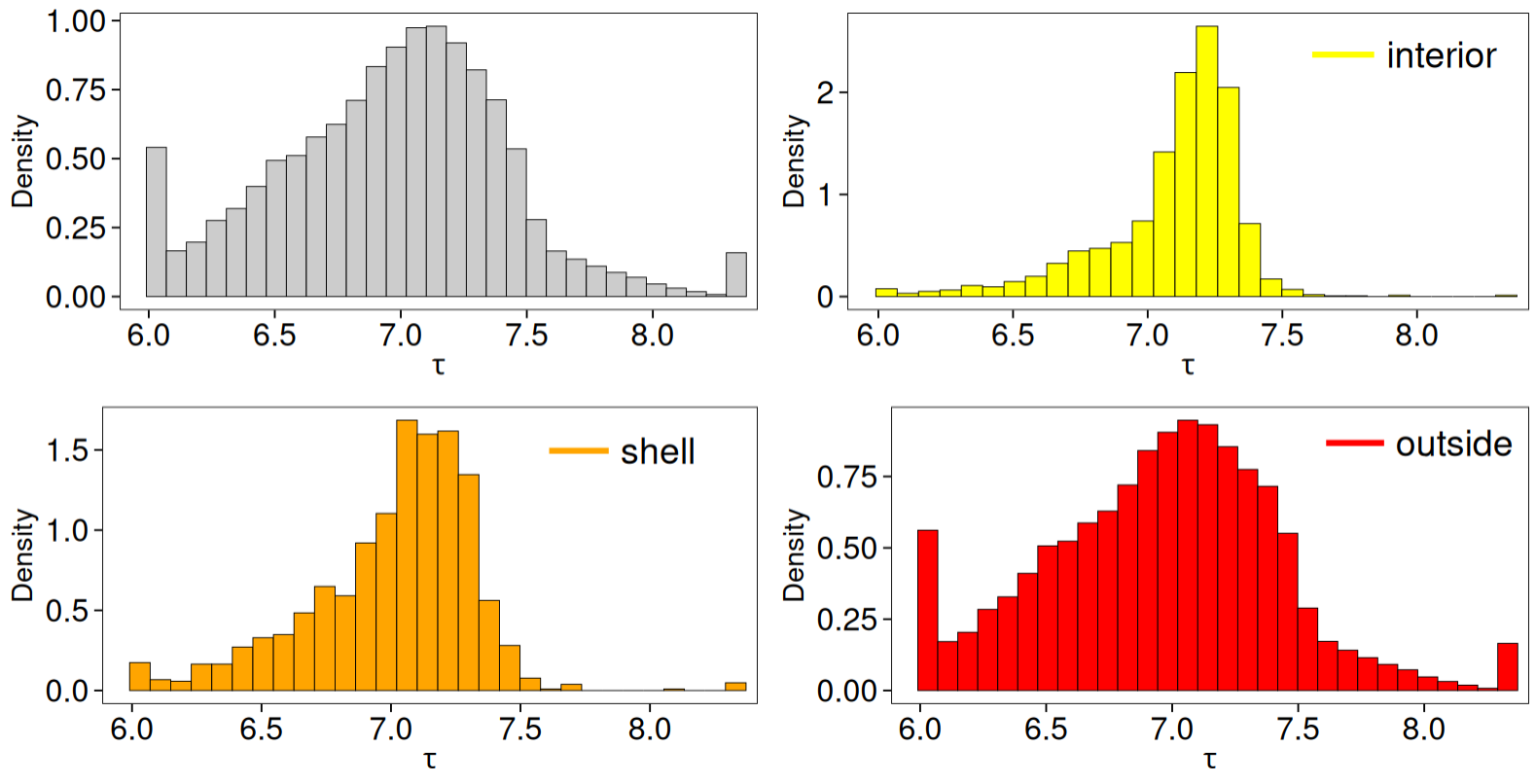}
    \caption{Distributions of logarithmic stellar age, $\tau=\log(t/\mathrm{yr})$, for the complete YP sample and for stars assigned to the LB interior, shell, and outside regions.}
    \label{fig:age_hist_regions}
\end{figure}

As in the previous sections, each star $i$ is associated with posterior membership probabilities
\[
p_{{\rm in},i},\,p_{{\rm sh},i},\,p_{{\rm out},i},
\qquad p_{{\rm in},i}+p_{{\rm sh},i}+p_{{\rm out},i}=1,
\]
and with the logarithmic age $\tau_i$. To propagate region-membership uncertainty into the age summaries, we use MI. Specifically, for each imputation $\mathrm{mi}=1,\dots,{\rm MI}$ we previously draw a region label $R_i^{(\mathrm{mi})}\in\{{\rm in},{\rm sh},{\rm out}\}$ for every star according to its posterior probabilities. As a result, stars with ambiguous membership contribute to multiple regions across imputations in proportion to their probabilities (e.g.\ a star with $p_{{\rm in},i}=0.7$ and $p_{{\rm sh},i}=0.3$ is assigned to the interior in roughly 70\% of imputations and to the shell in roughly 30\%). Within each imputation (MI$=200$), we compute descriptive summaries of $\tau$ for each region and pairwise distributional distances/tests between regions. Figure~\ref{fig:age_hist_regions} provides a descriptive visualisation of the marginal age distributions. The interior and shell distributions are relatively concentrated
compared to the outside population,
and peaked in the range $\tau\in[7.1$--$7.2]$, whereas the outside sample is broader, with comparatively more probability mass at younger ages and a heavier upper tail.

Table~\ref{tab:age_regions_rmax} reports MI summaries as the median across imputations, together with central 95\% intervals, by region and maximum distance $r_{\max}$. Because the interior
and shell samples are almost entirely confined to the local
volume, their age summaries are effectively invariant across the
tested distance limits and are therefore reported only once,
using the complete samples. By contrast, the outside population
is shown for each value of $r_{\max}$, since its composition and
age distribution change as the sampled volume expands. The results show that the outside age distribution changes with $r_{\max}$ as the considered space expands: while the outside median remains near $6.99$ (with a mild increase to $7.03$ at $r_{\max}=750$), its lower tail becomes younger (the 10th percentile decreases from $6.68$ at $r_{\max}=250$ to $6.33$ at $r_{\max}\ge 1500$) and its upper tail becomes older, consistent with increasing heterogeneity in the outside population as more distant stars are included.

\begin{table*}[t]
\centering
\caption{Stellar age-distribution summaries by LB region and
distance limit.}
\label{tab:age_regions_rmax}
\setlength{\tabcolsep}{8pt}
\begin{tabular}{l*{6}{c}}
\hline\hline
Region & $r_{\max}$ [pc] & $n_{\mathrm{med}}$ & $n_{\mathrm{mean}}$
& $\mathrm{med}(\tau)$ & $q_{0.10}(\tau)$ & $q_{0.90}(\tau)$ \\
\midrule
interior & all & 1962 & 1964
& \mipm{7.1572}{0.0027}{0.0024}
& \mipm{6.7345}{0.0062}{0.0089}
& \mipm{7.3288}{0.0027}{0.0036} \\
shell & all & 1327 & 1326
& \mipm{7.0721}{0.0072}{0.0091}
& \mipm{6.545}{0.023}{0.018}
& \mipm{7.3263}{0.0084}{0.0112} \\
\midrule
outside & 250 & 1131 & 1131
& \mipm{6.9944}{0.0067}{0.0060}
& \mipm{6.6805}{0.0111}{0.0076}
& \mipm{7.3300}{0.0108}{0.0079} \\
outside & 500 & 20081 & 20081
& \mipm{6.99011}{0.00033}{0.00060}
& \mipm{6.48120}{0.00089}{0.00099}
& \mipm{7.44263}{0.00040}{0.00082} \\
outside & 750 & 31578 & 31579
& \mipm{7.03077}{0.00020}{0.00030}
& \mipm{6.46918}{0.00030}{0.00032}
& \mipm{7.64243}{0.00050}{0.00055} \\
outside & 1000 & 51005 & 51006
& \mipm{6.99366}{0.00031}{0.00023}
& \mipm{6.37160}{0.00077}{0.00022}
& \mipm{7.52226}{0.00012}{0.00014} \\
outside & 1500 & 65447 & 65447
& \mipm{6.99330}{0.00016}{0.00021}
& \mipm{6.33400}{0.00027}{0.00021}
& \mipm{7.48295}{0.00016}{0.00025} \\
outside & 1705 & 66195 & 66196
& \mipm{6.99224}{0.00015}{0.00021}
& \mipm{6.32831}{0.00031}{0.00019}
& \mipm{7.48098}{0.00022}{0.00021} \\
\bottomrule
\end{tabular}
\tablefoot{
Stellar age is expressed as
$\tau=\log(t/\mathrm{yr})$.
The interior and shell rows refer to the complete analysed
samples, corresponding to the full distance range
$r_{\max}=1705$ pc. Their age summaries were effectively
invariant across the tested distance limits and are therefore
reported only once. The outside population is reported
separately for each distance limit because its size and age
distribution change as the sampled volume increases.
The quantities $n_{\mathrm{med}}$ and $n_{\mathrm{mean}}$ are
the median and mean numbers of stars with valid age estimates across the multiple
imputations. Age summaries are multiple-imputation medians,
with lower and upper offsets defining the central 95\% intervals.}
\end{table*}
To quantify distributional differences, for each imputation $(\mathrm{mi})$ and pair of regions $(R_a,R_b)$, we compute the two-sample Kolmogorov--Smirnov distance $D_{\mathrm{KS}}^{(\mathrm{mi})}=\sup_\tau\big|F_a^{(\mathrm{mi})}(\tau)-F_b^{(\mathrm{mi})}(\tau)\big|$ \citep{massey1951} and its $p$-value (computed with asymptotic approximation), an effect-size measure based on the 1D Wasserstein distance ($W_1$) \citep{vallender1974,panaretos2019}, approximated numerically via a fine grid of quantiles, and the median shift $\Delta_{\tau_\mathrm{med}}^{(\mathrm{mi})}=\mathrm{med}(\tau\mid R_a)-\mathrm{med}(\tau\mid R_b)$. Table~\ref{tab:age_pairwise_rmax} in Appendix~\ref{app:supplementary} reports MI summaries of these three statistics. Across all distance windows, we find a stable ordering in ages: $\tau_{\rm in} > \tau_{\rm sh} > \tau_{\rm out}$.

Importantly, this ordering is already present in the local windows $r_{\max}\in\{250,500\}$ pc (i.e. within the distance range where the catalogue is expected to be highly complete) as proved in Appendix \ref{sec:assesment_local_outer}. In particular, the MI medians reported in Table~\ref{tab:age_regions_rmax} already satisfy $\tau_{\mathrm{in}} > \tau_{\mathrm{sh}} > \tau_{\mathrm{out}}$ in both windows, indicating that the main chronological hierarchy does not rely on the inclusion of more distant stars. Considering that the logarithmic scale differences in $\tau$ correspond to multiplicative gaps in linear age $t$, a shift of $\Delta \tau$ dex corresponds to an age ratio of $10^{\Delta\tau}$. The median interior--outside gap is large and persistent, with $\Delta\tau_{\rm med}({\rm in}-{\rm out})\in[0.13,\,0.17]$ dex, corresponding to interior ages that are about $1.35$ to $1.48$ times older than outside. Interior--shell differences are smaller but highly stable, with $\Delta\tau_{\rm med}({\rm in}-{\rm sh})=0.085$ dex (i.e.\ a factor $1.22$). Shell--outside also differs significantly, with $\Delta\tau_{\rm med}({\rm sh}-{\rm out})\in[0.04,\,0.08]$ dex depending on $r_{\max}$, corresponding to shell ages that are $1.10$ to $1.20$ times older than outside.

\subsubsection{Near-shell age contrast across the LB shell peak}\label{sec:age_distribution_2}
We next test whether the age distributions differ between stars lying on the two sides of the shell peak, while conditioning on direction. For each star, we define the signed distance from the shell peak along its line of sight $d_{\mathrm{peak,(i)}}^{\mathrm{sign}} \;=\; r_i - d_{\mathrm{peak,(i)}}$. We focus on stars in a symmetric neighbourhood of the shell peak of half-width $\beta>0$ (in pc),
$0<|d_{\mathrm{peak,(i)}}^{\mathrm{sign}}|\le \beta$, excluding $d_{\mathrm{peak,(i)}}^{\mathrm{sign}}=0$ to avoid ambiguity at the boundary. We define the two directional, near-boundary samples
\[
\begin{aligned}
\mathcal{T}_{-}(\beta) &= \{\,t_i:\ -\beta\le d_{\mathrm{peak},i}^{\mathrm{sign}}<0\,\},\\
\mathcal{T}_{+}(\beta) &= \{\,t_i:\ 0<d_{\mathrm{peak},i}^{\mathrm{sign}}\le \beta\,\}.
\end{aligned}
\]
We set $\beta$ as a vector of values proportional to the typical thickness of the shell (i.e. 31 pc), providing $\beta\in\{31,62,93,124\}$ pc and we indicate by $n_-$ and $n_+$ the number of stars in the two near-boundary regions. Our target estimate is the near-shell median-age contrast across the peak,
\[
\Delta_{\tau}(\beta)\;=\; \mathrm{med}\!\big(\tau \mid 0<d_{\mathrm{peak}}^{\mathrm{sign}}\le\beta\big)\;-\;\mathrm{med}\!\big(\tau \mid -\beta\le d_{\mathrm{peak,star}}^{\mathrm{sign}}<0\big),
\]
supplemented by the 1D Wasserstein distance $W_1$ between the two age distributions of the near-boundary samples as an effect-size measure. In words, $\Delta_\tau(\beta)$ quantifies the median logarithmic-age
contrast across the shell peak by comparing the median age of stars lying just outside the peak ($0<d_{\mathrm{peak}}^{\mathrm{sign}}\le\beta$) with that of stars lying just inside it ($-\beta\le d_{\mathrm{peak,star}}^{\mathrm{sign}}<0$), both measured within the same symmetric neighbourhood of half-width $\beta$ along the line of sight. Because the density of observed stars varies strongly with sky direction (and the near-peak window intersects the shell at different depths along different sightlines), we preserve the angular selection function by stratifying the test by direction. Concretely, we group stars into the sector S and perform a stratified permutation test \citep{good2005,phipson2010} in which, within each sector $s$, we randomly reassign stars to the two samples $\mathcal{T}_{-}$ and $\mathcal{T}_{+}$ while keeping fixed the observed star sector counts on each side. Recomputing $\Delta_{\tau}(\beta)$ (and $W_1$) after each permutation provides a null distribution that preserves the directional composition of the sample; two-sided and one-sided $p$-values are then obtained as the corresponding tail probabilities. A significant test indicates that the observed age contrast across the shell peak is unlikely to arise under the null hypothesis of no association between stellar age and the side of the shell peak, conditional on direction, thereby providing evidence that the age distributions differ between the two sides. Conversely, a non-significant test indicates that the observed $\Delta_{\tau}(\beta)$ is compatible with the null hypothesis of age-position independence (given the spatial structure) and can plausibly be explained by random fluctuations given the angular selection function. To quantify the sampling uncertainty associated with $\Delta_{\tau}(\beta)$ and $W_1$, we also performed a direction-stratified non-parametric bootstrap \citep{efron1979,davison1997}. Within each sector, stars were resampled with replacement separately in $\mathcal{T}_{-}(\beta)$ and $\mathcal{T}_{+}(\beta)$, thereby preserving the observed number of stars on each side of the shell peak within each directional stratum. For each of 399 bootstrap replicates, we recomputed the median logarithmic-age contrast and the Wasserstein distance.

\begin{figure}[t]
    \centering
    \includegraphics[width=0.48\textwidth]{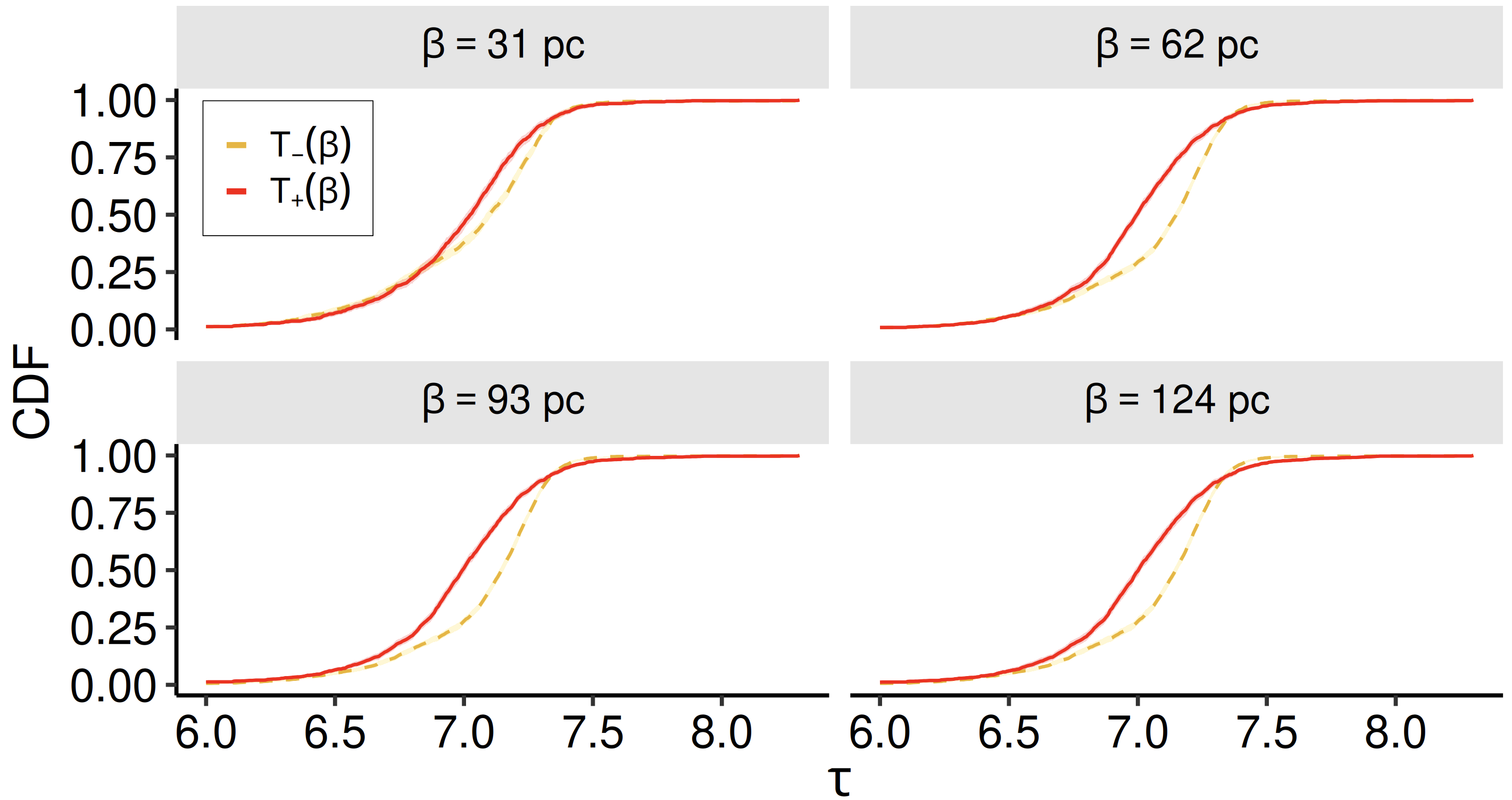}
    \caption{Empirical CDFs of stellar ages for the two near-shell samples at increasing bandwidths $\beta$. Here, $\mathcal{T}_{-}(\beta)$ denotes the sample just inside the shell peak (i.e. $-\beta \le d^{\mathrm{sign}}_{\mathrm{peak,star}}<0$), while $\mathcal{T}_{+}(\beta)$ denotes the sample just outside the peak (i.e. $0<d^{\mathrm{sign}}_{\mathrm{peak,star}}\le \beta$).}
    \label{fig:age_nearshell_ecdf}
\end{figure}

Figure~\ref{fig:age_nearshell_ecdf} shows the near-shell CDFs for the two sides at each $\beta$. Across all bandwidths $\beta$, the two CDFs are systematically shifted, with the $\mathcal{T}_{+}$ sample reaching larger cumulative probabilities at smaller values of $t$. This pattern indicates that stars immediately beyond the peak are, on average, younger than those immediately inside it, consistent with a negative $\Delta_{\tau}(\beta)$. The separation is modest for the narrowest window ($\beta=31$~pc), where the curves largely overlap and differences are concentrated around the central part of the distribution, in line with the weaker statistical evidence at this scale. For wider windows ($\beta\ge 62$~pc), the CDFs exhibit a clearer and more stable displacement over a broad range of ages: the outside-side distribution is visibly left-shifted (younger), while the inside-side distribution is right-shifted (older), with similar behaviour in the extreme tails.

Table~\ref{tab:age_nearshell} reports the estimates of the near-shell age contrast and the associated stratified permutation $p$-values for increasing bandwidths $\beta$ (i.e.\ progressively wider `near-peak' neighbourhoods around the shell density peak). At the smallest bandwidth ($\beta=31$~pc), the estimated median shift is already negative, $\Delta_{\tau}(31)=-0.073$~dex, but the stratified permutation test does not reject the null ($p_{\mathrm{two}}=0.334$), indicating that within such a thin layer the signal is not distinguishable from sampling variability. As $\beta$ increases to $62$~pc, the effect strengthens sharply: the median shift approximately doubles in magnitude to $\Delta_{\tau}(62)=-0.151$~dex and becomes highly significant ($p_{\mathrm{two}}=0.001$). Importantly, for intermediate bandwidths the estimates remain stable, with $\Delta_{\tau}(\beta)$ ranging from $-0.14$ to $-0.15$~dex for $\beta\in\{62,93\}$~pc, suggesting that the age contrast is not a fine-tuned artefact of a single threshold but persists over a physically meaningful range of scales comparable to the typical shell thickness. At the largest bandwidth ($\beta=124$~pc), the shift remains clearly negative and statistically significant, though slightly attenuated ($\Delta_{\tau}(124)=-0.123$~dex). Overall, for $\beta\ge 62$~pc we obtain a robust negative shift, implying that stars just outside the peak are younger than those just inside. Consistently, the Wasserstein-$1$ effect size $W_1$ increases markedly from $\beta=31$ to $\beta=62$~pc and remains sizeable for larger $\beta$, indicating that the difference is not confined to the medians but reflects a broader separation between the two near-shell age distributions.

\begin{table*}[t]
\centering
\caption{Near-shell logarithmic-age contrasts across the LB boundary.}
\label{tab:age_nearshell}
\setlength{\tabcolsep}{4pt}
\begin{tabular}{*{7}{c}}
\hline\hline
$\beta$ [pc] & $n_{-}$ & $n_{+}$ &
$\Delta_{\tau}(\beta)$ [dex] & $W_1$ [dex] & $p_{\mathrm{two}}$ & $p_{\mathrm{out<in}}$ \\
\midrule
31  & 1536 & 1059 & $-0.073$ [$-0.103,-0.047$] & 0.050 [0.042,0.067] & 0.334 & 0.334 \\
62  & 2343 & 1598 & $-0.151$ [$-0.168,-0.132$] & 0.095 [0.083,0.111] & 0.001 & 0.001 \\
93  & 2707 & 1888 & $-0.138$ [$-0.154,-0.121$] & 0.096 [0.082,0.112] & 0.001 & 0.001 \\
124 & 2742 & 2387 & $-0.123$ [$-0.136,-0.104$] & 0.088 [0.075,0.100] & 0.001 & 0.001 \\
\bottomrule
\end{tabular}
\tablefoot{
The parameter $\beta$ is the half-width of the radial window
around the shell peak. The quantities $n_-$ and $n_+$ are the
numbers of stars immediately inside and outside the peak,
respectively. The age contrast is
$\Delta\tau(\beta)=\mathrm{med}(\tau\mid T_+)
-\mathrm{med}(\tau\mid T_-)$, so negative values indicate
younger stars outside the shell. Values in square brackets are
stratified-bootstrap 95\% confidence intervals.
The quantity $p_{\mathrm{two}}$ is the two-sided
stratified-permutation $p$-value, whereas
$p_{\mathrm{out}<\mathrm{in}}$ refers to the one-sided
alternative $\Delta\tau(\beta)<0$.
}
\end{table*}

\subsubsection{Robustness checks: near-shell age contrast and sensitivity to the cluster classification}\label{sec:age_distribution_3}
\begin{figure*}[t]
\sidecaption
\includegraphics[width=12cm]{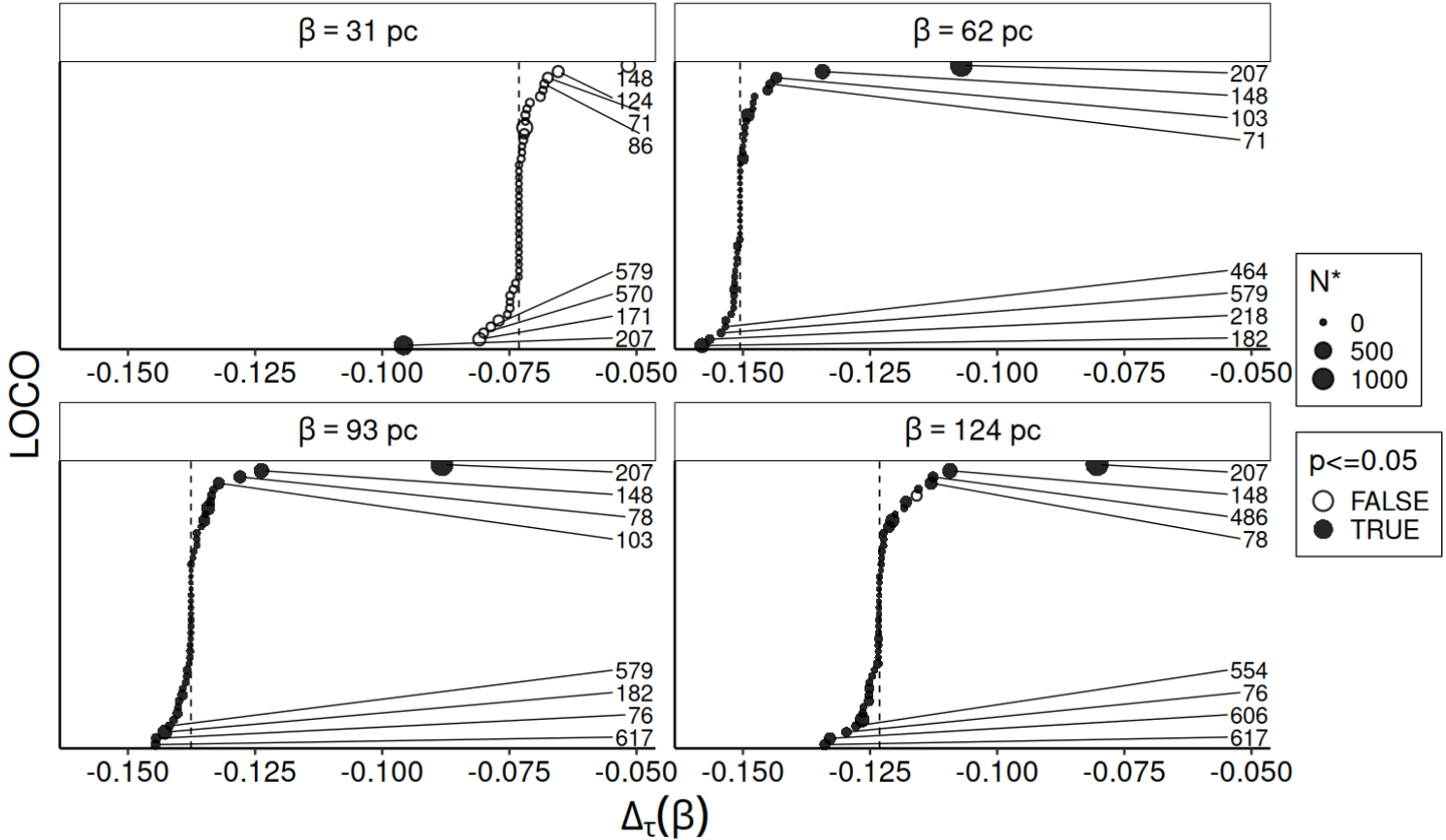}
    \caption{Leave One Cluster Out robustness diagnostic for the near-shell age contrast. Each point corresponds to excluding one cluster and recomputing $\Delta_{\tau}(\beta)$. Point size scales with the number of near-shell stars contributed by the excluded cluster.}
    \label{fig:age_loco}
\end{figure*}

Finally, we assess whether the near-shell result is driven by a small number of clusters by repeating the stratified permutation test after excluding one cluster at a time (i.e. Leave One Cluster Out \citep{efron1981}). Figure~\ref{fig:age_loco} plots $\Delta_{\tau}(\beta)$ for each excluded cluster and each bandwidth $\beta$, with point size proportional to the number of near-shell stars contributed by the excluded cluster.

From these results, we conclude that the sign of the effect is stable at all scales considered: there are no sign flips for any $\beta\in\{31,62,93,124\}$ pc, indicating that the direction of the age contrast (younger ages on the outside) is not driven by a small subset of clusters. The degree of sensitivity, however, varies with $\beta$. At the narrowest window ($\beta=31$ pc), where the full-sample effect is already modest and statistically weak, the Leave One Cluster Out range is relatively larger in proportional terms: $\Delta_{\tau}(\beta =31)$ spans roughly $[-0.096,-0.052]$ dex across exclusions. This is consistent with the idea that, at very small $\beta$, the estimate is more exposed to finite-sample noise. For wider windows ($\beta\ge 62$ pc), where the full-sample effect is both larger in magnitude and statistically significant, the Leave One Cluster Out variability remains modest compared to the size of the effect itself. Hence, even under the most extreme single-cluster exclusion, the estimated shift remains clearly negative. A single cluster ($\mathrm{cl}$ = 207, from \cite{pris22}), corresponding to the star-forming region in Ophiuchus, is consistently the most influential across all $\beta$, as reflected by the largest change in $\Delta_{\tau}(\beta)$ when it is excluded. Nonetheless, excluding cluster 207 does not eliminate the negative near-shell age shift outside the shell for any bandwidth: the effect persists in sign and remains of non-negligible magnitude for $\beta\ge 62$ pc, supporting the interpretation that the result is not driven by one dominant association.

A related concern is that large structures such as Sco-Cen are decomposed
into several clusters, some of which may be classified as IAP and thus
excluded from the YP (Sect.~\ref{sec:cluster_solar_neigh}). If these older components were located
preferentially outside the LB, their exclusion could artificially enhance
the age contrasts reported in Sect.~\ref{sec:age_distribution}. To test this, we selected all
stars in a box encompassing the Sco-Cen region
($-102^\circ < l < 10^\circ$, $-30^\circ < b < 40^\circ$, $r < 200$\,pc).
Of the 8\,896 stars in this box, 7\,904 belong to YP clusters, 71 to BP
clusters, and 921 to IAP clusters. The IAP stars lie almost entirely in
the inner regions of the LB (493 in the interior, 369 in the shell, and
only 59 outside). Since these excluded components are older than the YP
and located predominantly inside the LB, their exclusion can only reduce
the age contrast between the interior and shell populations and the
outside population; the contrasts reported in Sect.~\ref{sec:age_distribution} are therefore
conservative in this respect.

While the Leave One Cluster Out test addresses the influence of individual clusters, a related but distinct concern is whether our results depend on the specific age threshold used to separate the YP and IAP populations. As discussed in Sect.~\ref{sec:yp_local_bubble}, our working YP sample combines 112 high-confidence YP clusters with 22 additional BP clusters promoted to YP under a quantile-based criterion ($\tau_{\rm cl,med}\le7.2$, i.e. $t\le17.5$~Myr). Because this criterion operates close to the YP/IAP boundary, we repeated our full analysis pipeline (Sects.~\ref{sec:inference_LB}, \ref{sec:results}) using only the 112 high-confidence clusters (88\,554 stars), excluding the 22 promoted clusters entirely, and compared the resulting statistics to those obtained for the complete YP sample (134 clusters, 98\,254 stars).

The spatial hotspot signal is essentially unchanged: the fraction of interior stars lying in stable hotspot sectors is $95.00\pm0.21\%$ (cf.\ $96.29\pm0.14\%$ for the full sample), and for shell stars it is $96.59\pm0.35\%$ (cf.\ $95.12\pm0.35\%$), with the same dominant sectors recovered in both cases. The main chronological result is similarly robust, with the interior population remaining systematically older than the outside population ($\Delta\tau_{\rm med}(\mathrm{in-out})=0.158$~dex for the high-confidence sample, versus 0.165~dex for the full sample). The characterisation of the shell population is comparatively more sensitive to the threshold: the interior-shell contrast decreases from 0.085~dex (full sample) to 0.036~dex (high-confidence only), while the shell-outside contrast increases from 0.080 to 0.122~dex, indicating that part of the age separation attributed to the shell population in Sect.~\ref{sec:age_distribution_1} is driven by the promoted clusters. Importantly, the overall chronological ordering $\tau_{\rm interior} > \tau_{\rm shell} > \tau_{\rm outside}$ established in Sect.~\ref{sec:age_distribution_1} is preserved regardless of whether the promoted clusters are included: including the 22 BP clusters does not alter the direction of any of the three pairwise contrasts, but only modulates their magnitude, shifting some of the age separation between the interior and the shell.

As a further, more direct test of whether the 200--300~pc age
excess depends on the promotion threshold, we
compared the median age of stars within this annulus to that of stars outside
it, separately for the high-confidence and promoted subsamples, using a
permutation test. The excess is highly significant in both subsamples,
both at the star level and at the cluster level. The comparable effect size in both subsamples indicates that
this age excess is not produced by the promoted clusters specifically, and
is present in the young population independently of where the YP/BP
threshold is drawn.

\section{Discussion} \label{sec:discussion}
The spatio-temporal inference presented in Sects.~\ref{sec:inference_LB}
and \ref{sec:age_distribution} provides a comprehensive empirical framework
to test competing scenarios regarding the origin of the LB and its role in
local star formation. Recent literature reports two scenarios: a
shell-driven triggering scenario, in which the LB expansion is the primary
catalyst for the birth of nearby young stars \citep[e.g.][]{zuck22}, and a
sweeping/quenching scenario, in which the LB is the byproduct of an already
active, large-scale star-forming complex, where supernova feedback cleared
the inner gas and simply swept through pre-existing or independently
forming stellar populations \citep[e.g.][]{swig24, roma26}.

In order
to interpret our results, we first clarify the distinct observational
predictions of each scenario, so that the relationship between the data
and the competing hypotheses can be assessed explicitly.

The expected age structure in the triggering scenario is determined by the kinematic evolution of the stars born in the shell.
A star born in the expanding shell inherits the
velocity of the shell at its formation epoch and subsequently moves
ballistically. Its present-day position relative to the shell, and hence
the age structure expected across the LB regions, therefore depends only
on how the shell velocity has evolved since then. If the shell has
accelerated, stars formed at earlier epochs are overtaken by the shell and
remain in the cavity, so that the present-day shell hosts only the most
recently triggered stars, within a narrow age range set by the
shell-crossing timescale (see below). If the shell has expanded at a
quasi-constant velocity, stars remain
approximately
co-moving with it, and the shell hosts
all the triggered generations, with a broad age distribution whose median
depends on the relative sizes of the successive generations; the interior
is then dominated by the progenitor generation responsible for the bubble.
If the shell has decelerated, stars formed at earlier epochs overtake it,
so that the shell again hosts only the youngest stars, while the older
triggered generations lie just beyond the shell peak. In all three cases,
the population far outside the shell is unrelated to the bubble.

\begin{table*}
\caption{Expected age signatures across the LB regions for the triggering scenario, under different expansion histories of the shell, and for the sweeping/quenching scenario, compared with the results of this work.
}
\label{tab:scenarios}
\centering
\begin{tabular}{>{\raggedright\arraybackslash}p{3.0cm}
                >{\raggedright\arraybackslash}p{4.2cm}
                >{\raggedright\arraybackslash}p{4.2cm}
                >{\raggedright\arraybackslash}p{4.2cm}}
\hline\hline
Scenario & Stars born in the shell &
Present-day shell ages & Just outside the shell \\
\hline
Accelerating & overtaken by the shell, remain in the interior &
young stars only (narrow range) & no bubble-related stars \\
Quasi-constant velocity & remain co-moving with the shell &
all generations (broad range) & no bubble-related stars \\
Decelerating & overtake the shell, move outside &
young stars only (narrow range) & stars older than the shell \\
Sweeping/quenching &
pre-existing, not set by the shell &
mixed ages (broad range) &
younger stars (ongoing star formation) \\
\hline
Observed (this work) & -- &
broad range, median $\sim$11.7\,Myr &
younger than just inside the shell \\
\hline
\end{tabular}
\end{table*}

In the sweeping/quenching scenario, the LB expands through a
pre-existing, large-scale star-forming hierarchy that was already in place
independently of the bubble. Supernova feedback clears the inner volume of
gas and quenches star formation there, so that stars inside the cavity are
pre-existing and older on average. Beyond the shell, where the gas has not
been cleared, star formation continues independently of the bubble, and
the outside population is therefore younger on average. The shell, where
the bubble is currently sweeping through pre-existing structures, hosts a
mix of these pre-existing stars and, possibly, of stars locally triggered
where the shell compresses molecular clouds, and is therefore expected to
show intermediate ages. This scenario thus predicts Interior $>$ Shell $>$
Outside, with younger stars just beyond the shell, and does not require
any enhancement of the outside population near the bubble edge.
The expected signatures of all scenarios are summarised in
Table~\ref{tab:scenarios}, together with our observational results.

We now summarise the observational results relevant to these
expectations. Assuming a homogeneous and consistent stellar catalogue of
young stars in the local neighbourhood, we demonstrated that the spatial
distribution of the YP inside the LB is incompatible with complete spatial
randomness. Instead, after propagating region-membership uncertainty
through MI, $96.29 \pm 0.14\%$ of the interior stars lie within six stable
angular hotspot sectors, primarily associated with the Sco-Cen and Taurus
complexes, and are systematically concentrated near the inferred inner
boundary of the LB. Under the corresponding MAP classification, the
fraction is $98.96\%$. The same preferred directions continue into the
shell population. This directional coherence
indicates that the same stellar structures intersect both the interior and
the shell of the LB.

The MI analysis across regions and the near-shell age-contrast tests
deliver three coherent pieces of evidence, while the region-wise age
distributions provide a clear time-scale reference. First, the YP
population associated with the LB interior is systematically older than
the outside population. In absolute terms, the MI medians in
Table~\ref{tab:age_regions_rmax} place the typical interior star at
$\tau= 7.16$ (i.e.\ $t=14.5$~Myr), whereas the outside median is
typically $\tau\in [6.99$--$7.03]$ (i.e.\ $t=[9.8$--$10.7]$~Myr,
depending on $r_{\max}$). Thus, the interior--outside contrast
corresponds to a difference on the order of $\sim 3.5$--$4.5$~Myr at the
median, consistent with the stable positive median shifts reported in
Table~\ref{tab:age_pairwise_rmax}. The broader shape of the distributions
reinforces this picture: interior ages are comparatively concentrated
(e.g.\ the bulk of the distribution around 5--21~Myr from the 10th--90th
percentiles), whereas the outside sample becomes increasingly
heterogeneous as $r_{\max}$ expands, developing a markedly younger lower
tail and a heavier upper tail. Importantly, this conclusion is not driven
by the most distant stars: the same interior--shell--outside age ordering
is already present when restricting the analysis to $r_{\max}\leq 500$~pc
(i.e.\ within the approximate completeness range of the catalogue).

Second, the shell population occupies an intermediate age regime. Its MI
median is $\tau= 7.07$ (i.e.\ $t=11.7$~Myr), which is younger than the
interior by about $2$--$3$~Myr at the median (interior--shell gap
$\approx 0.08$--$0.09$ dex) but older than the outside by roughly
$1$--$2$~Myr at the median. The shell--outside contrast remains
systematically significant, but its magnitude varies more with $r_{\max}$
than the interior--shell contrast, consistent with the outside region
aggregating progressively more diverse structures at larger heliocentric
distances. As shown in Fig.~\ref{fig:age_hist_regions}, the shell
population spans a broad age range rather than forming a sharply localised
very young component.

Third, focusing on stars close to the shell density peak, we find
evidence for a localised age difference across the peak surface. While the
estimated near-peak shift is already negative for $\beta=31$~pc, it is not
statistically distinguishable from zero; for broader near-peak
neighbourhoods ($\beta\in\{62,93,124\}$~pc) the effect becomes significant
and stable in magnitude, with $\Delta_{\tau}(\beta)\approx -0.12$ to
$-0.15$ dex (Table~\ref{tab:age_nearshell}). On the Myr scale, this
corresponds to stars on the external side being younger by a factor of
$\sim 1.3$--$1.4$ in linear age; around the characteristic near-shell ages
of $\sim$10--15~Myr, this translates into a difference of a few Myr
between the two sides. Moreover, this boundary signal is robust to
leave-one-cluster-out diagnostics at all bandwidths: the sign never flips
for any $\beta$, indicating that the outside-younger contrast is not
driven by any single influential cluster. The younger ages beyond the
shell are consistent with the composition of the outside region. As
revealed by recent 3D investigations of young stellar objects in the solar
neighbourhood \citep[e.g.][]{pris22}, the external region of the LB cavity
is rich in major active star-forming regions ($t \le 10$\,Myr) that outline
large-scale Galactic structures, such as the Radcliffe Wave \citep{alve20},
the Split \citep{lallement2019gaia}, and the Spur \citep{pant21}. The
outside population therefore reflects these active external star-forming
regions, which are, on average, systematically younger than the stellar
populations residing inside the LB cavity ($\sim$14.5\,Myr, dominated by
Sco-Cen subgroups).

We now compare these results with the expectations of
Table~\ref{tab:scenarios}. The inferred LB shell has a characteristic peak
radius of about 173\,pc and a median radial thickness of about 36.5\,pc,
implying a thickness-to-radius ratio of approximately 0.2. Adopting the
mean expansion rate implied by a $\sim$14\,Myr lifetime, this corresponds
to a shell-crossing timescale of only $\Delta T \approx 3$\,Myr for the
material currently occupying the shell, increasing to $\sim$5--6\,Myr for
the present-day expansion velocity (see below). If the present-day shell
population had been produced primarily by triggering in an accelerating or
decelerating shell, stars currently located on the shell would therefore
display a comparatively narrow age range, apart from a short delay between the passage of the shell and the onset of star formation.
The much broader age range observed on the shell is inconsistent with both
cases. The near-shell age contrast provides an additional, independent
constraint on the decelerating case, which predicts older, not younger,
stars just beyond the shell peak. The same contrast is, instead, naturally predicted
by the sweeping/quenching scenario, in which star formation has been
quenched inside the cavity but has continued beyond the shell, and it is
also compatible with a quasi-constant expansion, in which the population
just beyond the shell is the ambient background.

Among the triggering cases, quasi-constant expansion is thus the only
one consistent with the observed broad age distribution of the shell, and it also
reproduces the observed Interior $>$ Shell $>$ Outside age ordering. Moreover,
the outside median age is essentially flat with distance
(Table~\ref{tab:age_regions_rmax}), with no enhancement of young or old
stars near the LB edge, as expected in this case for a background
population unrelated to the bubble. The age distributions alone therefore
do not allow us to exclude triggering in a shell expanding at a quasi-constant velocity. Nonetheless, two independent
considerations
make it less likely
than the sweeping/quenching
interpretation.

A first difficulty concerns the kinematics of the LB itself. Reaching
the observed mean shell radius of $\sim$173\,pc within $\sim$14\,Myr
requires a mean expansion velocity of $\sim$12\,km\,s$^{-1}$, roughly
twice the present-day expansion velocity of $\sim$6--7\,km\,s$^{-1}$
inferred by \citet{zuck22}; a younger bubble age \citep{roma26} would only
increase this discrepancy. The LB has therefore decelerated substantially,
as expected for a supernova-driven remnant, rather than expanding at a
quasi-constant velocity. In a decelerating shell, the oldest triggered
generations retain the higher velocity of their formation epoch and
progressively overtake the shell, so that stars just beyond the
shell peak should be older than those just inside it
(Table~\ref{tab:scenarios}). Our near-shell analysis shows the opposite
(Sect.~\ref{sec:age_distribution_2}).

A further consideration concerns the age of the bubble. In any
triggering scenario, the triggered stars must be younger than the bubble
itself. Adopting the $\sim$14\,Myr age of \citet{zuck22}, the shell median
of $\sim$11.7\,Myr would require the bulk of the shell stars to have
formed within the first few Myr of the expansion, followed by a much lower
triggered activity. If the LB is instead as young as $\sim$3--6\,Myr, as
suggested by \citet{roma26}, the bulk of the shell population predates the
bubble and cannot have been triggered by it. Given the current
uncertainties on the LB age and on our absolute age scale, which depends
on the adopted magnetic evolutionary models (Appendix~\ref{sec:age_validation}),
this comparison should be regarded as indicative.

We note, however, that these kinematic and age arguments rely on the
 adopted $\sim$14\,Myr age of the LB \citep{zuck22}, or on even
younger estimates \citep{roma26}. 
A much older LB has, however, been proposed by \citet{kerr26}. In their 
model, the bubble expansion, driven by IC~2602, is assumed to start 
$\sim$44\,Myr ago
 and to proceed at $\sim$4\,km\,s$^{-1}$, before 
accelerating to $\sim$7\,km\,s$^{-1}$ over the last $\sim$6\,Myr. Such a 
model describes an essentially quasi-constant expansion history and 
easily accommodates the $\sim$11.7\,Myr median age of our shell 
population.
Under such a long-lived bubble scenario,  our data cannot distinguish between
quasi-constant triggering and sweeping/quenching, making the kinematic
test outlined below essential.

Our results do not, however, preclude the occurrence of localised, recent
star formation triggered by the LB's current expansion. Indeed, prominent
star-forming regions located on the LB surface, such as, for example,
Ophiuchus, Lupus, Chamaeleon in the Sco-Cen association and the Taurus
molecular clouds, host very young stellar populations ($\sim$1--5\,Myr)
whose kinematics and ages are fully compatible with recent shell-driven
compression \citep[e.g.][]{zuck22}. At the same time, our statistical
framework analyses the YP globally, capturing the bulk of the recent star
formation history rather than only its most recent tail. The high median
ages we recover for the shell ($\sim 11.7$\,Myr) and the outside
environment ($\sim 10$\,Myr) indicate that the newborn stars in local
regions like Taurus are embedded within a much more massive and
chronologically older underlying structure.

Taken together, these considerations make shell-driven triggering an
unlikely dominant formation mode for the YP, although a quasi-constant
triggering scenario cannot be firmly excluded on the basis of the age
distributions alone, for the widely adopted LB age of $\sim$14 Myr. The sweeping/quenching scenario provides the most
natural interpretation, since it accounts for the broad shell age
distribution, the Interior $>$ Shell $>$ Outside ordering and the younger
ages just beyond the shell without requiring a specific expansion
history. Consequently, while the LB may act as a local trigger for current
micro-episodes of star formation at its boundary (e.g.\ Taurus,
Ophiuchus), it appears to act predominantly as a modulator and
interloper on a macroscopic scale, sweeping through a pre-existing,
large-scale star-forming sequence. We propose that the LB is expanding
through a highly structured, pre-existing galactic environment. In this
scenario, star formation was already proceeding across the local arm,
potentially linked to macroscopic structures like the Split
\citep{lallement2019gaia}. The older, inner Sco-Cen association,
possibly together with other nearby groups such as the $\alpha$~Per family
\citep{roma26}, underwent massive stellar evolution and exploded,
generating the LB cavity. The expanding shockwave efficiently cleared the
inner volume of gas and dust, with local rather than macroscopic effects.

A definitive test will be provided by kinematics. In a quasi-constant
triggering scenario, shell stars of all ages should share an outward
motion close to the present-day shell velocity, directed along the local
shell normal. In the sweeping/quenching scenario, their motions should
instead reflect those of the pre-existing structures and be largely
uncorrelated with the shell geometry. Such outward motions have been
reported for the youngest clusters on the LB surface \citep{zuck22};
extending this test to the full age range of the shell population, using
full 6D phase-space information from future \textit{Gaia} data releases
and ground-based spectroscopic surveys \citep[e.g.][]{sacc23}, would allow
the two scenarios to be separated definitively.

\section{Conclusions} \label{sec:conclusion}
In this work, we have characterised the spatio-temporal architecture of the
young Milky Way disc within $\sim$2\,kpc of the Sun. Starting from the
homogeneous catalogue of young stellar clusters identified by \citet{pris22},
we derived stellar and ensemble ages using a deep-learning approach and
spot-dependent isochrones. This analysis allowed for a robust age-based
classification of the sample into two distinct populations: the YP,
with cluster median ages $\lesssim$17.5\,Myr, and the IAP, with
systematically older median ages. Crucially, at these relatively young
ages, stellar populations have completed less than half of a Galactic orbit.
Consequently, large-scale dynamical effects driven by the Galactic
gravitational potential, such as phase mixing and shear, are unlikely to
dominate the studied patterns, as they have not yet erased the spatial
memory of the stars' birth environments.

Our results reveal a clear spatio-temporal segregation between these groups.
It is worth noting that the segregation between the YP and the IAP emerges
as a data-driven result of the cluster classification step, which is based
on the internal age distributions of the clusters and does not use any prior
information on the geometry or boundaries of the LB. By contrast, the
subsequent analysis of the spatial relationship between the YP and the LB
is explicitly conditional on the adopted dust-based model of the LB. Both
populations are tightly confined to the Galactic mid-plane, consistent with
the small scale height expected for young stellar populations in the
Galactic thin disc.

Spatial point-process tests performed on the YP demonstrate that its
distribution is incompatible with complete spatial randomness. The young
stars are highly structured into a few localised overdensities (hotspots),
corresponding to major local complexes such as Sco-Cen and Taurus, and the
same preferred directions are found both in the interior and in the shell
of the LB.

The age distributions across the LB regions show a robust ordering,
with interior stars older than shell stars, and shell stars older than
outside stars (median ages of $\sim$14.5, $\sim$11.7 and $\sim$10\,Myr,
respectively). This ordering is already present within the most complete
local volume ($r \leq 500$\,pc) and is preserved regardless of the YP/BP
classification threshold. The shell population spans a broad age range, and
stars just outside the shell peak are significantly younger than those just
inside it.

The broad shell age distribution is inconsistent with triggered star
formation in an accelerating or decelerating shell, and the near-shell age
contrast further disfavours the decelerating case. A quasi-constant
triggering scenario is compatible with the age distributions alone,
but it is difficult to reconcile with the present-day kinematics of
the LB, assuming the widely adopted bubble age of $\sim$14\,Myr \citep{zuck22}.
However, this scenario would remain plausible for older bubble ages, such as the one suggested in the \citet{kerr26} model.
 Taken
together, our results disfavour supernova-driven triggered star formation
along the expanding shell as the dominant formation mode of the young
population, and favour a scenario in which
 the LB expands through a
pre-existing, large-scale star-forming hierarchy, while possibly triggering
localised star formation at its boundary (e.g.\ Taurus, Ophiuchus). The
spatial coherence of these young populations likely reflects the original
geometry of their parent molecular clouds and a star formation history that
was largely in place prior to the supernova feedback. A definitive test
will require full 6D phase-space information for the shell population
across its full age range, such as that expected from future \textit{Gaia}
data releases and ground-based spectroscopic surveys.

\section*{Data availability}
The full versions of Tables~\ref{tab:star_catalog_summary} and \ref{tab:yp_cluster_summary} are only available in electronic form at the CDS via anonymous ftp to \url{cdsarc.u-strasbg.fr} (130.79.128.5) or via \url{http://cdsweb.u-strasbg.fr/cgi-bin/qcat?J/A+A/}.

\begin{acknowledgements}
M.T. acknowledges support from the Targeted Research Funds 2026 (FFR 2026) of the University of Palermo.
L.P. acknowledges support from the Italian Ministero dell'Università e della Ricerca and
the European Union - Next Generation EU through project PRIN 2022 PM4JLH `Know your little neighbours: characterising low-mass stars and planets in the Solar neighbourhood'.
M.T., N.D. and G.A. acknowledge support from the PRIN 2022: Spatio-temporal Functional Marked Point Processes for probabilistic forecasting of earthquakes 2022BN7CJP P. I. Giada Adelfio. CUP B53C24006340006.
We thank the anonymous referee for their careful reading of the manuscript and for their constructive comments and suggestions, which helped to improve the quality of this work.
\end{acknowledgements}
\bibliography{example}{}
\bibliographystyle{aa}

\begin{appendix}
\nolinenumbers
\section{Stellar age validation} \label{sec:age_validation}
It is well known that in \textit{Gaia} DR3 data, the photometry in
crowded regions still suffers from systematic effects due to background treatment for BP and RP spectra. The \textit{Gaia} DR3 archive provides the
column \texttt{phot\_bp\_rp\_excess\_factor}, defined as
$C = (I_{BP} + I_{RP}) / I_G$, which represents a quality metric useful to identify stars for which the BP and RP photometry is not consistent with the G-band photometry. To account for this effect,
we adopted the colour-correction $C^*$ derived by \citet{riel21}, and, as in \citet{mikk23}, the magnitude-dependent dispersion  $\sigma_{C^*}(G)$, defined as
    $\sigma_{C^*}(G) = c_0 + c_1 G^m$
where the coefficients are $c_0 = 0.0059898$, $c_1 = 8.817481 \times 10^{-12}$, and $m = 7.618399$.
This correction is crucial for the determination of the astrophysical parameters, which are based on \textit{Gaia} DR3 photometry. For this reason, in our catalogue we
 consider valid the individual stellar effective temperatures and ages
 for the 170\,494 stars
 for which
        $C^* < N |\cdot \sigma_{C^*}(G)|$
        and $ M_{G_0} < 10 \ \rm{mag}$. This latter condition has been applied
to discard a residual set of faint stars showing anomalous blue $G_{\mathrm{BP}}$--$G_{\mathrm{RP}}$ colours.

To validate stellar ages derived in this work,
we considered the results obtained by \citet{ratz23b} in the Sco-Cen association.
Specifically, we performed a cross-match between our catalogue and the list of cluster members provided by \citet{ratz23a} using the unique \textit{Gaia} DR3 source identifiers. This procedure yielded a common sample of $7\,483$ stars,
allowing for a direct comparison between the age scales of the two studies. For each of the sub-clusters identified in the reference work (labelled via the \texttt{SigMA} identifier), we selected only stars with valid age estimates in our catalogue that passed our photometric quality criteria. For each sub-cluster identified in our catalogue, the characteristic age was defined as the mode of the age distribution, which was estimated through a Gaussian Kernel Density Estimation \citep{silverman1986}.

\begin{figure*}
\sidecaption
\includegraphics[width=12cm]{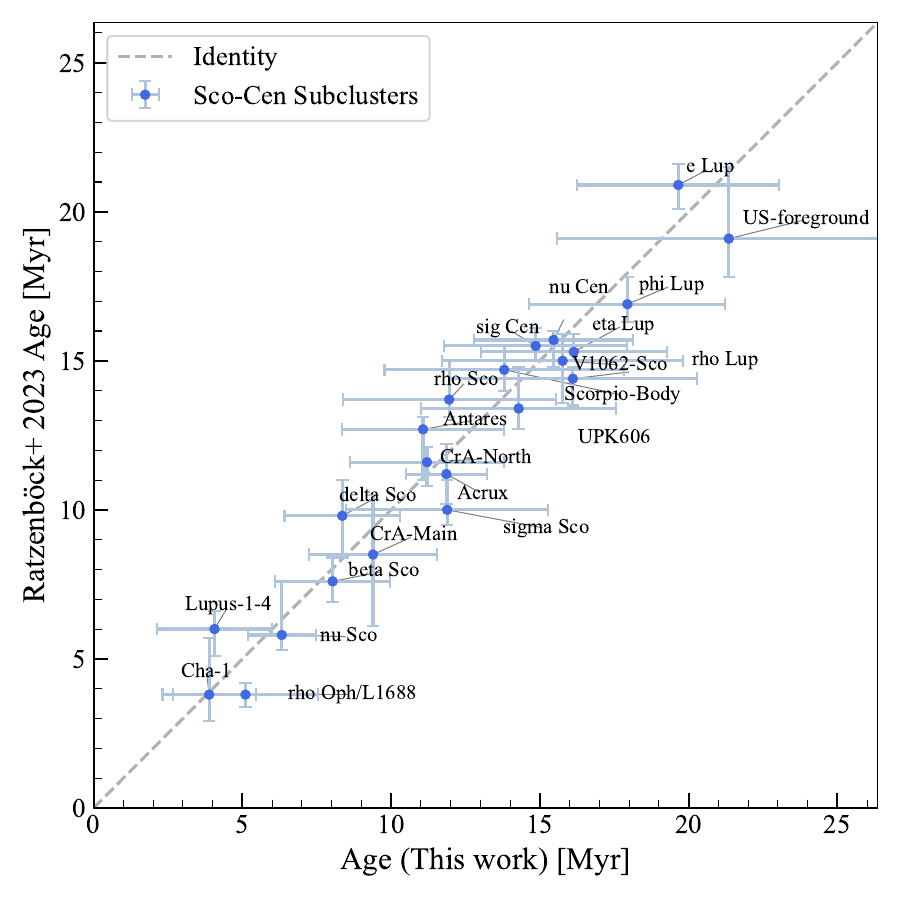}
    \caption{Comparison between the subcluster ages derived in this work  and those from \citet{ratz23b} for the Sco-Cen association. The dashed line represents the $1:1$ identity. Error bars for our work indicate the median absolute deviation, while for the reference work they represent the $1\sigma$ asymmetric confidence intervals. Sub-clusters with more than 30 members with valid age estimates are labelled.}
    \label{fig:age_comparison_ratz}
\end{figure*}

This provides a more robust estimate of the primary star-formation event compared to the mean or median, as it is less sensitive to the older age tails resulting from photometric uncertainties. The internal age dispersion for each group was estimated using the median absolute deviation \citep{hampel1974,rousseeuw1993}. Figure~\ref{fig:age_comparison_ratz} shows the comparison between our Kernel density derived mode estimated from stellar ages obtained assuming
$\beta_{\rm spot} = 0.2$ \citep{fran22} and the PARSEC-based ages reported by \citet{ratz23b}.

The results show a good agreement across the different sub-groups, with most clusters lying along the identity line within the errors. We
found that assuming $\beta_{\rm spot}=0.4$ our cluster ages are older by a factor of 2 than the values derived by \citet{ratz23b}, while, assuming $\beta_{\rm spot}=0$ our clusters would have ages in the range [2--10]\,Myr.

\section{Analysis of stellar clusters in the solar neighbourhood \label{app:clusters_analysis}}
\begin{figure*}[h!]
\centering
\begin{minipage}[c]{0.52\textwidth}
  \centering
  \includegraphics[width=\textwidth]{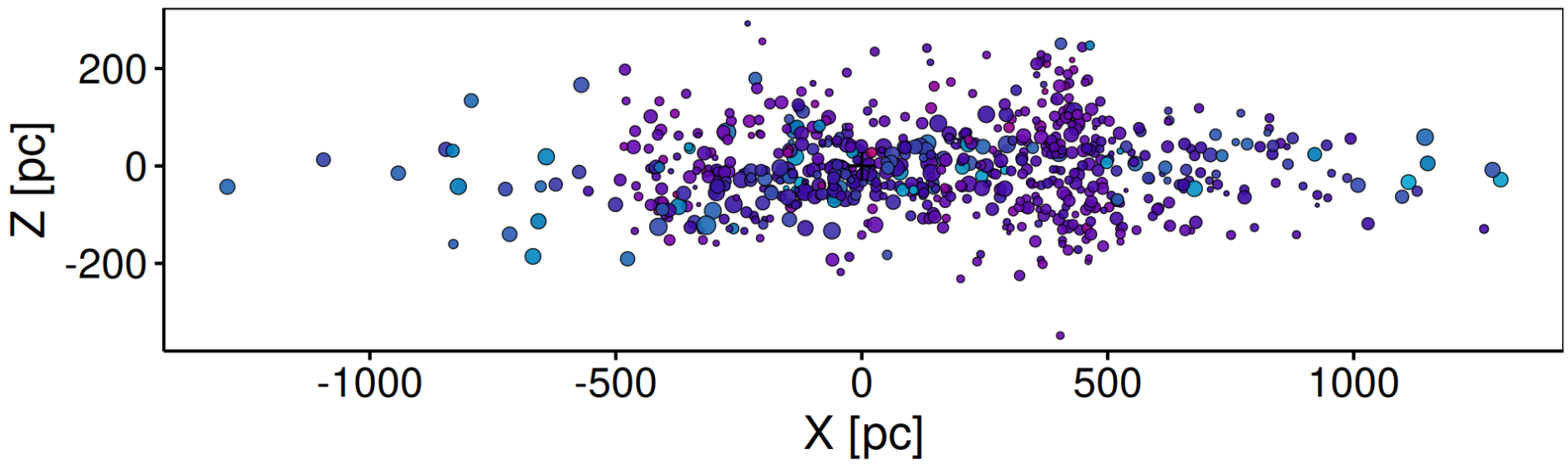}\par\vspace{2em}
  \includegraphics[width=\textwidth]{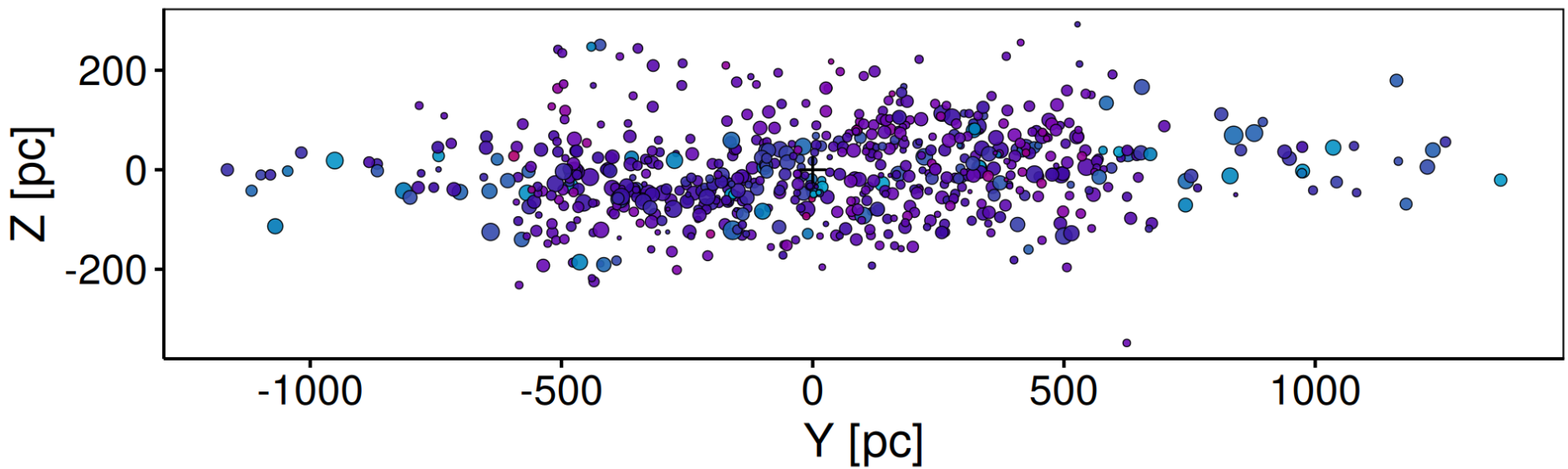}
\end{minipage}\hfill
\begin{minipage}[c]{0.47\textwidth}
  \centering
  \includegraphics[width=\textwidth]{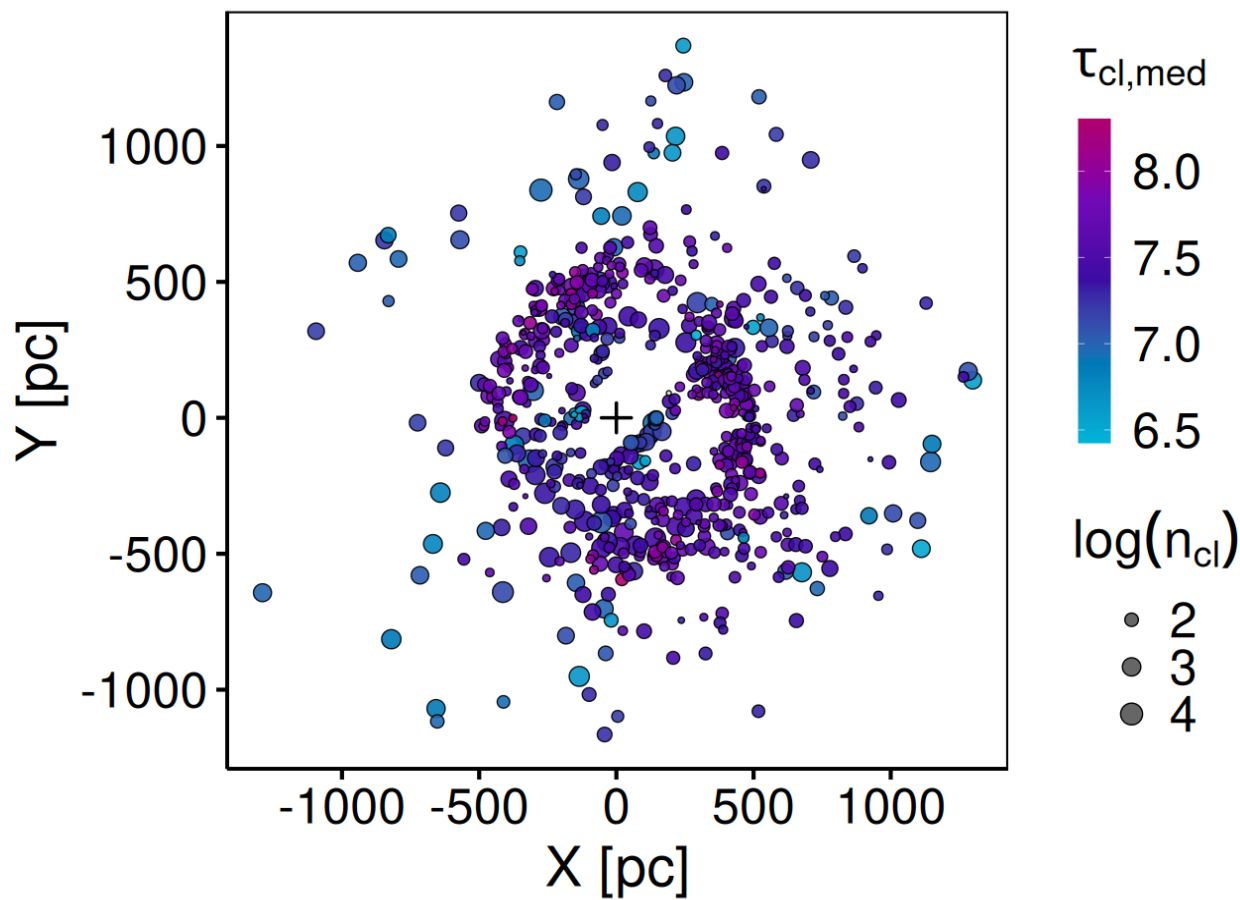}
\end{minipage}
\caption{Same as Fig.~\ref{fig:spatial_age_groups}, but coloured by $\tau_{\rm cl,med}$, the cluster median age; marker size is proportional to $\log(n_{\rm cl})$.}
\label{fig:cluster_centres_planes_sizes}
\end{figure*}

Figure~\ref{fig:cluster_centres_planes_sizes} displays the median centres of the identified clusters in the $XY$, $XZ$, and $YZ$ planes. Points are coloured by the logarithm of the cluster median age, $(\tau_{\mathrm{cl,med}})$, and their size is proportional to the logarithm of the cluster membership, $\log(n_{\mathrm{cl}})$. Here, $n$ denotes the total number of stars in the full sample (i.e.\ $n = 190\,225$), while $n_{\mathrm{cl}}$ indicates the number of stars assigned to the $\mathrm{cl}$-th cluster (i.e.\ the cluster membership size), such that $n = \sum_{\mathrm{cl}\in CL} n_{\mathrm{cl}}$, where $CL$ denotes the set of cluster identifiers. Finally, $i$ indexes individual stars in the catalogue, so that $i \in \{1,\dots,n\}$ refers to the $i$-th star. We adopt a logarithmic scale for the marker size because the membership distribution is highly skewed with a pronounced right tail: most clusters are small (444 clusters have $<100$ stars), whereas only a few are very rich (42 clusters exceed 1\,000 stars; 3 of these exceed 5\,000), with the largest cluster containing 14\,832 stars.

As first step, we summarise the distribution of key stellar properties within each cluster through empirical quantiles. Specifically, for each cluster we compute the full set of empirical percentiles at fixed probabilities $p=\{0.01,0.02,\ldots,1.00\}$ (i.e. the 1st through the 100th percentiles in steps of one percentile point) for the following features:
\begin{itemize}
  \item Age in log scale (i.e. $\tau$): $Q^{\tau}_\mathrm{cl}(p)$;
  \item Predicted effective temperature (NN): $Q^{{T_{\rm eff}^{\rm NN}}}_\mathrm{cl}(p)$;
  \item Absolute magnitude in the $G$ band from the predicted temperature ($M_{G_0}[\rm mag]$): $Q^{{M_{G_0}}}_\mathrm{cl}(p)$;
  \item Photogeometric distance $r$: $\{Q^{r}_\mathrm{cl}(p)\}$;
  \item Distance from the cluster centre: $\boldsymbol{m}_\mathrm{cl}$ is the centroid of the cluster and $x_{i, \mathrm{cl}}$ a member star, then $d_{i, \mathrm{cl}}=\|x_{i, \mathrm{cl}}-\boldsymbol{m}_\mathrm{cl}\|$ and we store $Q^{d}_\mathrm{cl}(p)$.
\end{itemize}

\begin{figure*}[h!]
\centering
\includegraphics[width=0.9\textwidth]{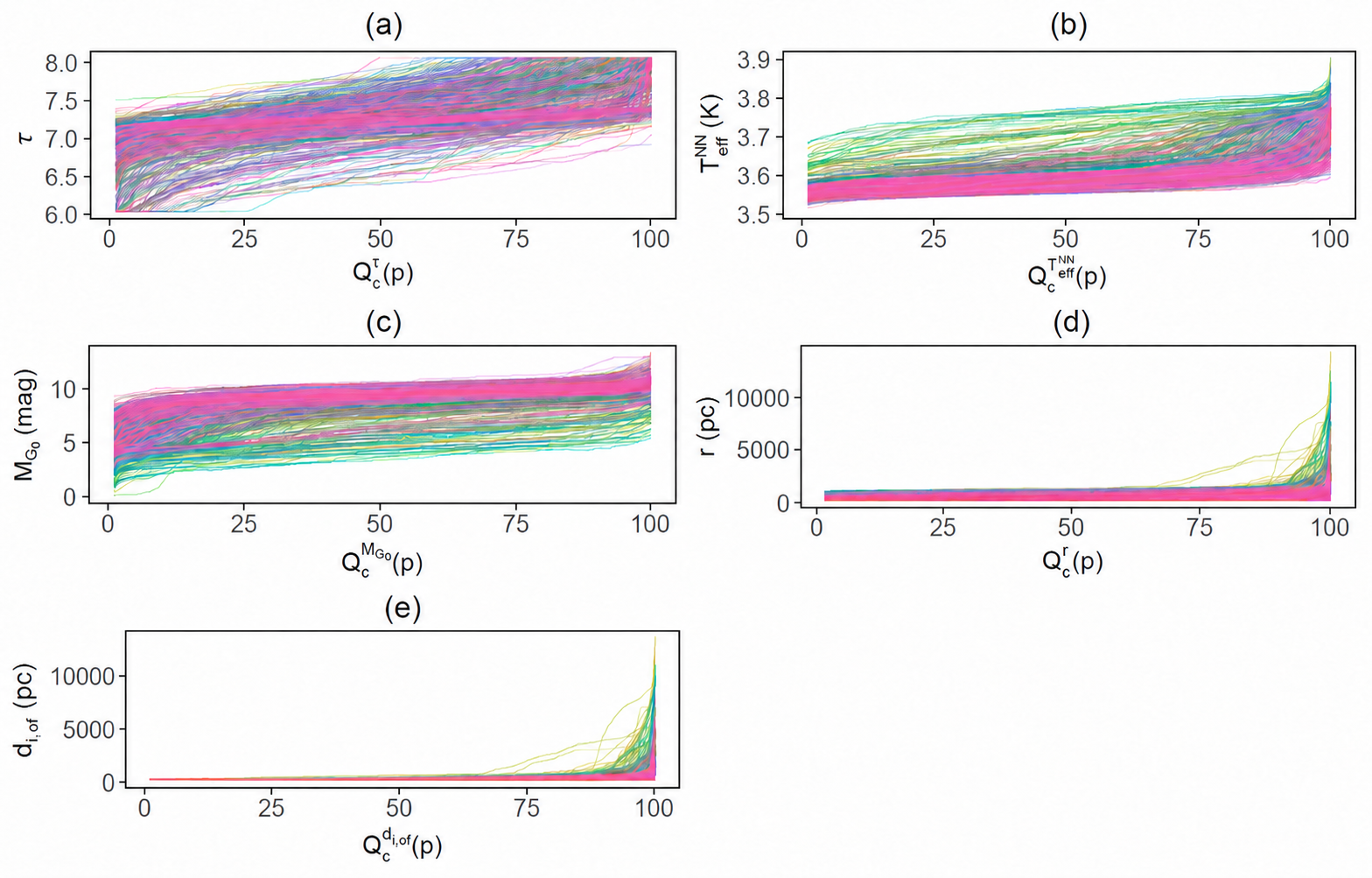}
\caption{Cluster-level percentile curves for (a) logarithmic age $\tau=\log(t/\mathrm{yr})$, (b) neural-network effective temperature, (c) extinction-corrected absolute magnitude $M_{G,0}$ [mag], (d) heliocentric distance [pc], and (e) distance from the cluster centre [pc].}
\label{fig:plot_quantiles_curves}
\end{figure*}

Figure~\ref{fig:plot_quantiles_curves} displays, for all clusters, the percentile curves of the five features described above, coloured by the cluster ID. The age curves spread widely across clusters. Some clusters are older at almost all percentiles; others have much steeper upper tails, hinting at small old sub-populations.

The temperature curves are tighter through most of the distribution and start to differ mainly in the highest percentiles. So temperature varies little for most stars and more in the hottest tail.
The tightness of the temperature curves below the 75th percentile highlights the dominance of a homogeneous low-mass population, while the fanning out at higher percentiles traces the presence of the few higher-mass stars ($M \leq 2\,M_{\odot}$) within specific clusters.

The magnitude curves are smooth and mostly parallel, in line with the temperature patterns and the upstream photometric checks.
The parallel and smooth profiles of the absolute-magnitude curves confirm a consistent luminosity distribution across the sample, which is directly related to the uniform photometric selection of young stars along the pre--main-sequence evolutionary tracks.

Focusing on the distance-from-Sun quantiles (panel d), the majority of clusters are concentrated within 500 pc, with a few systems extending to 2\,000 pc. The curves generally exhibit a flat slope across most percentiles, indicating that these systems are spatially coherent. However, a noticeable uptick is observed at high percentiles ($p>0.95$), which is a statistical signature of radial elongation where clusters appear stretched along the line of sight towards the Solar position. This phenomenon is  attributed to the inherent decrease in the accuracy and precision of \textit{Gaia} DR3 parallaxes at greater distances, which introduces a systematic spread in the derived heliocentric distances. This interpretation is further supported by the distance-from-centre curves (panel e), which remain flat for the vast majority of members before rising sharply at the extreme upper end. This behaviour confirms that these clusters possess highly compact cores, with only a small fraction of distant outliers (roughly 5\%) driving the observed radial extensions.

\subsection{Analysis of clusters' age distribution}
\label{subsec:age_distribution_clusters}
The first step of our analysis aims at identifying groups of clusters characterised by similar internal stellar age distributions and then assess whether such groups occupy distinct regions of space. We consider only the stars which pass the age quality cuts described in Appendix \ref{sec:age_validation}. For each cluster $\mathrm{cl}$, we use the empirical quantile function $Q^{\text{t}}_\mathrm{cl}(p)$ computed before. Collecting these values provides a matrix $\mathbf{Q}\in\mathbb{R}^{N_\mathrm{CL}\times P}$, where rows correspond to clusters and columns to percentiles, where $P$ represents the total number of percentiles used. Clusters whose quantile curve has fewer than two finite points (i.e. they contain fewer than three stars with valid age values) are removed from the distance-based analysis, as they contain too little information to perform distribution comparison. Finally, we consider a weight for each cluster corresponding to $n_\mathrm{cl}$ (i.e. the number of stars in the cluster $\mathrm{cl}$ with valid ages). These weights are used both to favour age distributions supported by larger samples and to compute weighted validation indices.

We compare clusters through four different distances computed on the quantile curves. For any two clusters $\mathrm{cl}$ and $\mathrm{cl}'$, define $\Delta_p = Q_\mathrm{cl}(p) - Q_{\mathrm{cl}'}(p)$. Using the common grid of the $p$ percentiles, we approximate the one-dimensional $L1$ and $L2$ distances between quantile functions:
\begin{align}
  d_{W1}(\mathrm{cl},\mathrm{cl}') = \frac{1}{P}\sum_{p} \left| \Delta_p \right|, \quad  d_{W2}(\mathrm{cl},\mathrm{cl}') = \left(\frac{1}{P}\sum_{p} \Delta_p^2 \right)^\frac{1}{2}.
\end{align}
These quantities are proportional to the $1$D Wasserstein distances \citep{vallender1974} when $Q_\mathrm{cl}(\cdot)$ is interpreted as a quantile function on $p\in[0,1]$.

To construct goodness-of-fit style distances, we map each quantile curve to a monotone CDF representation by considering the pairs $\{(Q_\mathrm{cl}(p),p)\}$, collapsing repeated quantile values (keeping the largest associated probability), and linearly interpolating in $t$. Denoting the resulting interpolated CDF by ${F}_\mathrm{cl}(t)$, we define a symmetrised KS evaluated on the two sets of quantiles:
\begin{equation}
\begin{aligned}
d_{KS}(\mathrm{cl},\mathrm{cl}') =
\max\Bigl\{&
\max_{p}\Bigl|\,p - \widehat{F}_{\mathrm{cl}'}\!\bigl(Q_{\mathrm{cl}}(p)\bigr)\Bigr|,\\
&\max_{p}\Bigl|\,p - \widehat{F}_{\mathrm{cl}}\!\bigl(Q_{\mathrm{cl}'}(p)\bigr)\Bigr|
\Bigr\}.
\end{aligned}
\end{equation}
and a symmetrised Cram\'er--von Mises distance (CvM),
\begin{equation}
\begin{split}
d_{CvM}(\mathrm{cl},\mathrm{cl}') &=
  \Biggl[ \frac{1}{2} \Biggl( \frac{1}{P}\sum_{p}\big(p - {F}_{\mathrm{cl}'}(Q_\mathrm{cl}(p))\big)^2 \\
  &\qquad + \frac{1}{P}\sum_{p}\big(p - {F}_{\mathrm{cl}}(Q_{\mathrm{cl}'}(p))\big)^2 \Biggr) \Biggr]^{\frac{1}{2}}.
\end{split}
\label{eq:cvm_distance}
\end{equation}

We cluster the age distributions using two standard unsupervised approaches applied to a pairwise dissimilarity matrix $\mathbf{D}_\mathrm{cl}$. Specifically, for a chosen distance $\text{dist}(\cdot,\cdot)\in\{d_{W1},d_{W2},d_{KS},d_{CvM}\}$, we compute all pairwise distances between clusters and collect them in the symmetric matrix
\[
\mathbf{D}_\mathrm{cl}=\big[D_{\mathrm{cl},\mathrm{cl}'}\big]_{\mathrm{cl},\mathrm{cl}'},
\qquad
D_{\mathrm{cl},\mathrm{cl}'}=\text{dist}(\mathrm{cl},\mathrm{cl}'),
\]
with $D_{\mathrm{cl},\mathrm{cl}}=0$. We then use $\mathbf{D}_\mathrm{cl}$ as input dissimilarities for k-medoids clustering, also known as partitioning around medoids \citep{van2003new}, and for agglomerative hierarchical clustering with average linkage \citep{johnson1967hierarchical}, both based on $\mathbf{D}_\mathrm{cl}$. Both methods are repeated for each distance (W2, W1, KS, CvM). We restrict the clustering fit to clusters with at least $n_{\mathrm{cl},\min}$ stars with valid ages (we use $n_{\mathrm{cl},\min}=20$), because quantile curves based on fewer observations are unstable. Let $N_{\mathrm{keep}}$ be the number of retained clusters and $n_\mathrm{cl}$ their weights. We evaluate the number of groups $k$ into which partition the clusters over
\begin{equation}
  k \in \{2,\dots,k_{\max}\},
\end{equation}
with upper bound $k_{\max}$ chosen to be conservative both in terms of sample size and effective mass:
\begin{equation}
  k_{\max} = \min\!\left\{N_{\mathrm{keep}}-1,\ \max\!\left(2,\ \min\!\left(\left\lfloor\sqrt{N_{\mathrm{keep}}}\right\rfloor,\ \left\lfloor \frac{\sum_\mathrm{cl} n_\mathrm{cl}}{q_{0.10}(n_\mathrm{cl})} \right\rfloor\right)\right)\right\},
\end{equation}
where $q_{0.10}(n_\mathrm{cl})$ is the $10$th percentile of the weights among retained clusters, obtaining $k_{\max} = 19$. For each combination of distance and algorithm and for each $k$ in the range above, we compute two complementary indices: the weight-averaged silhouette $S_w$ \citep{rousseeuw1987silhouettes} and the weighted mean distance $M_w$ \citep{thorndike1953belongs} to the corresponding group medoid, which is defined as the member of the group of interest minimising the weighted within-group distance. Good partitions have large $S_w$ and small $M_w$.

For each distance and algorithm pair, we therefore retain two candidate solutions: the $k$ that maximises $S_w$ and the $k$ that minimises $M_w$. This provides a set of alternative partitions reflecting both metric and algorithmic uncertainty. Clusters with fewer than $n_{\mathrm{cl},\min}$ age-measured stars are not used to fit the partitions, but are assigned post-hoc to the closest group medoid under the same distance definition. This step allows us to preserve these clusters in downstream analyses while avoiding their influence on the estimation procedure of cluster groups.

To quantify the stability of the results across all candidate partitions, we compute pairwise agreement using the ARI \citep{hubert1985comparing}. Given two partitions $\mathcal{P}$ and $\mathcal{P}'$ over the same set of clusters (excluding missing assignments), let $T_{\mathcal{P}_i,\mathcal{P}_j}$ be the contingency table entries, $a_{\mathcal{P}_i}=\sum_{\mathcal{P}_j} T_{\mathcal{P}_i\mathcal{P}_j}$, $b_{\mathcal{P}_j}=\sum_{\mathcal{P}_i} T_{\mathcal{P}_i\mathcal{P}_j}$, and $T=\sum_{{\mathcal{P}_i}{\mathcal{P}_j}} T_{\mathcal{P}_i\mathcal{P}_j}$. The ARI is
\begin{equation}
\mathrm{ARI}(\mathcal{P},\mathcal{P}')
=
\frac{
\sum_{{\mathcal{P}_i}{\mathcal{P}_j}}\binom{T_{\mathcal{P}_i,\mathcal{P}_j}}{2}
-
\frac{\left(\sum_{\mathcal{P}_i}\binom{a_{\mathcal{P}_i}}{2}\right)\left(\sum_{\mathcal{P}_j}\binom{b_{\mathcal{P}_j}}{2}\right)}{\binom{T}{2}}
}{
\frac{1}{2}\left[\sum_{\mathcal{P}_i}\binom{a_{\mathcal{P}_i}}{2}+\sum_{\mathcal{P}_j}\binom{b_{\mathcal{P}_j}}{2}\right]
-
\frac{\left(\sum_{\mathcal{P}_i}\binom{a_{\mathcal{P}_i}}{2}\right)\left(\sum_{\mathcal{P}_j}\binom{b_{\mathcal{P}_j}}{2}\right)}{\binom{T}{2}}
}.
\end{equation}
We use the ARI matrix to rank each candidate solution by its mean ARI with all others (consensus score), and to select the most robust number of groups $k$ by maximising the mean ARI among solutions sharing the same $k$.

The silhouette-based criterion selects $k=2$ in 7 out of 8 distance-algorithm combinations (and $k=3$ once), whereas the within-distance criterion predominantly selects the upper end of the explored grid (7 out of 8 solutions at $k=19$, and one at $k=16$). Stability strongly favours $k=2$: among the solutions sharing the same number of groups, the mean pairwise agreement is $\overline{\mathrm{ARI}}=0.724$ for $k=2$, compared to $\overline{\mathrm{ARI}}=0.378$ for $k=19$. Moreover, the highest consensus scores (i.e. mean ARI with all other candidate partitions) are achieved by the $k=2$ solutions ($\overline{\mathrm{ARI}}$ in the range 0.370--0.405), while the within-based solutions exhibit substantially lower consensus (0.213--0.320). Accordingly, we select $k=2$ as the most robust choice across distances and algorithms, identifying the two groups as $k_1$ and $k_2$.

Hence, we compute the two group medoids and the distances from every cluster $\mathrm{cl}$ to each medoid (i.e. $h^{(k_1)}_\mathrm{cl}$ and $h^{(k_2)}_\mathrm{cl}$). We then convert distances into soft membership probabilities via a two-class softmax:
\begin{equation}
  P^{(\hat{k})}_{\mathrm{cl}} = \frac{\exp\!\left(-h^{(\hat{k})}_\mathrm{cl}/\tau^{(\hat{k})}\right)}
  {\exp\!\left(-h^{(k_1)}_\mathrm{cl}/\tau^{(k_1)}\right)+\exp\!\left(-h^{(k_2)}_\mathrm{cl}/\tau^{(k_2)}\right)}, \qquad \hat{k}\in\{k_1,k_2\},
\end{equation}
where $\tau^{(\hat{k})}$ is a robust scale parameter set to the median distance of clusters to their assigned medoid under solution $\hat{k}$. Finally, we build an ensemble probability by averaging across the $k=2$ solutions $\mathrm{sl}$ (i.e. 7 partitions) with weights increasing in their consensus:
\begin{equation}
  w^\mathrm{sl} \propto \left(\overline{\mathrm{ARI}}^\mathrm{sl}\right), \qquad \sum_\mathrm{sl} w^\mathrm{sl} = 1, \qquad P_\mathrm{cl}^{(\hat{k})} = \sum_\mathrm{sl} w^\mathrm{sl}\, P^\mathrm{sl}_{\mathrm{cl}}.
\end{equation}
The final group assignment for each cluster is ${\hat{k}}_{\mathrm{cl}}=\arg\max_{\hat{k}} P_{{\mathrm{cl}}}^{\hat{k}}$, and we define a confidence score $\hat{p}_{\mathrm{cl}}=\max_{\hat{k}} P_{{\mathrm{cl}}}^{\hat{k}}$. For interpretability, clusters with low confidence ($\hat{p}_{\mathrm{cl}}<0.6$) are labelled as BP, while clusters with higher confidence are assigned to the two main age-distribution groups: YP and IAP.

\section{Assessment of the local inner completeness} \label{sec:assesment_local_inner}

The spatial selection $|b|<30^\circ$, inherent to the catalogue adopted from \citet{pris22}, introduces a geometric bias that primarily affects the local volume (at distances $d \lesssim 250$\,pc), as the field of view excludes high-Galactic latitude regions defined by $|z| \gtrsim d \sin 30^\circ$.
To assess whether the observed deficiency of clusters in the solar neighbourhood (the `hole' roughly centred on the Sun) is a physical feature or an observational artefact driven by this geometric bias, we estimated the expected number of stars in this region under different assumptions.

First, we estimated a geometric correction factor by considering the vertical distribution of stars in the Galactic thin disc. This distribution is typically approximated by an exponential decrease with height above the midplane \citep[e.g.][]{pris23}. Neglecting radial dependence, the stellar number density can be approximated as:
\begin{equation}
\rho(z) \propto \exp\left(-\frac{|z|}{h_z}\right),
\end{equation}
where $h_z$ is the scale height of the thin disc and $z = r \sin b$ is the vertical distance from the Galactic plane. The scale height $h_z$ of young stars has been estimated to be $<88$\,pc \citep{boby16}.
Assuming a conservative value of $h_z \approx 100$\,pc, and considering a limiting distance $d_{\rm max} = 200$\,pc (where $d_{\rm max} \sin 30^\circ = h_z$), the volume effectively sampled by our catalogue corresponds to a cylinder of height $2h_z$ minus the two unobserved polar cones. This observed volume can be approximated as $V_{\rm obs} \approx \frac{4}{3} A_b h_z$, where $A_b = \pi d_{\rm max}^2$.
Comparing this to the total volume of the cylinder ($V_{\rm tot} = 2 A_b h_z$), we derive a geometric correction factor of $V_{\rm tot}/V_{\rm obs} = 3/2$.
We applied this factor to the observed number of stars within $d_{\rm max}$ to obtain a geometrically corrected count, $N_{corr} = N(d<200\,\mathrm{pc}) \times 3/2$, equal to  $N_{corr}^{YP}=5\,785 \times 3/2=8\,677.5$ stars for the YP sample  and
$N_{corr}^{IAP}=2\,019 \times 3/2=3\,028.5$ for the IAP sample.

On the other hand, we estimated the stellar counts expected in the local volume by extrapolating inwards the surface density measured in the surroundings. For consistency with the geometric correction derived above, we considered an inner limiting distance of $d_{\rm max}=200$ pc. We selected the annulus $250 \, \rm pc <d<500 \, \rm pc$ as the reference region, where the effect of the geometric selection is reduced relative to the innermost volume. The projected area of this annulus is
$A_{\rm ann}
= 589\,048.6\,{\rm pc}^2$.
Using the complete spatial sample and the final cluster-level population assignments, the numbers of observed stars in this annulus are
$
N_{\rm ann}^{\rm YP}=26\,747$
and
$N_{\rm ann}^{\rm IAP}=49\,895$.
The corresponding reference surface densities are
\begin{equation}
\delta_{\rm ann}
=\frac{N_{\rm ann}}{A_{\rm ann}},
\end{equation}
yielding
$\delta_{\rm ann}^{\rm YP}
=0.0454\ {\rm stars\,pc^{-2}}$
and
$\delta_{\rm ann}^{\rm IAP}
=0.0847\ {\rm stars\, pc^{-2}}.$
Assuming that the local surface density is comparable to that measured in the reference annulus, $\delta_{\rm inner}\approx\delta_{\rm ann}$, the expected number of stars within the projected inner area $A_{\rm inner}
= 125\,663.7\,{\rm pc}^2$
is
\begin{equation}
N_{\rm exp}
=\delta_{\rm inner} \cdot A_{\rm inner}
\approx
\delta_{\rm ann} \cdot A_{\rm inner},
\end{equation}
corresponding to
$N_{\rm exp}^{\rm YP}\simeq5\,706$
and
$N_{\rm exp}^{\rm IAP}\simeq10\,644$.
The observed counts within $d<200$ pc are
$N_{\rm obs}^{\rm YP}=5\,785$
and
$N_{\rm obs}^{\rm IAP}=2\,019$.
Therefore
$
N_{\rm exp}^{\rm YP}\simeq N_{\rm obs}^{\rm YP}$,
while
$N_{\rm exp}^{\rm IAP}\gg N_{\rm obs}^{\rm IAP}$.
The comparison shows that the observed YP count is consistent with that predicted by extrapolating the surrounding surface density to the inner region. Thus, we conclude that the YP within 200\,pc does not suffer from any geometric
or local bias.
\\
By contrast, the observed IAP exhibits a pronounced local deficit
relative to the expected uniform density. Even when  comparing the geometrically corrected values derived above,
$N_{\rm corr}^{\rm IAP}=3\,028.5$,
with the expected number
$
N_{\rm exp}^{\rm IAP}
= 10\,644,
$
the corrected IAP count remains approximately $71.5\%$ below the value expected from the surrounding surface density.

These results indicate that the local underdensity for the IAP cannot be entirely attributed to geometric effects stemming from the exclusion of high-latitude stars ($|b|>30^\circ$) in our initial catalogue.
As discussed in Sect. \ref{sec:cluster_solar_neigh}, a methodological bias may affect our $|b| < 30^\circ$ sample due to the 5D \texttt{DBSCAN} algorithm \citep{pris22}. Because proper motion dispersion ($\sigma_\mu \propto 1/d$) and angular size expand locally, nearby clusters ($d \lesssim$ 100--200\,pc) are spread in 5D astrometric space, reducing clustering sensitivity compared to more compact, distant systems ($d \approx$ 300--600\,pc). In addition, we do not exclude that part of this deficiency is due to the starting photometric
selection adopted by \citet{pris22}, mainly focused on clusters younger than 10\,Myr.

We applied the same observed-versus-expected density diagnostic to test
whether the age excess found around 200--300~pc in the YP sample corresponds to a genuine density
excess, or whether it is an
artefact of the extrapolated surface density. Following the same
formalism ($N_{\rm exp} = \delta_{\rm ref} \cdot A_{\rm test}$,
with $\delta_{\rm ref} = N_{\rm ref}/A_{\rm ref}$), we used the annulus
$350$--$600$~pc as the reference region (well outside both the local
volume affected by the $|b|<30^\circ$ selection and the outer completeness
drop discussed in Appendix~\ref{sec:assesment_local_outer}; see Sect.~\ref{sec:cluster_solar_neigh}) and evaluated the observed
and expected counts in the $200$--$300$~pc annulus for four subsamples: the
full YP sample, the 112 high-confidence YP clusters, the 22 promoted BP
clusters, and the IAP. The results are summarised in
Table~\ref{tab:density_200_300}.

In all four subsamples, the observed count in the $200$--$300$~pc annulus is
significantly below the value expected from the reference annulus,
with observed-to-expected ratios in the range $0.31$--$0.45$ (Poisson
$p \ll 0.001$ in every case). A deficit of this size cannot be ascribed to
the $|b| < 30^\circ$ selection, which at these distances removes only stars
at $|z| \gtrsim 100$--$150$~pc, well above the scale height of the young
disc population. The magnitude of the deficit is comparable across the full
YP sample, the high-confidence and promoted subsamples, and the IAP,
indicating that it is not specific to the young population, nor to our
choice of YP/BP threshold. Once the counts are normalised by the projected
area of each annulus, the $200$--$300$~pc region therefore does not host an
excess of stars, but rather a local underdensity relative to the
surrounding volume, shared by both young and intermediate-age populations.
In particular, the YP does not show the accumulation of stars at these
distances that would be expected if a substantial number of IAP-like
clusters had leaked into the young sample. We stress that this test concerns the stellar number density only, and not
the stellar ages. The older median age of the YP stars in the
$200$--$300$~pc annulus, visible in Fig.~\ref{fig:LB_shell_YP}, is a distinct property: it is
significant in both the high-confidence and the promoted subsamples
(Sect.~\ref{sec:age_distribution_3}), and is therefore not produced by the promotion of BP
clusters to the YP.

\begin{table}[t]
\centering
\caption{Observed-versus-expected star counts in the $200$--$300$~pc annulus.}
\label{tab:density_200_300}
\begin{tabular}{lccc}
\hline\hline
Sample & $N_{\rm obs}$ & $N_{\rm exp}$ & ratio \\
\midrule
Full YP              & 2390 & 5612.2  & 0.43 \\
High-confidence YP    & 2076 & 4602.1  & 0.45 \\
Promoted BP clusters  & 314  & 1010.1  & 0.31 \\
IAP                   & 3822 & 11875.4 & 0.32 \\
\hline
\end{tabular}
\tablefoot{$N_{\rm obs}$ is the observed star count in the $200$--$300$~pc
annulus; $N_{\rm exp}$ is the count expected by extrapolating the surface
density of the $350$--$600$~pc reference annulus into the same projected
area. All four ratios are significant at $p \ll 0.001$ (one-sample
Poisson test \citep{diggle2013}).}
\end{table}

To further investigate the potential impact of the geometric bias and verify the local underdensity, we analysed the external catalogue presented by \citet{hunt24}, which covers the full sky and is therefore free from the $|b|<30^\circ$ selection limit imposed in our primary dataset.
In this study, the authors applied a physics-based classification to distinguish between gravitationally bound Open Clusters and unbound Moving Groups by calculating the Jacobi radius ($r_J$) for a large sample of clusters. Their analysis reveals that the local volume ($d < 250$\,pc) is dominated by unbound structures; indeed, they find that only 26 ($\sim 11\%$) of the previously reported clusters in this region are compatible with being bound Open Clusters, while the majority are expanding associations or moving groups.

To rigorously assess the local density of genuine bound clusters, we applied the strict selection criteria proposed by \citet{hunt24} to their high-quality catalogue. Specifically, we selected objects satisfying the following conditions:
$
P(r_J) > 0.5, \quad M_J \ge 40\,M_{\odot}, \quad \text{and} \quad N_J \ge 10
$
where $P(r_J)$ is the probability of being bound, $M_J$ is the Jacobi mass, and $N_J$ is the number of observed members within the Jacobi radius.

Applying these cuts to the local volume ($d < 250$\,pc), we confirm a significant deficiency of bound structures, particularly in the age range $7.0 < \log(t/\rm yr) < 7.5$, corresponding to our IAP population. Comparing the spatial density of these selected clusters in the inner volume with that of the immediate surroundings, we find a structural underdensity of approximately $50\%$.
Notably, this local
deficiency remains a feature even when accounting for potential systematic uncertainties in age determination; the underdensity persists at a similar level ($\sim 50\%$) even when the upper age limit is extended to $\log(t/yr) \sim 7.7$ or $8.0$.

Therefore,
the present analysis does not allow us to firmly determine the exact nature of this local deficit.
Future \textit{Gaia} DR4 data and 4MOST observations \citep{de20194most}, particularly those obtained within the 4MOST Survey of Young Stars \citep{sacc23}, will be crucial for improving our understanding of the origin of this spatial configuration.

\section{Assessment of the local outer completeness} \label{sec:assesment_local_outer}
\begin{figure}[h!]
\centering
\includegraphics[width=0.48\textwidth]{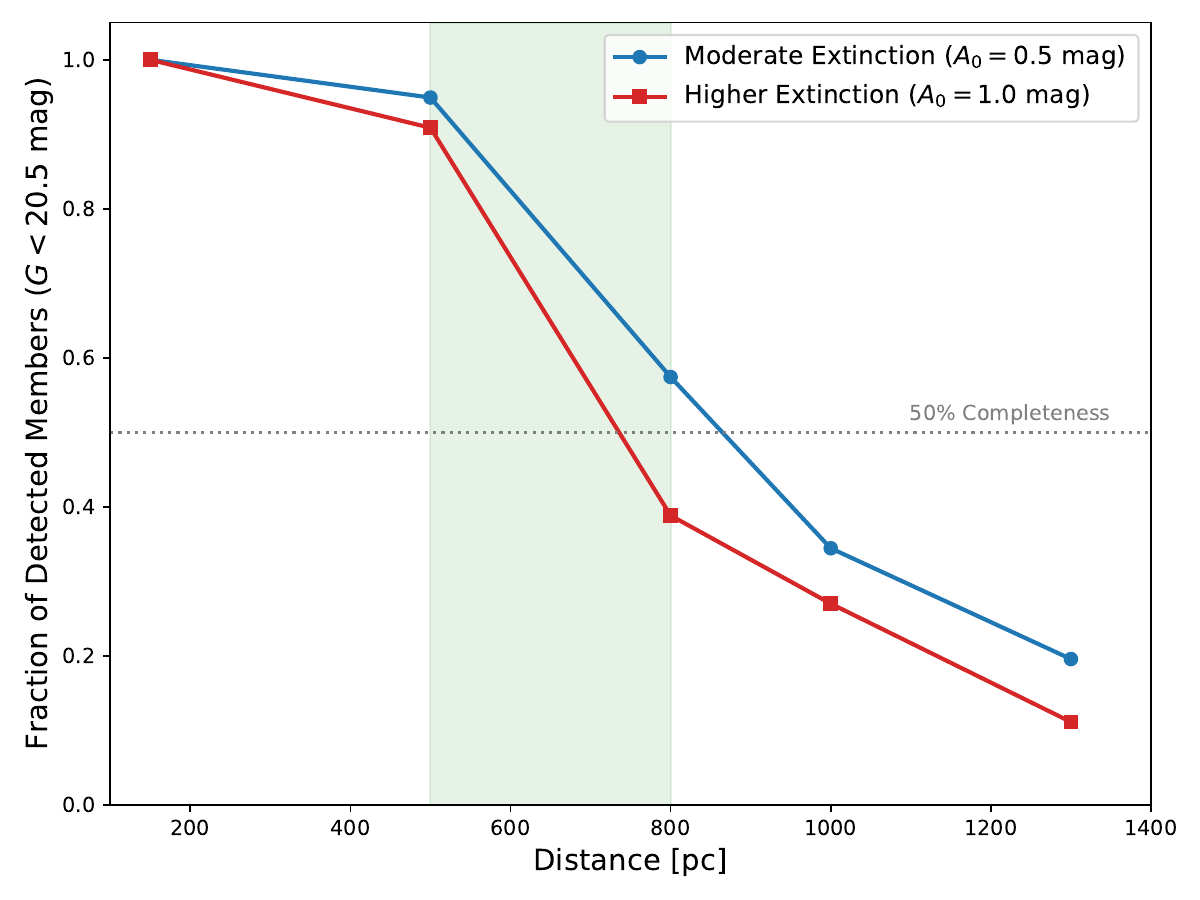}
\caption{Cluster completeness simulations performed using the cluster IC 2602 as a template: fraction of M dwarfs detected at different distances and extinctions.}
\label{fig:ic2602completeness}
\end{figure}

In this section, we discuss the decline in the cluster density observed at larger distances ($d > 500$--$800$\,pc), observed for the IAP ($30$--$100$\,Myr).
To investigate whether this outer ``fade-out'' is an observational bias driven by the magnitude limit in the original catalogue ($G < 20.5\,\mathrm{mag}$) and interstellar extinction, we performed a sensitivity analysis using the rich, nearby open cluster IC\,2602 ($d \approx 150$\,pc, age $\sim 45$\,Myr) as a template, for which, due to the adopted photometric selection, only the M-dwarf members have been detected by \citet{pris22}.

We simulated the observation of IC\,2602 by virtually displacing its member stars to increasing distances ($d \in [250, 1300]$\,pc) and applying additional extinction layers ($A_0 = 0.5, 1.0$\,mag). For each simulated snapshot, we counted the fraction of members that would remain detectable within our survey limit ($G < 20.5\,\mathrm{mag}$) and identifiable as a coherent sequence.

The results, summarised in Fig.\,\ref{fig:ic2602completeness}, reveal a  loss of detectability beyond 800\,pc. For a moderate extinction increase ($\Delta A_0 = 0.5 \,\mathrm{mag}$), the fraction of observable members drops to $\sim 60\%$ at 800\,pc and plummets to $\sim 35\%$ at 1000\,pc, as the magnitude limit cuts off the low-mass pre-main sequence, which is crucial for the density-based clustering detection (\texttt{DBSCAN}). In the presence of higher extinction ($\Delta A_0 = 1.0\,\mathrm{mag}$), the completeness degrades further, with $< 40\%$ of members recovered at 800\,pc.

This simulation trend is consistent with the distribution of our catalogued clusters in the distance vs. reddening plane. As shown in our data, we observe a clear dearth of clusters with high extinction ($A_G > 2\,\mathrm{mag}$) at distances $d > 800$\,pc. This absence is not physical but observational: at such distances and reddening levels, the low-mass tail of the cluster sequence becomes too faint to be detected by \textit{Gaia}, preventing the algorithm from retrieving a sufficient density of members.
We conclude that while our catalogue is highly complete within $d \sim 500$\,pc, the apparent outer edge of the cluster distribution (the annular shape) is largely shaped by the interplay between the magnitude limit and the increasing extinction at larger distances.

\section{Supplementary material for the LB membership inference and the age comparisons}\label{app:supplementary}
\begin{figure*}
    \centering
    \includegraphics[width=0.9\textwidth]{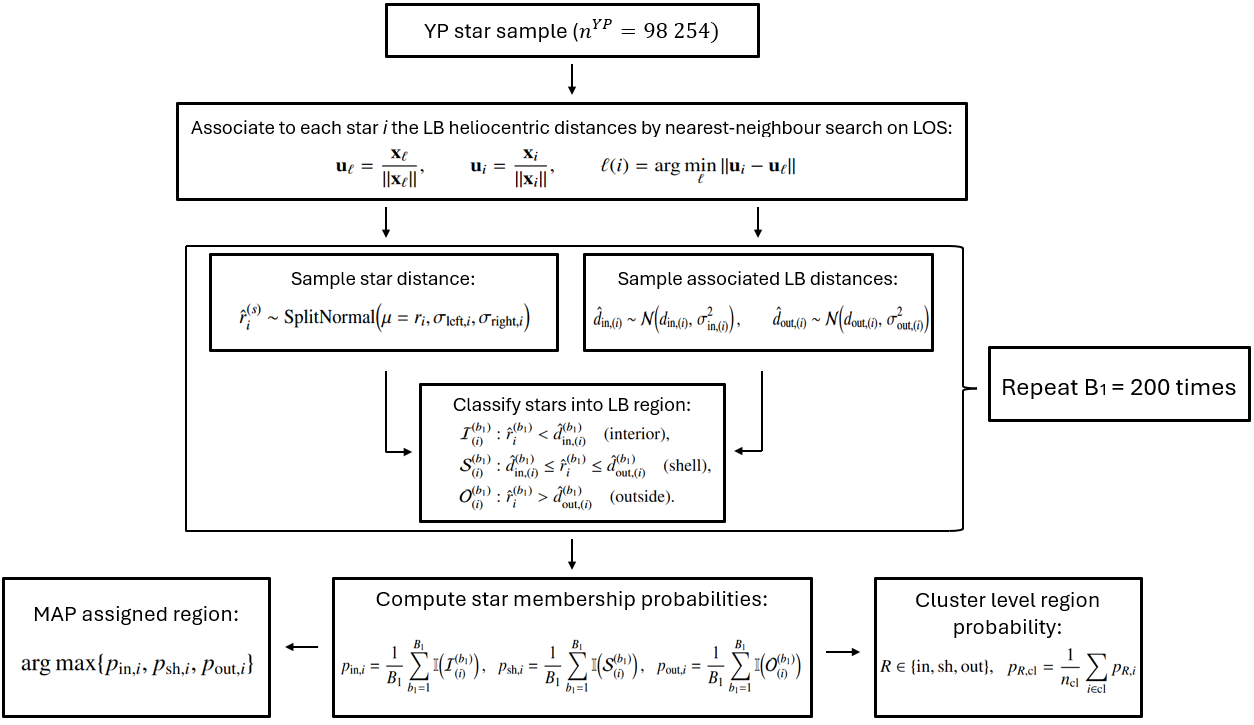}
    \caption{Flow chart summarising the probabilistic procedure used to infer the location of YP stars and clusters with respect to the LB. Starting from the YP stellar sample, each star is matched to the nearest \texttt{HEALPix} LOS, thereby inheriting the corresponding LB inner and outer shell distances. Stellar heliocentric distances and LOS-specific LB boundaries are then sampled according to their uncertainty distributions, and each Monte Carlo realisation is classified as interior, shell, or outside. Repeating this procedure over $B_1=200$ draws provides star-level membership probabilities $(p_{{\rm in},i},p_{{\rm sh},i},p_{{\rm out},i})$.}
    \label{fig:flowchart_lb_membership}
\end{figure*}

Figure~\ref{fig:flowchart_lb_membership} summarises the Monte Carlo procedure used in Sect.~\ref{sec:inference_LB} to assign YP stars and clusters to the three LB regions, while Table~\ref{tab:age_pairwise_rmax} reports the pairwise comparisons of the stellar age distributions across the LB regions discussed in Sect.~\ref{sec:age_distribution_1}.

\begin{table}
\centering
\caption{Pairwise comparisons of stellar age distributions across the LB regions.}
\label{tab:age_pairwise_rmax}
\setlength{\tabcolsep}{3pt}
\renewcommand{\arraystretch}{1.05}
\resizebox{\columnwidth}{!}{\begin{tabular}{l c c c c}
\hline\hline
Pair & $r_{\max}$ [pc] & $W_1$ [dex] &
$D_{\mathrm{KS}}$ &
$\Delta\tau_{\mathrm{med}}$ [dex] \\
\midrule
interior vs. outside & 250  & \mipm{0.111}{0.006}{0.006} & \mipm{0.299}{0.015}{0.015} & \mipm{0.164}{0.007}{0.008} \\
interior vs. shell   & 250  & \mipm{0.089}{0.011}{0.009} & \mipm{0.172}{0.017}{0.018} & \mipm{0.083}{0.009}{0.010} \\
shell vs. outside    & 250  & \mipm{0.067}{0.006}{0.006} & \mipm{0.140}{0.026}{0.022} & \mipm{0.082}{0.011}{0.015} \\
\midrule
interior vs. outside & 500  & \mipm{0.183}{0.003}{0.004} & \mipm{0.281}{0.006}{0.006} & \mipm{0.167}{0.003}{0.002} \\
interior vs. shell   & 500  & \mipm{0.095}{0.010}{0.011} & \mipm{0.177}{0.017}{0.016} & \mipm{0.085}{0.010}{0.006} \\
shell vs. outside    & 500  & \mipm{0.090}{0.008}{0.007} & \mipm{0.121}{0.011}{0.015} & \mipm{0.082}{0.006}{0.009} \\
\midrule
interior vs. outside & 750  & \mipm{0.198}{0.003}{0.004} & \mipm{0.225}{0.007}{0.006} & \mipm{0.127}{0.002}{0.003} \\
interior vs. shell   & 750  & \mipm{0.095}{0.010}{0.010} & \mipm{0.178}{0.016}{0.018} & \mipm{0.085}{0.010}{0.008} \\
shell vs. outside    & 750  & \mipm{0.115}{0.007}{0.006} & \mipm{0.143}{0.007}{0.007} & \mipm{0.042}{0.007}{0.009} \\
\midrule
interior vs. outside & 1000 & \mipm{0.222}{0.003}{0.004} & \mipm{0.263}{0.005}{0.007} & \mipm{0.164}{0.002}{0.003} \\
interior vs. shell   & 1000 & \mipm{0.095}{0.011}{0.011} & \mipm{0.178}{0.019}{0.020} & \mipm{0.086}{0.010}{0.010} \\
shell vs. outside    & 1000 & \mipm{0.136}{0.007}{0.006} & \mipm{0.122}{0.011}{0.007} & \mipm{0.078}{0.008}{0.009} \\
\midrule
interior vs. outside & 1500 & \mipm{0.224}{0.003}{0.004} & \mipm{0.262}{0.006}{0.007} & \mipm{0.164}{0.003}{0.002} \\
interior vs. shell   & 1500 & \mipm{0.095}{0.008}{0.009} & \mipm{0.178}{0.019}{0.017} & \mipm{0.085}{0.011}{0.006} \\
shell vs. outside    & 1500 & \mipm{0.139}{0.005}{0.007} & \mipm{0.125}{0.012}{0.008} & \mipm{0.079}{0.005}{0.009} \\
\midrule
interior vs. outside & 1705 & \mipm{0.225}{0.004}{0.004} & \mipm{0.263}{0.007}{0.005} & \mipm{0.165}{0.003}{0.002} \\
interior vs. shell   & 1705 & \mipm{0.095}{0.010}{0.011} & \mipm{0.177}{0.019}{0.019} & \mipm{0.085}{0.012}{0.008} \\
shell vs. outside    & 1705 & \mipm{0.140}{0.007}{0.006} & \mipm{0.127}{0.014}{0.010} & \mipm{0.080}{0.007}{0.009} \\
\bottomrule
\end{tabular}}
\tablefoot{
Ages are expressed as $\tau=\log(t/\mathrm{yr})$.
For each ordered pair $(R_a,R_b)$,
$\Delta\tau_{\mathrm{med}}
=\mathrm{med}(\tau\mid R_a)-\mathrm{med}(\tau\mid R_b)$;
positive values indicate that the first region is older at the
median. The Wasserstein distance $W_1$ is computed on the
logarithmic-age scale and is expressed in dex, whereas
$D_{\mathrm{KS}}$ is dimensionless. Values are
multiple-imputation medians with central 95\% intervals.}
\end{table}

\end{appendix}

\end{document}